\documentclass[aps,physrev,reprint,superscriptaddress,amsmath,amssymb,nofootinbib,floatfix,raggedbottom]{revtex4-2}

\usepackage[T1]{fontenc}
\usepackage{lmodern}
\usepackage{amsthm}
\usepackage{mathtools}
\usepackage{graphicx}
\IfFormatAtLeastTF{2024-06-01}
  {\usepackage{array}[=2016-10-06]}
  {\usepackage{array}}
\usepackage{booktabs,tabularx}
\usepackage{microtype}
\usepackage{enumitem}
\usepackage{tikz}
\usepackage{pgfplots}
\pgfplotsset{compat=1.18}
\usepackage{placeins}
\usepackage[hidelinks,bookmarksnumbered]{hyperref}

\hypersetup{
  pdftitle={Structure Governs the Cost of Quantum Block Encoding},
  pdfauthor={Xi-Ning Zhuang, Chao Wang, Menghan Dou, Zhao-Yun Chen, Yu-Chun Wu, Guo-Ping Guo},
  pdfsubject={Unified structural resource theory for quantum block encoding: quotient entropy hierarchy, analytic saturation, spectral assembly, and physical simulation}
}

\providecommand{\ket}[1]{\lvert #1\rangle}
\providecommand{\bra}[1]{\langle #1\rvert}
\providecommand{\norm}[1]{\lVert #1\rVert}

\newtheoremstyle{prxqthm}{5pt}{5pt}{\normalfont}{\parindent}
  {\normalfont\itshape}{.}{.5em}{\thmname{#1}\thmnumber{ #2}\thmnote{ (#3)}}
\theoremstyle{prxqthm}
\newtheorem{theorem}{Theorem}
\newtheorem{definition}{Definition}
\newtheorem{proposition}{Proposition}
\newtheorem{corollary}{Corollary}

\newtheorem{applemma}{Lemma}[section]
\newtheorem{appprop}{Proposition}[section]
\newtheorem{appdefinition}{Definition}[section]
\newtheorem{apprem}{Remark}[section]

\setlist[enumerate]{leftmargin=1.8em,itemsep=2pt,topsep=3pt,parsep=0pt}

\begin{document}

\title{Structural Resource Laws for Quantum Block Encoding}

\newcommand{\casql}{Laboratory of Quantum Information, University of Science and Technology of China, Hefei, Anhui, 230026, China}
\newcommand{\casex}{Anhui Province Key Laboratory of Quantum Network, University of Science and Technology of China, Hefei 230026, China}
\newcommand{\aihf}{Institute of Artificial Intelligence, Hefei Comprehensive National Science Center, Hefei, Anhui, 230088, China}
\newcommand{\origin}{Origin Quantum Computing Technology (Hefei) Co., Ltd., Hefei, Anhui, 230026, China}
\newcommand{\zhuangemail}{cilysad@mail.ustc.edu.cn}
\newcommand{\equalcontribution}{These authors contributed equally to this work.
Correspondence to Xi-Ning Zhuang at }

\author{Xi-Ning Zhuang}
\email[\equalcontribution]{\zhuangemail}
\affiliation{\origin}
\affiliation{\casex}

\author{Chao Wang}
\thanks{\equalcontribution\href{mailto:\zhuangemail}{\zhuangemail}}
\affiliation{\origin}

\author{Menghan Dou}
\affiliation{\origin}

\author{\mbox{Zhao-Yun Chen}}
\email{chenzhaoyun@iai.ustc.edu.cn}
\affiliation{\aihf}

\author{Yu-Chun Wu}
\email{wuyuchun@ustc.edu.cn}
\affiliation{\casql}
\affiliation{\casex}
\affiliation{\aihf}

\author{Guo-Ping Guo}
\email{gpguo@ustc.edu.cn}
\affiliation{\casql}
\affiliation{\casex}
\affiliation{\aihf}
\affiliation{\origin}

% \date{\today}
\begin{abstract}
Fault-tolerant quantum algorithms promise exponential speedups for scientific computing, but the cost of block encoding their input operators can erase these gains.
Quantum block-encoding complexity can vary from polylogarithmic to polynomial in the matrix dimension $N$, even among matrices with identical row-sparsity distributions.
Here we establish a structural framework for quantum operator access through information-theoretic lower bounds and explicit Clifford+$T$ constructions.
Circuit complexity is constrained by the information a computational task must resolve and the cost of routing it, while subnormalization reflects the strength and organization of operator couplings.
For discrete connectivity, we uncover a hierarchy of distinguishable structures separating coordinate-dependent complexity from intrinsic topological and measurement-dependent barriers.
For the same family of bounded-degree quantum walks, changing only the measurement resolution increases the optimal worst-case sampling cost from $\Theta(\log N)$ to $\Theta(N)$ gates at fixed evolution time and accuracy with unrestricted workspace.
For analytic continuum operators, information saturation under grid refinement enables polylogarithmic block-encoding complexity even for dense quadrature kernels.
For coupled operators, Perron--Frobenius assembly attains the optimal worst-case subnormalization permitted by blockwise norm bounds, yielding a $\Theta(q)$ improvement over grouped Fourier LCU in a distinct-harmonic $q$-field diffusion benchmark.
We further establish that efficient operator access can coexist with BQP-complete kinetic-energy estimation in coupled oscillators with nonuniform analytic masses.
Together, these results provide a systematic approach to designing quantum operator access at the resolution required by physical applications, guiding the search for practical quantum advantage.
\end{abstract}

\maketitle

\section{Introduction}\label{sec:intro}

Quantum algorithms for many-body dynamics, linear systems, and partial differential equations (PDEs) can estimate physical observables of systems whose full state vectors far exceed classical memory~\cite{front_Feynman1982,front_Lloyd1996,front_HHL2009}.
Yet the cost of coherent access depends on how the $N$-site operator is specified, for example by a compact physical law or by $N$ independent empirical values~\cite{front_Aaronson2015,lc_Clader2022}.
If an explicit circuit with $G$ elementary gates and $Q=O(\log_2 N)$ total qubits requires even one $N^{\Omega(1)}$-gate operator call, then classical state-vector simulation uses $O(G\,2^Q)=G^{O(1)}$ arithmetic operations, precluding a superpolynomial separation between classical simulation cost and quantum gate count in this regime.

Block encoding serves as a standard input model for many quantum algorithms and provides a natural framework for quantifying the cost of coherent operator access.
A unitary $U$ acting on the system register and $a$ zero-initialized ancillas is an $(\alpha,a,\epsilon)$ block encoding of $A$ when \begin{equation} \bigl\lVert A-\alpha(\bra{0^a}\otimes I)U(\ket{0^a}\otimes I)\bigr\rVert_{\rm op}\le\epsilon, \label{eq:block-encoding} \end{equation} where $\norm{\cdot}$ or $\norm{\cdot}_{\rm op}$ denotes spectral operator norm and unitarity forces $\alpha\ge\norm{A}-\epsilon$.
Two factors contribute multiplicatively to the cost of operator access in downstream quantum algorithms.
The first is the per-call circuit cost, measured by either the gate count $G$ or the circuit spacetime $V=QT$, where $Q$ denotes the circuit width and $T\geq 1$ its depth.
The second is the query complexity, which depends on the
subnormalization $\alpha$ and scales, at fixed accuracy, as
$O(1+\alpha|t|)$ for qubitized Hamiltonian simulation and
$\widetilde{O}(\alpha/\sigma_{\min}(A))$ for quantum linear
system solvers~\cite{lc_LowChuang2019,lc_Gilyen2019,lc_Chakraborty2019}.
Consequently, an efficient block encoding must control both the resources required to implement each call and the subnormalization governing how often it is invoked.

Existing approaches to quantum block encoding largely address two limiting regimes.
At one extreme, general-purpose constructions for matrices specified entrywise incur substantial resource costs~\cite{lc_Clader2022}.
Even restricting matrices to bounded sparsity does not eliminate this difficulty, as information-theoretic analyses establish nearly linear worst-case gate and $T$-count lower bounds in $N$~\cite{lc_ZhangYuan2024,lc_LiEtAl2026}.
At the other extreme, efficient block encodings have been developed for matrices exhibiting particular forms of exploitable structure, including simple arithmetic index rules and repeated entry values~\cite{lc_Camps2024,lc_Sunderhauf2024,lc_Setty2026},
hierarchical low-rank structure~\cite{lc_Nguyen2022},
separable pseudodifferential symbols~\cite{lc_LiNiYing2023},
and compact Fourier or Chebyshev representations~\cite{lc_Rosenkranz2025,lc_Zecchi2026}.

Between these two extremes lies a broad and less systematically understood class of physical operators generated by compact physical laws, local interaction rules, or continuum constitutive relations.
Such operators possess inherent structure, yet their matrix representations need not satisfy the specific assumptions underlying existing efficient constructions.
How the structure inherent in these physical descriptions translates into quantum circuit complexity remains poorly understood.
Two fundamental questions therefore arise.
First, \emph{which structural properties} of physical operators govern block-encoding complexity and drive the transition between polylogarithmic and polynomial cost in $N$?
Second, \emph{how do these structural properties quantitatively determine the optimal resource scaling}, and can explicit quantum circuits attain this scaling?

\begin{figure*}
    \centering
    \includegraphics[width=0.85\linewidth]{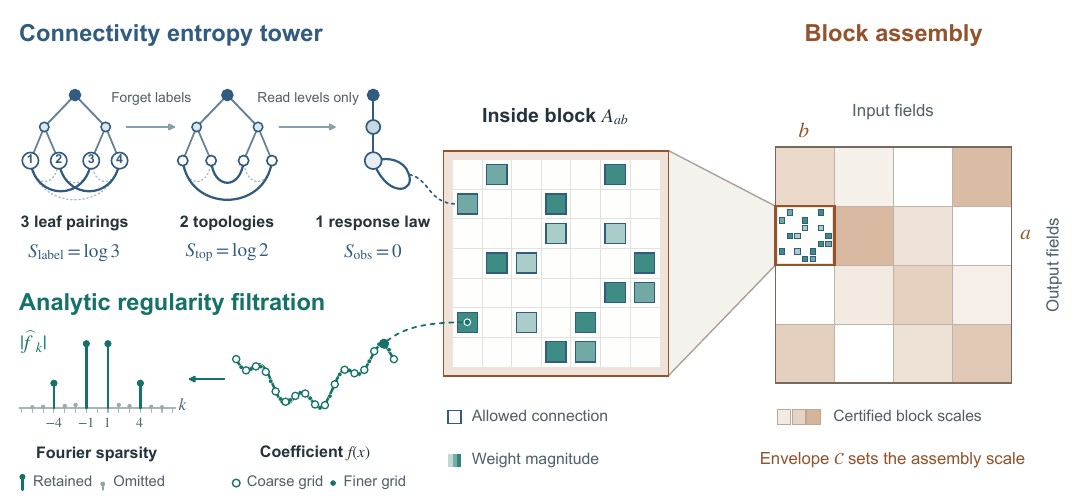}
    \caption{\textbf{A block-encoding resource atlas.}
    The connectivity entropy tower relates location-encoding complexity to distinguishable routing patterns.
    The analytic regularity filtration links value-encoding complexity to effective Fourier sparsity.
    The coupling envelope sets the scale for block assembly.}
    \label{fig:unified-framework}
\end{figure*}

In this work,  we address both questions by combining information-theoretic lower bounds with explicit Clifford+$T$ circuit constructions to develop a unified structural framework for quantum operator access (Fig.~\ref{fig:unified-framework} and Table~\ref{tab:master-summary}).
Our framework identifies two governing principles.
The circuit cost per operator call is constrained by the structural information that the task must resolve and the cost of routing that information coherently.
The achievable subnormalization $\alpha$, which governs the query complexity of many quantum algorithms, depends on how physical couplings are organized and assembled.
These principles explain why dimension, sparsity, the number of distinct matrix entries, and algebraic rank are individually insufficient to predict the cost of quantum operator access.

\begin{enumerate}

\item \textbf{The computational cost of connectivity depends on what must be resolved.}
We establish a hierarchy of structural entropies, $S_{\mathrm{label}}\geq S_{\mathrm{top}}\geq S_{\mathrm{obs}}$, that distinguishes the information associated with vertex labeling, intrinsic graph topology, and observable responses.
Even at fixed sparsity, edge count, and degree distribution, the optimal nearest-neighbor circuit spacetime for block encoding can range from $\Theta(\log^2 N)$ to $\Theta(N)$.
Moreover, families with identical structural packing entropy can differ exponentially in circuit cost, revealing the additional role of reversible routing.
For the same family of bounded-degree quantum walks, refining only the measurement resolution raises the optimal worst-case sampling cost from $\Theta(\log N)$ to $\Theta(N)$ gates at fixed evolution time and accuracy, even with unrestricted workspace.
The linear lower bound holds even under optimal vertex labeling.

\item \textbf{Analytic regularity limits the information required under grid refinement.}
For sampled potentials and dense quadrature kernels, we show how analytic regularity and the target accuracy determine the effective Fourier bandwidth required for block encoding.
Once the grid resolves this bandwidth, further refinement increases the matrix dimension without increasing the required Fourier information.
This saturation enables polylogarithmic circuit complexity even for matrices with $N^2$ distinct entries.
On bandwidth-matched grids, our explicit nearest-neighbor circuits match the information-theoretic spacetime lower bounds up to logarithmic factors.

\item \textbf{Coupling structure determines the optimal worst-case subnormalization.}
For heterogeneous coupled operators with blockwise scale bounds $\mathcal{C}=(c_{\mu\nu})$, we use Perron--Frobenius singular-vector weighting to assemble the block encodings.
For exact blocks, this construction attains $\alpha=\|\mathcal{C}\|_{\mathrm{op}}$, the smallest worst-case subnormalization permitted by the scale bounds alone.
If $\mathcal{E}$ collects the blockwise error bounds, the operator norm of the assembled error is at most $\|\mathcal{E}\|_{\mathrm{op}}$.
We also establish nearly tight spacetime bounds for independently varying analytic coefficient channels.
For an all-to-all $q$-field diffusion benchmark with distinct harmonics, our assembly reduces the generator subnormalization by a factor of $\Theta(q)$ relative to a linear combination of unitaries (LCU) grouped by spatial Fourier mode.

\item \textbf{Efficient operator access can coexist with BQP-complete kinetic-energy estimation.}
We construct families of coupled harmonic oscillators for which kinetic-energy estimation remains BQP-complete even with nonuniform analytic mass profiles.
In a separate benchmark, our construction encodes a three-mode mass factor at unit subnormalization using at most $2\log_2 N$ controlled phases in place of $N$ entrywise rotations.

\end{enumerate}

Our resource estimates explicitly account for coherent data access, routing, workspace, gate synthesis, and uncomputation.
We account for classical preprocessing separately.
Together, these results establish structural criteria for assessing whether the cost of quantum operator access is compatible with a proposed exponential quantum speedup.
More broadly, they motivate the joint design of operator encodings and target observables to exploit physical structure while preserving the computational difficulty of the underlying dynamics.

\begin{table*}[t]
\centering\fontsize{8}{9.1}\selectfont
\caption{Summary of unified structural block-encoding resource laws established in this work, with explicit hardware and gate models tagged per regime.
Throughout, $N$ is matrix dimension, $n=\lceil\log_2 N\rceil$, $Q_n=\Theta(n)$ is logarithmic width, $\infty$ denotes unrestricted width, $L=\ln(B/\epsilon)$, $r=[\min\{M,1+L/R\}]^D$, $I_F=(1+L/R)^s L$, and $\widetilde O,\widetilde\Theta$ suppress polylogarithmic factors.
Full proofs, worked circuits, and classical preprocessing models appear in Appendices~\ref{app:nomenclature}--\ref{app:lc-comparison}.}
\label{tab:master-summary}
\setlength{\tabcolsep}{3.2pt}
\setlength{\aboverulesep}{.25ex}
\setlength{\belowrulesep}{.25ex}
\renewcommand{\arraystretch}{1.0}
\newcommand*{\TIhead}[1]{\parbox[c]{\linewidth}{\raggedright\bfseries\strut #1\strut}}
\newcommand*{\TIrung}[2]{Connectivity entropy tower --- rung~#1\newline\textit{#2}}
\newcommand*{\TIparam}[1]{\mbox{\footnotesize #1}}
\newcommand*{\TIline}{1D line Clifford+$T$ spacetime $V_*$}
\newcommand*{\TIall}{All-pair Clifford+$T$ gates}
\newcommand*{\TIarb}{Arb.\ 1-/2-qubit gates}
\newcommand*{\TIosc}{Arb.\ gates / Clifford+$T$ synthesis}
\newcommand*{\TIanalyticcost}{$\widetilde\Theta(I_F)$ on matched grids\newline
  For $n>I_F$, $\Omega(n)$ lower, $\widetilde O(n^2L)$ upper}
\newcommand*{\TIanalyticscale}{$\alpha_s\to B+\epsilon$ as $R\to\infty$\newline
  $\Theta(BR^{-s})$ for $R\ll1$}
\newcommand*{\TIregimewidth}{.15\textwidth}
\newcommand*{\TIgroup}[2]{\parbox[c]{\TIregimewidth}{\raggedright\strut #1\strut} &
  \begin{tabularx}{\dimexpr\textwidth-\TIregimewidth-2\tabcolsep\relax}[c]{@{}
    >{\raggedright\arraybackslash}p{.175\textwidth}
    >{\raggedright\arraybackslash}p{.125\textwidth}
    >{\raggedright\arraybackslash}p{.195\textwidth}
    >{\raggedright\arraybackslash}p{.17\textwidth}
    >{\raggedright\arraybackslash}X@{}}#2\end{tabularx}}
\begin{tabular}{@{}ll@{}}
\toprule
\TIgroup{\bfseries Structural regime}{\TIhead{Operator class} & \TIhead{Hardware / gate model} & \TIhead{Optimal circuit cost} & \TIhead{Subnormalization $\alpha$} & \TIhead{Governing mechanism}}\\
\midrule
\TIgroup{\TIrung{0}{Fixed labels}}{Strongly $p$-explicit (Thm.~\ref{thm:connectivity-spacetime}(ii)) & \TIall\ ($\infty$) & $G_*(\infty)=\widetilde O(n^p)$ & $\alpha=O(1)$ & \TIparam{Nav.\ exponent $p$}\\
  \addlinespace[1pt]
  Table-assisted (Thm.~\ref{thm:connectivity-spacetime}(iii), Cor.~\ref{cor:connectivity-geometries}) & \TIall\ ($Q_n,\infty$) & $G_*=O(n+r_{Q_{\rm cap}}(B_{\rm tab}))$\newline $\Theta(n+r_{Q_{\rm cap}}(S))$\textsuperscript{a} & $\alpha=O(1)$ & \TIparam{Table bits $B_{\rm tab}$}\newline \TIparam{Packing bits $S$}\\
  \addlinespace[1pt]
  Fixed-$e$ chorded $N$-ring (Prop.~\ref{prop:ring-nav-placements}) & \TIline & $\Theta(n^2)$ at $e=1$\newline $\Theta(N)$ at $e=N/4$ & $\alpha=4$ & \TIparam{Chord count $e$}\newline \TIparam{Placement $S_e$}\\
  \addlinespace[1pt]
  Fixed-histogram $N$-ring ($e=N/4$) (Prop.~\ref{prop:ring-placement-promises}) & \TIline & $V_*(\mathcal F)$ ranges from $\Theta(n^2)$ to $\Theta(N)$ & $\alpha=4$ & \TIparam{Promise $\mathcal F$}\newline \TIparam{$S_{\rm label}=\log_2|\mathcal F|$}}\\
\cmidrule(lr){1-2}
\TIgroup{\TIrung{1}{Topology}}{Shifted $C_{N/4}\square C_4$ (Thm.~\ref{thm:graph-labeling}(i)) & \TIall\ ($Q_n,\infty$) & $\Theta(n)$ aligned\newline In hard labels, $\Theta(N/n)$ ($\infty$), $\Theta(N/\log n)$ ($Q_n$) & $\alpha=8$ & \TIparam{Labels $S_{\rm label}$}\newline \TIparam{$S_{\rm top}=0$}\\
  \addlinespace[1pt]
  Leaf-matched tree $H_N$ (Thm.~\ref{thm:graph-labeling}(ii)) & \TIall\ ($Q_n,\infty$) & $\Theta(N)$ at $\infty$\newline $\Theta(Nn/\log n)$ at $Q_n$ & $\alpha=8$ & \TIparam{Topology $S_{\rm top}$}}\\
\cmidrule(lr){1-2}
\TIgroup{\TIrung{2}{Observable response}}{Level-uniform $H_N$ walk (Cor.~\ref{cor:observable-resolution}(i)) & Clifford+$T$ sampling, heap labels & $\mathrm{poly}(n)$ at fixed time and precision & --- (sampling) & \TIparam{$S_{\rm obs}=0$}\\
  \addlinespace[1pt]
  Site-to-level $H_N$ walk (Cor.~\ref{cor:observable-resolution}(i)) & Clifford+$T$ sampling ($Q_n,\infty$) & $\Theta(n)$ in heap labels\newline ($t=1/4$, error $1/200$) & --- (sampling) & \TIparam{$S_{\rm eff}=0$}\\
  \addlinespace[1pt]
  Site-to-site $H_N$ walk (Cor.~\ref{cor:observable-resolution}(ii)) & Clifford+$T$ sampling ($Q_n,\infty$) & $\Theta(N)$ at $\infty$\newline $\Theta(Nn/\log n)$ at $Q_n$ ($t=1/4$, error $1/200$) & --- (sampling) & \TIparam{Response $S_{\rm obs}$}}\\
\midrule
\TIgroup{Analytical regularity}{$(B,R)$-analytic potentials (Thm.~\ref{thm:finite-grid-classification})$^{b}$ & \TIline & \TIanalyticcost & \TIanalyticscale\newline $(1+\eta)B$ with 1D dyadic GQSP & \TIparam{Strip bound $B$}\newline \TIparam{Strip radius $R$}\\
  \addlinespace[1pt]
  $(B,R)$-analytic kernels (Thm.~\ref{thm:finite-grid-classification})$^{b}$ & \TIline & \TIanalyticcost & \TIanalyticscale & \TIparam{Strip bound $B$}\newline \TIparam{Strip radius $R$}}\\
\midrule
\TIgroup{Spectral assembly}{$q$-field block matrices (Prop.~\ref{res:Proposition-5.2}) & \TIarb & $G=O\bigl(q^2+\sum_{c_{\mu\nu}>0}G_{\mu\nu}\bigr)$ & $\lVert\mathcal C\rVert_{\rm op}$ (minimal certified by $\mathcal C$ alone) & \TIparam{Envelope $\mathcal C$}}\\
\addlinespace[1pt]
\TIgroup{Channel independence}{Analytic translation channels (Thms.~\ref{res:Theorem-5}--\ref{thm:fixed-connectivity}) & \TIline & $\widetilde\Theta(q^2\Lambda R^{-D}L^{D+1})$ on matched grids & $\alpha_{\rm tr}=b_Dq\Lambda B+\epsilon$ & \TIparam{Channels $q^2\Lambda$}}\\
\midrule
\TIgroup{Mass factorization}{Springs, three-mode $m^{-1/2}$ (Sec.~\ref{subsec:osc-analytic-mass})\textsuperscript{c} & \TIosc & $\le 2\min\{n,b\}$ controlled phases, $O(1)$ ancillas & $\alpha_{\rm osc}$ & \TIparam{Mode cutoff $K_f$}\\
  \addlinespace[1pt]
  Springs, 1D dyadic mass & \TIosc & GQSP with one signal ancilla & $(1+\eta)\alpha_{\rm osc}$ & \TIparam{Mode cutoff $K_f$}}\\
\addlinespace[1pt]
\TIgroup{Collective ports}{$K$-replica springs (Sec.~\ref{subsec:osc-analytic-mass}) & \TIosc & $O(\log K)$ extra gates for collective ports & Collective $O(1)$\newline Monomial $\Omega(\sqrt K)$\newline Uniform sparse $\Theta(K)$ & \TIparam{Replica count $K$}}\\
\midrule
\TIgroup{Local analytic rules}{Fixed-$q$ FD/FV Jacobians (Cor.~\ref{cor:pde-interface}) & \TIarb\ per call & $\mathrm{poly}(\log_2 N,$ $\log_2(2+B_h/\epsilon))$ & $\alpha_{J_h}=O(B_h+\epsilon)$ & \TIparam{Coeff.\ bound $B_h$}}\\
\addlinespace[1pt]
\TIgroup{Flux factorization}{All-to-all $q$-field diffusion (Sec.~\ref{sec:applications}) & \TIarb\ per call & Field-displacement circuit (App.~\ref{app:cross-diffusion}) & $\alpha_{\rm env}=4\kappa_0s_q(\rho+1)/h^2$\newline $\alpha_{\rm F}/\alpha_{\rm env}$ is $\frac{\rho+q/2}{\rho+1}$ (distinct) or $1$ (shared) & \TIparam{Field count $q$}\newline \TIparam{Harmonics $\nu_{ab}$}}\\
\bottomrule
\end{tabular}
\par\smallskip
\begin{minipage}{\textwidth}\footnotesize\raggedright
$^{a}$The tight bound requires $B_{\rm tab}=O(n+S)$ and a connected spanning subgraph with edge magnitudes at least one.
\par $^{b}$Here $(p,s)=(1,D)$ for potentials and $(2,2D)$ for kernels.
The displayed continuum bounds assume $M\ge\max\{L/R,4\}$.
For both classes, $V_*$ is polynomial in $n$ iff $r^pL=n^{O(1)}$, assuming $0<\epsilon\le B/4$ and $R\ge R_{\min}(L;s)$ [Eq.~(\ref{eq:main-radius-threshold})].
\par $^{c}$Section~\ref{subsec:osc-analytic-mass} also constructs a BQP-complete oscillator subclass.
\end{minipage}
\end{table*}

The remainder of this paper is organized as follows:
We begin in Sec.~\ref{sec:conventions} by defining the resource model and deriving a lower bound on circuit spacetime from operator distinguishability.
Section~\ref{sec:encodings} examines how vertex labeling and graph topology affect the cost of block encoding, then shows how measurement resolution changes the cost of sampling a quantum walk.
Section~\ref{sec:analytic} shows how analytic regularity limits the Fourier information needed to encode potentials and quadrature kernels under grid refinement.
In Sec.~\ref{sec:generative}, we derive the optimal worst-case subnormalization from blockwise scale bounds and combine reversible routing with analytic coefficient encoding to construct circuits for coupled fields.
Section~\ref{sec:hamiltonian-simulation} applies these results to kinetic-energy estimation in coupled harmonic oscillators and to block encodings of PDE Jacobians, with all-to-all diffusion as a benchmark.
Section~\ref{sec:discussion} presents four criteria for assessing claims of exponential quantum speedup and identifies open problems.
Appendices~\ref{app:nomenclature}--\ref{app:lc-comparison} provide proofs, detailed circuit constructions, and comparisons with prior work.

\section{Preliminaries}\label{sec:conventions}

\subsection{Resource accounting for quantum operator access}\label{subsec:operator-access}

A unitary $U$ on the system register and $a$ zero-initialized ancillas is an $(\alpha,a,\epsilon)$ block encoding of $A$ when Eq.~\eqref{eq:block-encoding} holds with $\alpha>0$.
Because $\epsilon$ is measured in the unnormalized physical operator norm, the contraction property of unitary blocks forces $\alpha\ge\norm{A}-\epsilon$.
Implementing a degree-$m$ singular-value transformation requires $O(m)$ controlled calls to $U$ and $U^\dagger$~\cite{lc_Gilyen2019}; Hamiltonian simulation scales with $\alpha|t|$ and matrix inversion resolves singular values on the scale $\sigma_{\min}(A)/\alpha$~\cite{lc_LowChuang2019,lc_Chakraborty2019}.
Fair comparisons between encodings must therefore track both $\alpha$ and the per-call circuit cost.

We write $G$ for logical gate count, $Q$ for total allocated qubit width, $T\ge 1$ for circuit depth, and $V=QT$ for circuit spacetime.
To keep architectural assumptions explicit across regimes (Table~\ref{tab:master-summary}), we track three clearly separated models:
\begin{enumerate}
\item \emph{Local nearest-neighbor Clifford+$T$ spacetime $V$:} Our local counting lower bounds apply to any fixed, labeled bounded-degree qubit architecture over a fixed finite gate alphabet, whereas our matching local upper bounds compile explicitly to a one-dimensional nearest-neighbor Clifford+$T$ chain, charging all gate layers, SWAP routing, initialized clean workspace, rotation synthesis, and uncomputation.
The distance-based routing lower bounds in Propositions~\ref{prop:ring-nav-placements} and~\ref{prop:ring-placement-promises} use the line geometry.
\item \emph{Arbitrary-pair Clifford+$T$ gates $G_*(Q_{\rm cap})$ and spacetime $V_*^{\rm all}(Q_{\rm cap})$:} Used in Sec.~\ref{sec:encodings} for finite-alphabet Clifford+$T$ circuits on arbitrary wire pairs under a prescribed width cap $Q_{\rm cap}\in\{Q_n,\infty\}$, where $Q_n=\Theta(n)$ denotes logarithmic width and $Q_{\rm cap}=\infty$ denotes unrestricted clean workspace.
\item \emph{Arbitrary continuous one- and two-qubit gates $G_{\rm arb}$:} Used for intermediate algorithmic compilers (Secs.~\ref{sec:analytic}--\ref{sec:hamiltonian-simulation}), where each gate has unit cost and conversion to finite Clifford+$T$ gates $G_{\rm fin}$ and 1D chain spacetime $V_{\rm chain}$ is accounted for explicitly via Eq.~\eqref{eq:synthesis-conversion}.
\end{enumerate}
Throughout this paper, $\log_2$ denotes base-two logarithm, $\ln$ denotes natural logarithm, and spatial dimension $D\ge 1$ is fixed.

Classical preprocessing and coherent quantum data access enter the resource budget in distinct ways.
For continuum coefficient laws, the compiler evaluates the classically supplied function at chosen grid points to absolute accuracy $2^{-b}$ at a declared classical bit cost $C_{\rm eval}(b)$ (including access to family parameters), computes truncated expansion coefficients, Perron--Frobenius singular vectors, and Ross--Selinger rotation sequences classically before execution, and charges all quantum gates needed to load those parameters into the circuit.
In Sec.~\ref{sec:analytic}, bounds in terms of $C_{\rm eval}(b)$ count only the cost of function evaluations. Transforming the samples, synthesizing rotations and writing the circuit require additional classical work.
By contrast, any hardwired lookup table queried coherently during quantum execution incurs quantum gates, routing, workspace, and uncomputation.
Appendix~\ref{app:lc-comparison} compares prior constructions at matched target, input representation, subnormalization, error, and hardware metric.

\subsection{Circuit lower bounds from operator distinguishability}\label{subsec:prior-block-encoding}

For a target operator family at common subnormalization $\alpha$ and error $\epsilon$, let $V_*$ denote the minimax (optimal worst-case) circuit spacetime over all compilers.
A compiler receives the classical specification of a matrix in the family and outputs an explicit circuit tailored to that instance.
If two targets satisfy $\norm{A-A'}>2\epsilon$, the triangle inequality and Eq.~\eqref{eq:block-encoding} prevent any single circuit at common $\alpha$ from encoding both.
On a fixed bounded-degree architecture over a finite gate alphabet, there are at most $\exp[O(V)]$ distinct circuits of spacetime at most $V$.
Any packing of $P=2^S$ pairwise $2\epsilon$-separated operators therefore forces \begin{equation} V_*=\Omega(S), \qquad V_*\ge n=\lceil\log_2 N\rceil, \label{eq:packing-baseline} \end{equation} where the second bound reflects allocating the $n$-qubit address register of an $N$-site scalar operator.
Matching such an information-theoretic lower bound requires an explicit reversible circuit that reaches the classical data coherently.

\begin{table*}[t]
\centering\small
\caption{Block-encoding arithmetic rules used across sections.
The first four rows summarize standard constructions~\cite{lc_Gilyen2019}; the retained-index spectral-envelope rule is established in Proposition~\ref{res:Proposition-5.2}.
Costs count arbitrary one- and two-qubit gates for supplied controlled encodings.
Products use separate compression registers, while serial modules reuse clean workspace.
Appendices~\ref{app:arithmetic} and~\ref{app:assembly-proof} give proofs, error budgets, and finite-gate synthesis conversions.}
\label{tab:composition-rules}
\begin{tabularx}{\textwidth}{@{}>{\raggedright\arraybackslash}p{.24\textwidth}>{\raggedright\arraybackslash}X>{\raggedright\arraybackslash}X@{}}
\toprule
\textbf{Operation} & \textbf{Normalization and absolute error} & \textbf{Arbitrary-gate cost}\\
\midrule
$\sum_{j=1}^{m} w_j A_j$ & $\alpha=\sum_j |w_j|\alpha_j$;\quad $e\le\sum_j |w_j|e_j$ & $O(\sum_j G_j+m)$\\\addlinespace[5pt]
$AB$ or $A\otimes B$ & $\alpha=\alpha_A\alpha_B$;\quad $e\le e_A\norm{B}+(\norm{A}+e_A)e_B$ & $O(G_A+G_B)$ with separate ancillas \\\addlinespace[5pt]
$A^\dagger$ & $\alpha=\alpha_A$;\quad$e=e_A$ & Exact $G_A$\\[5pt]
$\bigoplus_j A_j$ & $\alpha=\max_j\alpha_j$;\quad $e\le\max_j e_j$ & $O\!\left(\sum_{j=1}^{m} G_j + m\right)$\\\addlinespace[5pt]
Retained-index assembly (\textbf{this work}) & $\alpha=\norm{\mathcal{C}}_{\rm op}$;\quad $e\le\norm{\mathcal{E}}_{\rm op}$ & $O(\sum_{c_{\mu\nu}>0}G_{\mu\nu}+q^2)$ (Proposition~\ref{res:Proposition-5.2})\\
\bottomrule
\end{tabularx}
\end{table*}

\subsection{Block-encoding arithmetic}\label{subsec:grid-conventions}

Table~\ref{tab:composition-rules} collects the composition rules for combining controlled block encodings, including the retained-index spectral-envelope assembly proved in Sec.~\ref{subsec:assembly-tools}.
For continuum discretizations in Secs.~\ref{sec:analytic}, \ref{sec:generative}, and~\ref{sec:applications}, let $X_M=\{0,\ldots,M-1\}^D/M$ denote the $D$-dimensional periodic grid of $N=M^D$ sites ($M\ge 2$) addressed by $n=\lceil\log_2 N\rceil$ qubits, with zero padding on unused binary strings.

\section{Complexity from Connectivity and Observable Resolution}\label{sec:encodings}

We begin with discrete connectivity.
For an unweighted graph, every nonzero entry of the adjacency matrix equals one, leaving only the problem of encoding \emph{where} these entries occur.
Why can the cost of block encoding nevertheless range from polylogarithmic to linear in $N$, even among bounded-degree graphs with identical edge counts and degree distributions?
Theorem~\ref{thm:connectivity-spacetime} establishes lower bounds on gate count and circuit spacetime in terms of the operator-norm packing entropy $S$, together with constructive upper bounds based on reversible graph navigation.
We then investigate which structural features generate this complexity and which the computational task must resolve.
With vertex labels fixed, we examine how bond count and placement govern circuit complexity even under identical sparsity and degree constraints (Sec.~\ref{subsec:ring-navigation}).
Allowing arbitrary vertex relabeling, we separate the complexity arising from the choice of coordinates from that intrinsic to graph topology (Sec.~\ref{subsec:relabeling}).
We further ask how much of this intrinsic complexity survives when the task requires reproducing only the measurement statistics of a quantum walk at a prescribed resolution (Sec.~\ref{subsec:obs}).
We unify these distinctions through a hierarchy of quotient entropies and a Shannon chain-rule decomposition (Sec.~\ref{subsec:connectivity-entropy-tower}) and apply the resulting framework to grids, boundary masks, trees, and adaptive meshes (Sec.~\ref{sec:geometric-navigation}).

\subsection{Universal routing-and-entropy bounds for graph connectivity}\label{subsec:graph-tight-bounds}

Consider an $N$-vertex structural operator on valid addresses $\mathcal{V}$ specified by a finite family of partial injections $g_\lambda:D_\lambda\to\mathcal{V}$ ($0\le\lambda<\Lambda$), defining the unit-weight connectivity matrix \begin{equation} A_G=\sum_{\lambda=0}^{\Lambda-1}\sum_{x\in D_\lambda}\ket{g_\lambda(x)}\bra{x}. \label{eq:connectivity-matrix} \end{equation}
Equivalently, for an undirected bounded-degree graph with numbered incident ports, the rotation map $\operatorname{Rot}_G(v,i)=(w,j)$ follows port $i$ from $v$ to $w$ and returns the inverse port $j$ at $w$ (or $\bot$ if unused)~\cite{lc_ReingoldEtAl2002}.
Let $P_\Phi$ denote the clean tagged navigation involution exchanging $(\lambda,0,x)\leftrightarrow(\lambda,1,g_\lambda(x))$ on valid moves and fixing all other states.

Fix a graph family indexed by $\theta\in\Theta_N$ and let $S=\log_2 P$ be the packing entropy of pairwise $2\epsilon$-separated matrix representatives under the allowed vertex labelings (for $\epsilon<1/4$, distinct unit-weight adjacency matrices differ by at least $1$ in operator norm).
Over finite-alphabet Clifford+$T$ gates on arbitrary wire pairs at total width cap $Q_{\rm cap}\in\{Q_n,\infty\}$ (where $Q_n=\Theta(n)$), let $G_*(Q_{\rm cap})$ and $V_*(Q_{\rm cap})$ denote optimal worst-case gate count and spacetime.
Each of $g$ gate slots selects among $K_{Q_{\rm cap}}=O(Q_{\rm cap}^2)$ instructions or a blank, forcing $G_*(Q_{\rm cap})\ge S/\log_2(1+K_{Q_{\rm cap}})$ and $V_*(Q_{\rm cap})\ge\max\{n,G_*(Q_{\rm cap})\}$.

On the constructive side, direct navigation evaluates the rotation map classically in worst-case bit time $t_{\mathcal{A}}(N,\theta,v,i)$.

\begin{definition}[Strongly explicit graph family~\cite{lc_Alon2021}]\label{def:strong-explicitness}
Let $\{G_{N,\theta}\}$ be a family of undirected graphs on $N\ge 2$ vertices with maximum degree at most $d_{\max}$, prescribed vertex and port labels, and a fixed input representation for $\theta\in\Theta_N$.
The family is \emph{strongly $p$-explicit} if there exist constants $C>0$ and $p\ge 1$ such that for all sufficiently large admissible $N$, $\max_{\theta,v,i} t_{\mathcal{A}}(N,\theta,v,i)\le C n^p$.
\end{definition}

Compiling the deterministic multitape rotation algorithm to a Boolean circuit of size $\widetilde{O}(n^p)$~\cite{nav_PippengerFischer1979}, extending unused ports and invalid addresses to an involution via a flag flip, computing into a clean register, swapping, and erasing the old input via the same involution yields an exact block encoding with Hadamards on the port register.

When navigation additionally queries hardwired graph-specific tables (such as adaptive-mesh anchors or variable boundary masks) totaling $B_{\rm tab}$ bits per instance via $O(1)$ clean reads on $O(n)$-bit addresses and words (with $O(n)$ remaining gates and qubits), grouped prefix lookup reuses address tests across records, yielding the width-dependent lookup rate
\begin{equation} r_{Q_{\rm cap}}(x)= \begin{cases} \dfrac{x}{\log_2(2+n)}, & Q_{\rm cap}=Q_n,\\[8pt] \dfrac{x}{\log_2(2+n+x)}, & Q_{\rm cap}=\infty. \end{cases} \label{eq:grouped-lookup-rate} \end{equation}
In summary, we have:
\begin{theorem}[Connectivity block-encoding complexity]\label{thm:connectivity-spacetime}
Let $K_{Q_{\rm cap}}=O(Q_{\rm cap}^2)$ count elementary Clifford+$T$ instructions at finite width $Q_{\rm cap}$.
\begin{enumerate}[label=\textup{(\roman*)}]
\item \emph{Packing.}
For $S=\log_2 P$ bits of packing entropy, \begin{equation} \begin{gathered} G_*(Q_{\rm cap})\ge\frac{S}{\log_2(1+K_{Q_{\rm cap}})},\\ G_*(\infty)=\Omega\!\left(\frac{S}{\log_2(2+n+S)}\right), \end{gathered} \label{eq:thm2-packing} \end{equation} and $V_*(Q_{\rm cap})\ge\max\{n,G_*(Q_{\rm cap})\}$.
If edges of magnitude at least $1$ connect all $N$ vertices, then $G_*(Q_{\rm cap})\ge n/2$.

\item \emph{Direct navigation.}
Every strongly $p$-explicit family ($p\ge 1$) of maximum degree at most $d_{\max}$ admits exact encodings of its unit-weight adjacency matrix at $\alpha_{d_{\max}}=2^{\lceil\log_2 d_{\max}\rceil}$ with \begin{equation} G_*(\infty)=\widetilde{O}(n^p),\qquad V_*(\infty)=\widetilde{O}(n^{2p}). \label{eq:thm2-direct} \end{equation}
For a presentation by a constant number $\Lambda$ of partial injections whose clean tagged move uses $g$ gates and depth $h$ within $Q_n$ wires, its exact encoding at $\alpha_\Lambda=2^{\lceil\log_2\Lambda\rceil}$ obeys \begin{equation} G_*(Q_n)\le g+O(1),\qquad V_*(Q_n)=O\bigl(n(1+h)\bigr). \label{eq:geometry-direct-volume} \end{equation}

\item \emph{Table-assisted navigation.}
Under the table hypotheses above at common $\alpha=O(1)$, for $Q_{\rm cap}\in\{Q_n,\infty\}$, \begin{equation} G_*(Q_{\rm cap})=O\bigl(n+r_{Q_{\rm cap}}(B_{\rm tab})\bigr). \label{eq:geometry-table-upper} \end{equation}
If the remaining arithmetic has depth $O(\log_2(2+n))$, then \begin{equation} V_*(Q_{\rm cap})=O\bigl(n\log_2(2+n)+r_{Q_{\rm cap}}(B_{\rm tab})\bigr). \label{eq:geometry-table-volume} \end{equation}
\end{enumerate}
\end{theorem}

\subparagraph{Tight-bound criterion.}
When edges of weight at least $1$ connect all vertices and $B_{\rm tab}=O(n+S)$, parts~(i) and~(iii) match tightly at both width caps: \begin{equation} G_*(Q_{\rm cap})=\Theta\bigl(n+r_{Q_{\rm cap}}(S)\bigr). \label{eq:geometry-table-rates} \end{equation}
Under the logarithmic-depth hypothesis of part~(iii), arbitrary-pair spacetime also matches, $V_*^{\rm all}(Q_{\rm cap})=\Theta(n\log_2(2+n)+r_{Q_{\rm cap}}(S))$, whenever either $S\ge c n^2$ or some instance satisfies a bit-spread light-cone witness: either two unit-magnitude entries in one column differ in $\Omega(n)$ row bits, or $\Omega(n)$ columns indexed by consecutive binary integers on a fixed background of the remaining input bits map to distinct single-bit indicators (Appendix~\ref{app:connectivity-proofs}).

\subsection{Complexity transitions at fixed sparsity and regularity}\label{subsec:ring-navigation}

We first test whether conventional graph descriptors---bounded sparsity $d_{\max}$, edge count $|E|$, or the entire vertex-degree histogram---constrain block-encoding cost.
Fix standard binary labels on a ring of $N=2^n\ge 8$ sites, with cyclic shift $U_{\rm sh}\ket{j}=\ket{j+1\bmod N}$ and antipodal partner $\bar{a}=a+N_h$ ($N_h=N/2$).
A chord placement $E\subseteq\{0,\ldots,N_h-1\}$ defines the unit-weight hopping Hamiltonian \begin{equation} A_E=U_{\rm sh}+U_{\rm sh}^\dagger+\sum_{a\in E}\bigl(\ket{\bar{a}}\bra{a}+\ket{a}\bra{\bar{a}}\bigr). \label{eq:ring-nav-adjacency} \end{equation}
Let $\mathcal{R}_e$ denote all placements with $|E|=e$; every graph in $\mathcal{R}_e$ has $N+e$ edges, $2e$ vertices of degree $3$, and $N-2e$ vertices of degree $2$.
For a nonempty promise $\mathcal{F}$, let $V_x(\mathcal{F})$ denote the minimax nearest-neighbor Clifford+$T$ line spacetime (charging all lookups and uncomputation) for exact clean navigation ($x=\mathrm{nav}$) or $(\alpha=4,a,\epsilon)$ block encoding of $A_E$ at fixed error $0<\epsilon<1/4$ ($x=\mathrm{be}$).

\begin{proposition}[Transition induced by chord count]\label{prop:ring-nav-placements}
For $0\le e\le N_h$, put $k=\min\{e,N_h-e\}$ and $S_e=\log_2\binom{N_h}{e}$.
Both tasks satisfy \begin{equation} \begin{aligned} V_x(\mathcal{R}_e)&\ge c\max\{n^2,S_e\},\\ V_x(\mathcal{R}_e)&\le C\min\bigl\{(k+1)n^2,\,n^2+N_h\bigr\}, \end{aligned} \label{eq:ring-nav-cost} \end{equation} with constants independent of $N$ and $e$.
In particular, $V_x(\mathcal{R}_1)=\Theta(n^2)$ and $V_x(\mathcal{R}_{N_h/2})=\Theta(N)$.
\end{proposition}

Along any sequence $e=e(N)$, worst-case line spacetime is polynomial in $n$ if and only if $k=\min\{e,N_h-e\}$ is polynomially bounded in $n$: $\binom{N_h}{e}=\binom{N_h}{k}\ge 2^k$ gives the converse, while testing membership in the smaller of $E$ and its complement costs $O((k+1)n^2)$ spacetime (Appendix~\ref{app:ring-navigation-bounds}).
Note that the bond count $e\in\{0,\ldots,N_h\}$ itself carries at most $\log_2(N_h+1)=O(\log_2 N)$ bits; what drives Proposition~\ref{prop:ring-nav-placements} from $\Theta(n^2)$ to $\Theta(N)$ is the combinatorial positional entropy $S_e=\log_2\binom{N_h}{e}$ unlocked by placing $e$ chords.

Because changing $e$ still alters edge count and degree distribution, we next freeze sparsity ($d_{\max}=3$), total edges ($5N/4$), and the \emph{exact vertex-degree histogram} by restricting to half-occupancy $\mathcal{R}_{N_h/2}$ ($e=N/4$).
Under instance-specific compilation, $V_x(\mathcal{F})=\max_{E\in\mathcal{F}}V_x(\{E\})$: while Proposition~\ref{prop:ring-nav-placements} already guarantees a single incompressible placement of cost $\Theta(N)$, we show that, even at this fixed degree histogram, the optimal worst-case line spacetime $V_x(\mathcal F)$ ranges from $\Theta(n^2)$ to $\Theta(N)$ as the placement promise $\mathcal F$ varies.

\begin{proposition}[Transition induced by bond placement at fixed degree histogram]\label{prop:ring-placement-promises}
Fix $1\le P_{\mathcal{F}}\le |\mathcal{R}_{N_h/2}|$.
Taking extrema over all promises $\mathcal{F}\subseteq\mathcal{R}_{N_h/2}$ of cardinality $P_{\mathcal{F}}$, each task satisfies \begin{equation} \min_{\mathcal{F}} V_x(\mathcal{F})=\Theta(n^2+\log_2 P_{\mathcal{F}}),\qquad \max_{\mathcal{F}} V_x(\mathcal{F})=\Theta(N). \label{eq:ring-placement-promises} \end{equation}
\end{proposition}

Thus at $e=N/4$, alternating even-index chords sit at the routing floor $\Theta(n^2)$, windowed promises of size $P_{\mathcal{F}}$ interpolate tightly as $\Theta(n^2+\log_2 P_{\mathcal{F}})$, and incompressible placements with the identical degree histogram force $\Theta(N)$ line spacetime.
Yet both propositions held the vertex numbering fixed, leaving open whether this fixed-label complexity is intrinsic to the graph or merely a disordered choice of coordinates.

\subsection{Intrinsic complexity under vertex relabeling}\label{subsec:relabeling}

We now allow the compiler to optimize the vertex labeling freely over all $N!$ permutations and ask which barriers persist intrinsically, and whether an intrinsic Hamiltonian barrier necessarily constrains every dynamical observable.

\begin{definition}[Fixed-label and relabeling-invariant gate costs]\label{res:Definition-4.1}
For a supplied graph presentation $G$, let $G_\epsilon^{\rm nav}(G;Q_{\rm cap})$ be the minimum arbitrary-pair Clifford+$T$ gate count for clean navigation at width cap $Q_{\rm cap}$ (Appendix~\ref{app:transport}), and let $G_\epsilon^{\rm be}(A;\alpha;Q_{\rm cap})$ be the minimum gate count to block encode $A$ at scale $\alpha$ in the supplied labels (omitting $Q_{\rm cap}$ means $Q_{\rm cap}=\infty$).
Under free vertex relabeling, define \begin{equation} \overline{G}_\epsilon^{\rm be}(A;\alpha;Q_{\rm cap}) =\min_{\pi} G_\epsilon^{\rm be}(P_\pi A P_\pi^\dagger;\alpha;Q_{\rm cap}), \label{eq:original-23} \end{equation} where $\pi$ ranges over all permutations of the valid vertices and fixes padded addresses.
\end{definition}

We compare logarithmic width $Q_n=\Theta(n)$ (with lower bounds holding for every fixed cap $C n$) against unrestricted clean workspace ($Q_{\rm cap}=\infty$).

\begin{theorem}[Label-dependent versus intrinsic gate complexity]\label{thm:graph-labeling}
Fix $\alpha=8$, $0<\epsilon<1/4$, and arbitrary-pair Clifford+$T$ gates.
For every sufficiently large $N=2^n$, there exist connected unweighted graphs on $N$ vertices satisfying:
\begin{enumerate}[label=\textup{(\roman*)},ref=\thetheorem(\roman*)]
\item\label{res:Theorem-3} \emph{Coordinate gauge artifact.}
The four-regular layered graph $L_N=C_{N/4}\mathbin{\square}C_4$ admits labelings $\ell_0$ and $\ell_1$, differing only by cyclic shifts within four-site layers, such that its adjacency matrix costs $\Theta(\log_2 N)$ gates in $\ell_0$ at either width, yet in $\ell_1$ costs $\Theta(N/\log_2\log_2 N)$ gates at $O(\log_2 N)$ width and $\Theta(N/\log_2 N)$ gates with unrestricted workspace.
\item\label{res:Theorem-4} \emph{Intrinsic topological hardness.}
There exists a graph $H_N$ of maximum degree $3$ and diameter $O(\log_2 N)$ whose optimal gate count minimized over \emph{all} $N!$ vertex labelings is $\Theta(N\log_2 N/\log_2\log_2 N)$ at $O(\log_2 N)$ width and $\Theta(N)$ with unrestricted workspace.
\end{enumerate}
\end{theorem}

For part~\textup{(i)}, relabeling $(a,x)\in\mathbb{Z}_{N/4}\times\mathbb{Z}_4$ by $(a,x+s_a)$ with $s_0=0$ generates $4^{N/4-1}$ distinct matrices within a single isomorphism class, forcing a hard labeling $\ell_1$ by circuit counting while aligned coordinates $\ell_0$ recover $\Theta(\log_2 N)$ gates (charging basis conversion if external states or observables fix $\ell_1$).
For part~\textup{(ii)}, $H_N$ attaches one degree-one marker to the root of a complete binary tree of $m=2^h$ leaves and adds a perfect matching among the $m$ leaves ($N=2m$).
Matching each leaf to its sibling gives an $O(\log_2 N)$-gate heap circuit, while every other matching preserves every vertex degree identically.
Because matching edges are uniquely identified as edges joining two degree-two vertices, deleting them recovers the marked tree, whose $2^{m-1}$ rooted automorphisms collapse at most $2^{m-1}$ of the $(m-1)!!$ matchings per isomorphism class, leaving $2^{\Theta(N\log_2 N)}$ nonisomorphic graphs even after quotienting out all $N!$ vertex permutations (Appendix~\ref{app:graph-proofs}).

\subsection{How measurement resolution determines simulation complexity}\label{subsec:obs}

Nevertheless, the intrinsic $\Omega(N)$ lower bound concerns block encoding the full adjacency matrix of $H_N$.
Whether the same lower bound applies to a simulation task depends on which initial states the simulator must handle and which measurement statistics it must reproduce.

\begin{corollary}[Observable-resolution dichotomy on $H_N$]\label{cor:observable-resolution}
Consider continuous-time quantum walks $e^{-itA}$ generated by the adjacency matrix $A$ of the leaf-matched marked tree $H_N$ of Theorem~\ref{thm:graph-labeling}\textup{(ii)}, compiled to unitary Clifford+$T$ circuits with computational-basis readout and no unpriced runtime lookup tables. For each graph and readout, one circuit must handle every input vertex $a$ at $t=1/4$ within row-wise total-variation error $\eta=1/200$.
We count all arbitrary-pair gates, including binary output processing.
\begin{enumerate}[label=\textup{(\roman*)}]
\item \emph{Coarse-grained quotient collapse.}
For any initial superposition uniform on each tree level, evolution stays within a matching-independent $(h+2)$-dimensional equitable-partition quotient for all $t$, so sampling the final level (or a vertex uniform within that level) to error $\eta$ takes $\operatorname{poly}(\log_2 N,\log_2(2+|t|),\log_2(1/\eta))$ gates in heap coordinates~\cite{front_ChildsWalk2003,Bachman2012}.
For input $\ket a$, a single matching-independent circuit in heap coordinates samples the level distribution
\[
 q_a(j;t)=\sum_{\ell(b)=j}\big|\bra b e^{-itA}\ket a\big|^2
\]
to the stated accuracy in $O(\log_2 N)$ gates and qubits.
The gate bound is tight.
Here $\ell(b)$ is the level of $b$, with the marker in its own level.
\item \emph{Site-resolved persistence.}
Any compiled sampler accepting an arbitrary input vertex $a$ and sampling the output vertex from $e^{-itA}\ket{a}$ requires worst-case gate count $\Theta(N)$ at unrestricted width and $\Theta(N\log_2 N/\log_2\log_2 N)$ at $O(\log_2 N)$ width, even when each graph chooses its vertex labeling freely (Appendix~\ref{app:tree-observable}).
\end{enumerate}
\end{corollary}

On these trees, detector resolution determines the order in time at which the microscopic structure of the Hamiltonian first becomes visible and thus how much of that structure the compiled circuit must encode.
A matching edge appears in a vertex probability at order $t^2$.
Summing over a level cancels all matching dependence through order $t^4$, and the first difference can occur at order $t^6$.
At the stated time and accuracy, one reference matching suffices for level readout, while the vertex transition laws identify every matching edge.

\subsection{The hierarchy of task-relevant graph information}\label{subsec:connectivity-entropy-tower}

Taken together, Propositions~\ref{prop:ring-nav-placements}--\ref{prop:ring-placement-promises}, Theorem~\ref{thm:graph-labeling}, and Corollary~\ref{cor:observable-resolution} organize sparse connectivity complexity into a single information-theoretic structure.
Fixing the number $e$ of antipodal bonds leaves $\binom{N/2}{e}$ labeled placements; at $e=N/4$, the degree histogram is fixed and the bond locations still carry $N/2-\tfrac12\log_2 N+O(1)$ bits, while a promise admitting $P_{\mathcal F}$ of those patterns leaves $\log_2 P_{\mathcal F}$ bits (Sec.~\ref{subsec:ring-navigation}).

More generally, each labeled graph $G$ in a finite family $\mathcal F$ determines an isomorphism class $T$ under the allowed vertex renamings, and each $T$ determines a response law $O$ mapping every allowed preparation to its output distribution (with prescribed vertex marks retained and inputs and detectors renamed together).
Writing $\mathcal T$ and $\mathcal O$ for the realized classes and response laws, the chain $G\mapsto T\mapsto O$ gives the tower of quotient entropies \begin{equation} \begin{aligned} S_{\rm label}=\log_2|\mathcal F| &\ge S_{\rm top}=\log_2|\mathcal T|\\ &\ge S_{\rm obs}=\log_2|\mathcal O|. \end{aligned} \label{eq:quotient-hierarchy} \end{equation}
The first drop in Eq.~\eqref{eq:quotient-hierarchy} is the logarithm of the mean number of admissible labelings per represented topology, $|\mathcal F|/|\mathcal T|$.
The second is the logarithm of the mean number of topologies per response, $|\mathcal T|/|\mathcal O|$.
Individual classes can have different sizes, as in the classical enumeration of unlabeled graphs~\cite{front_Bollobas1982Unlabelled}.

For any probability distribution on $\mathcal F$, locally let $K$ denote a bond count (or other graph invariant) determined by $T$, alongside the random topology $T$ and response law $O$.
The Shannon chain rule along $G\mapsto T\mapsto(K,O)\mapsto K$ gives, in bits, \begin{equation} H(G)=H(K)+H(O\mid K)+H(T\mid K,O)+H(G\mid T). \label{eq:shannon-tower} \end{equation}
Once the bond count $K$ is known, the remaining three terms quantify, respectively, the observable response, the topology still undetermined by that response, and the coordinate labeling of that topology; uniform sampling over $P_{\mathcal F}$ placements at a fixed count gives $\log_2 P_{\mathcal F}$ bits in total.

At nonzero task error $\eta$, circuit counting replaces $|\mathcal O|$ by the maximum number of response laws pairwise separated by more than $2\eta$ in the task metric.
Our preceding constructions witness strict separation at each step of Eq.~\eqref{eq:quotient-hierarchy}: the layer-shifted lattice $C_{N/4}\square C_4$ yields $4^{N/4-1}$ labeled matrices yet only one topology ($S_{\rm label}=\Theta(N)\gg S_{\rm top}=0$, Theorem~\ref{thm:graph-labeling}); on the leaf-matched trees $H_N$, level probabilities for any fixed level-uniform input are independent of the matching ($S_{\rm top}=\Theta(N\log_2 N)\gg S_{\rm obs}=0$), whereas at $t=1/4$ site-resolved sampling from arbitrary input vertices distinguishes $2^{\Theta(N\log_2 N)}$ topologies at row-wise total-variation error $1/200$ and forces $\Theta(N)$ worst-case gates at unrestricted width (Corollary~\ref{cor:observable-resolution}).

\subsection{Efficient graph navigation through geometric structure}\label{sec:geometric-navigation}

Concrete scientific-computing meshes populate every regime of this entropy tower directly in supplied geometric coordinates.
Table~\ref{tab:graph-compiler-bounds} links regular grid boundaries, independent face masks, pruned and relabeled trees, distinct tree shapes, and coarse--fine adaptive-mesh interfaces to their reversible navigation circuits (detailed with exact Clifford+$T$ and $T$-gate counts for 19 worked instances in Appendix~\ref{app:geom-cases}, Tables~\ref{tab:geom-columns}--\ref{tab:geom-gates}).

\begin{table*}[t]
\centering\small
\setlength{\belowcaptionskip}{4pt}
\caption{Grid, tree, and adaptive-mesh navigation in supplied geometric coordinates.
Each sketch links a physical boundary or connectivity choice to a matrix entry; Appendix~\ref{app:geom-cases} gives the reversible Clifford+$T$ circuits and exact $T$-gate counts for 19 worked instances.}
\label{tab:graph-compiler-bounds}
\definecolor{geoaccent}{RGB}{19,91,103}
\tikzset{geoedge/.style={draw=black!66,line width=.58pt},
  geolight/.style={draw=black!43,line width=.32pt},
  geomove/.style={draw=geoaccent,line width=1.05pt,->,>=stealth},
  geosite/.style={circle,inner sep=0pt,minimum size=3.7pt,draw=black!80,
    line width=.55pt,fill=white},
  geonum/.style={circle,inner sep=0pt,minimum size=10pt,draw=black!75,
    line width=.55pt,fill=white,font=\fontsize{8}{9}\selectfont},
  geotext/.style={font=\fontsize{8}{9}\selectfont,inner sep=1pt}}
\newcommand{\geopanel}[1]{\begin{tikzpicture}[x=1cm,y=1cm,
  baseline=(current bounding box.center)]
  \path[use as bounding box] (0,0) rectangle (5.15,1.18);#1\end{tikzpicture}}
\newcommand{\geofamily}[2]{\textbf{#1}\par\smallskip{\footnotesize App.~\ref{#2}}}
\setlength{\tabcolsep}{4pt}
\renewcommand{\tabularxcolumn}[1]{m{#1}}
\begin{tabularx}{\textwidth}{@{}>{\raggedright\arraybackslash}m{.165\textwidth}
  >{\centering\arraybackslash}m{.308\textwidth}>{\raggedright\arraybackslash}X@{}}
\toprule
\textbf{Geometry} & \textbf{Sketch} & \textbf{What determines the matrix entry}\\
\midrule
\geofamily{Grid edges}{app:geom-grid}
&\geopanel{
  \foreach \z in {0,2.68}{
    \begin{scope}[shift={(\z,0)}]
      \foreach \j in {.39,.78}{\draw[geoedge] (.21,\j)--(1.89,\j);}
      \foreach \i in {.21,.77,1.33,1.89}{\draw[geoedge] (\i,.39)--(\i,.78);}
      \foreach \i in {.21,.77,1.33,1.89}{\foreach \j in {.39,.78}{\node[geosite] at (\i,\j) {};}}
    \end{scope}}
  \draw[geomove] (.84,.78)--(1.23,.78);
  \draw[geomove,dashed] (4.57,.85) .. controls (4.54,1.22) and (2.91,1.22) .. (2.89,.85);
  \node[geotext] at (1.05,.10) {open};
  \node[geotext] at (3.73,.10) {periodic in $x$};}
& An open edge ends at the last site.
A periodic edge joins it to the first site on the same row.
Each axis may use either rule.\\
\midrule
\geofamily{Cell-centered walls}{app:geom-wall}
&\geopanel{
  \foreach \z/\yg in {.15/.93,2.81/.32}{\begin{scope}[shift={(\z,0)}]
    \draw[geolight] (.03,.625)--(1.95,.625);
    \draw[geoedge,dashed] (.99,.26)--(.99,1.10);
    \draw[geoedge,draw=geoaccent,line width=.9pt] (.30,\yg)--(1.68,.93);
    \node[geosite] at (.30,\yg) {};\node[geosite,fill=black!80] at (1.68,.93) {};
    \end{scope}}
  \node[geotext] at (1.14,.10) {$u_g=u_0$};
  \node[geotext] at (3.80,.10) {$u_g=-u_0$};}
& At the wall (dashed), zero Neumann slope mirrors the cell value (filled dot) into the ghost (open dot).
Zero Dirichlet value reverses its sign.
Robin fixes a linear combination of value and normal slope.\\
\midrule
\geofamily{Labels along a face}{app:geom-mask}
&\geopanel{
  \foreach \yy/\txt/\bits in {.93/patch/{0,1,1,1,0,0},.59/parity/{1,0,1,0,1,0},.25/mask/{1,1,0,0,1,0}}{
    \node[geotext,anchor=east] at (1.50,\yy) {\txt};
    \foreach \bit [count=\i from 0] in \bits {
      \ifnum\bit=1 \def\geofill{geoaccent}\else\def\geofill{white}\fi
      \draw[draw=black!75,fill=\geofill,line width=.4pt] ({1.71+.44*\i},\yy-.12) rectangle ++(.44,.24);}}}
& Filled cells have a Dirichlet face, open cells a Neumann face.
An interval or parity rule determines the first two strips.
In the last strip every listed cell has its own independent bit.\\
\midrule
\geofamily{Tree paths}{app:geom-tree}
&\geopanel{
  \foreach \shiftx in {0,1.75}{\begin{scope}[shift={(\shiftx,0)}]
  \draw[geoedge] (.74,1.03)--(.38,.71)--(.15,.40) (.38,.71)--(.61,.40)
                 (.74,1.03)--(1.10,.71)--(.89,.40);
  \ifdim\shiftx pt=0pt \draw[geoedge] (1.10,.71)--(1.34,.40);
      \node[geosite] at (1.34,.40) {};
  \else \draw[geolight,dashed] (1.10,.71)--(1.34,.40);
      \draw[geoedge] (1.28,.34)--(1.40,.46) (1.28,.46)--(1.40,.34);\fi
  \foreach \pt in {(.74,1.03),(.38,.71),(1.10,.71),(.15,.40),(.61,.40),(.89,.40)}
    {\node[geosite] at \pt {};}\end{scope}}
  \draw[geoedge] (3.60,.70)--(4.81,.70);
  \foreach \i in {3.60,4.00,4.40,4.81}{\node[geosite] at (\i,.70) {};}
  \node[geotext] at (.74,.12) {complete};\node[geotext] at (2.49,.12) {pruned};
  \node[geotext] at (4.20,.12) {path};}
& A child appends one digit to a root path.
Pruning restricts the allowed strings, for example by forbidding adjacent ones.
Consecutive integer labels suffice for a single long path.\\
\midrule
\geofamily{Tree shape and labels}{app:geom-labels}
&\geopanel{
  \foreach \z/\rt/\lt/\rr in {.29/0/1/2,3.18/2/0/1}{
    \begin{scope}[shift={(\z,0)}]
    \draw[geoedge] (.18,.36)--(.79,.95)--(1.40,.36);
    \node[geonum] at (.79,.95) {\rt};\node[geonum] at (.18,.36) {\lt};
    \node[geonum] at (1.40,.36) {\rr};\end{scope}}
  \draw[geomove] (2.04,.64)--(2.91,.64);
  \node[geotext] at (2.48,.90) {$\pi$};}
& Attaching different subtrees can change the abstract tree.
Permuting the vertex numbers of one tree permutes the rows and columns of its adjacency matrix together.\\
\midrule
\geofamily{Coarse--fine faces}{app:geom-interface}
&\geopanel{
  \draw[geoedge] (1.00,.08) rectangle (3.02,1.10);
  \draw[geoedge] (2.01,.08)--(2.01,1.10);
  \draw[geolight] (2.515,.08)--(2.515,1.10) (2.01,.59)--(3.02,.59);
  \node[geosite] at (1.505,.59) {};
  \foreach \y in {.335,.845}{\draw[geomove] (1.56,.59)--(2.21,\y);
                              \node[geosite] at (2.262,\y) {};}
  \node[geotext,anchor=west] at (3.21,.845) {odd tangent};
  \node[geotext,anchor=west] at (3.21,.335) {even tangent};}
& One coarse face meets two fine cells.
A direction and one tangential parity bit select the fine neighbor and determine the return move.\\
\midrule
\geofamily{Patch placement}{app:geom-placement}
&\geopanel{
  \foreach \z/\ax/\ay in {.76/1/1,3.13/3/2}{\begin{scope}[shift={(\z,.06)},x=.128cm,y=.128cm]
    \fill[geoaccent!22] (\ax,\ay) rectangle ++(4,4);
    \foreach \i in {0,...,8}{\draw[geolight] (\i,0)--(\i,8) (0,\i)--(8,\i);}
    \draw[geoedge,line width=.9pt] (\ax,\ay) rectangle ++(4,4);
    \fill[black] (\ax,\ay) circle (1.35pt);
    \end{scope}}
  \node[geotext] at (2.45,.59) {or};}
& The dot locates the lower-left corner of a refinement patch.
A rule can generate all anchors.
Independently placed patches require records of their positions on each nonfinal level.\\
\bottomrule
\end{tabularx}
\end{table*}

\begin{corollary}[Geometric coordinates]\label{cor:connectivity-geometries}
Let $n=\lceil\log_2 N\rceil$ for $N$ vertices.
For a fixed-dimensional grid, a complete rooted tree of fixed arity, or a nested dyadic mesh with a fixed number of levels ($S_{\rm label}=0$), the supplied coordinates attain the routing floor on arbitrary wire pairs at $Q_{\rm cap}\in\{Q_n,\infty\}$: \begin{equation} G_*(Q_{\rm cap})=\Theta(n),\qquad V_*^{\rm all}(Q_{\rm cap})=\Theta\bigl(n\log_2(2+n)\bigr). \label{eq:cor-geom-coords} \end{equation}
For the independently anchored patches of Appendix~\ref{app:geom-placement}, the costs become $\Theta(n+r_{Q_{\rm cap}}(S))$ and $\Theta(n\log_2(2+n)+r_{Q_{\rm cap}}(S))$, where $S$ is the anchor packing entropy.
\end{corollary}

The mixed-boundary face in the third row of Table~\ref{tab:graph-compiler-bounds} illustrates fixed-label defect entropy directly on a uniform lattice.
Switching a single cell face from homogeneous Neumann to homogeneous Dirichlet adds $2$ to that cell's diagonal entry in $-h^2\Delta_h$ while leaving every hopping term fixed; $b$ independently assigned cells therefore carry $S_{\rm label}=b$ bits of pairwise $2$-separated operator entropy.
Whereas earlier circuits compile discrete Laplacians under prescribed boundary rules~\cite{geom_Kharazi2025,geom_BoutotDsouza2026}, treating the boundary mask as variable compiled data forces $\Theta(n+r_{Q_{\rm cap}}(b))$ arbitrary-pair gates and $\Theta(n^2+b)$ nearest-neighbor line spacetime (Proposition~\ref{prop:face-mask-rates}).
Likewise, Row~5 of Table~\ref{tab:graph-compiler-bounds} directly instantiates coordinate gauge versus unlabelled topology on binary trees (externally relabeled heaps with $S_{\rm label}=\Theta(N\log_2 N)$ and $S_{\rm top}=0$, versus distinct leaf-attached tree shapes with $S_{\rm top}=\Theta(N)$; Appendix~\ref{app:geom-labels}).

\section{Complexity Bounded by Analytic Regularity}\label{sec:analytic}

Section~\ref{sec:encodings} showed that encoding \emph{where} nonzero matrix entries occur can require $\Theta(N)$ circuit spacetime even when all nonzero entries equal one.
We now turn to \emph{what values} these entries take.
How can a matrix with $N$ or even $N^2$ distinct entries admit a block encoding of polylogarithmic circuit complexity?

Repeated matrix values provide one source of compressibility~\cite{lc_Sunderhauf2024}.
Here we identify another source in the analytic regularity of the underlying physical laws.
For sampled potentials and dense quadrature kernels, analytic regularity and approximation accuracy determine an effective Fourier bandwidth that remains fixed under grid refinement.
Once the grid resolves this bandwidth, the structural packing entropy saturates even as the number of distinct matrix entries continues to grow.

\subsection{Effective Fourier bandwidth of analytic potentials}\label{subsec:analytic-diagonals}

For a potential $f$ acting by pointwise multiplication on $X_M$, the sampled diagonal matrix is \begin{equation} F_f=\sum_{x\in X_M} f(x)\ket{x}\bra{x}, \label{eq:sampled-diagonal} \end{equation} extended by zero on unused binary addresses.
We quantify smoothness via strip analyticity.

\begin{definition}[Analytic coefficient class]\label{res:Definition-3.1}
Let $\mathbb{T}=\mathbb{R}/\mathbb{Z}$.
A periodic function $f$ on $\mathbb{T}^s$ ($s\ge 1$) is $(B,R)$-analytic if $\norm{\partial^\beta f}_\infty\le B R^{-|\beta|}\beta!$ for every multi-index $\beta$, where $B,R>0$, $|\beta|=\sum_i \beta_i$, and $\beta!=\prod_i \beta_i!$.
For fixed dimension $s$, the analytic classes $\mathcal{A}(B,R)$ form a two-parameter filtration under the coordinatewise order on $(B,1/R)$.
Indeed, if $B_1 \leq B_2$ and $R_1 \geq R_2$, then $\mathcal{A}(B_1,R_1) \subseteq \mathcal{A}(B_2,R_2)$.
\end{definition}

This filtration induces a resource hierarchy.
At fixed grid, absolute error, and common admissible normalization, the optimal worst-case circuit spacetime is nondecreasing under class inclusion, provided the access model and hardware are held fixed.
By Cauchy's estimates, Definition~\ref{res:Definition-3.1} is satisfied automatically whenever $f$ extends holomorphically to the strip $|\operatorname{Im} z_j|<R$ in each coordinate with $|f(z)|\le B$ throughout.
At logarithmic inverse relative tolerance $L=\ln(B/\epsilon)$, analyticity restricts the effective resolved spatial Fourier modes per register to \begin{equation} r=\bigl[\min\{M,\,1+L/R\}\bigr]^D. \label{eq:compact-r} \end{equation}
For the worst-case lower bound, discrete Fourier orthogonality on $X_M$ implies that every discrete Fourier coefficient of $f-g$ (normalized by $1/N$) has magnitude at most $\max_{x\in X_M}|f(x)-g(x)|=\norm{F_f-F_g}$.
Independently varying coefficients of distinct grid characters inside the $(B,R)$-analytic budget yields a family of real potentials carrying $\Omega_D(rL)$ bits of pairwise $2\epsilon$-separated data.
Combined with Eq.~\eqref{eq:packing-baseline}, this forces worst-case local spacetime $V_*=\Omega_D(\max\{n,rL\})$ at every admissible common normalization (Lemma~\ref{lem:analytic-all-grids}).

For the matching upper bound under the hypotheses of Theorem~\ref{thm:finite-grid-classification}, the compiler computes the truncated Fourier expansion classically on an oversampled grid of side $O(1+L/R)$ in $\widetilde{O}(r\,C_{\rm eval}(b))$ classical operations for function evaluation, folds frequencies congruent modulo $M$ to reduce the retained mode count to $O(r)$ without increasing the $\ell_1$ coefficient sum, and implements a direct Fourier linear combination of unitaries (LCU)~\cite{lc_Rosenkranz2025}: preparing the coefficient register, selecting bilinear Fourier phases on the address register, and unpreparing takes $O(r+n\log_2(2+r))$ arbitrary one- and two-qubit gates on $O(n)$ qubits.
Appendix~\ref{app:diagonal-compilers} also analyzes matching tensor Chebyshev~\cite{lc_Gilyen2019} and one-dimensional dyadic generalized quantum signal processing (GQSP)~\cite[Theorem~13]{lc_MotlaghWiebe2024} variants.

\subsection{Fourier compression of dense integral operators}\label{subsec:analytic-kernel-matrices}

The same information-theoretic scaling lifts cleanly to dense, full-rank integral operators.
Consider a jointly $(B,R)$-analytic kernel $f(x,y)$ on $\mathbb{T}^{2D}$ satisfying \begin{equation} \norm{\partial_x^\beta\partial_y^\gamma f}_\infty\le B R^{-(|\beta|+|\gamma|)}\beta!\gamma!, \label{eq:ak-analytic} \end{equation} and its quadrature matrix \begin{equation} A_f=\frac{1}{N}\sum_{x,y\in X_M} f(x,y)\ket{x}\bra{y}. \label{eq:ak-matrix} \end{equation}
Although the quadrature weight $1/N$ makes each individual matrix entry small, its action on normalized Fourier modes is exact and unattenuated.
Letting $U$ have orthonormal discrete Fourier columns $u_k(x)=e^{2\pi i k\cdot x}/\sqrt{N}$, a kernel $f_C(x,y)=\sum_{k,l} c_{kl}e^{2\pi i(k\cdot x-l\cdot y)}$ supported on distinct grid frequencies satisfies $A_{f_C}=UCU^\dagger$, hence \begin{equation} \norm{A_{f_C}-A_{f_{C'}}}=\norm{C-C'}\ge\max_{k,l}|c_{kl}-c'_{kl}|. \label{eq:compact-isometry} \end{equation}
Because every resolved input mode can couple independently to every resolved output mode without $1/N$ suppression, the packing in Appendix~\ref{app:kernel-proofs} carries $\Omega_D(r^2 L)$ bits at high precision, matching classical holomorphic metric-entropy asymptotics~\cite{lc_KT1959,lc_BandtlowNivoche2022}.
Imposing reality and symmetry identifies at most four positions per free coefficient, and adding a constant background $B/2$ makes every entry strictly positive while preserving all pairwise differences.

On the circuit side, if $D_k$ applies the diagonal phase $e^{2\pi i k\cdot x}$ and $\ket{s_M}$ is the uniform superposition over valid grid sites, then $\ket{u_k}\bra{u_l}=D_k\ket{s_M}\bra{s_M}D_l^\dagger$.
Preparing and projecting $\ket{s_M}$ generates the $1/N$ quadrature factor automatically (including non-dyadic $M$ via prefix-weighted binary trees).
Folding both frequency indices modulo $M$ yields $O(r^2+n\log_2(2+r))$ arbitrary gates on $O(n)$ qubits with $\widetilde{O}(r^2 C_{\rm eval}(b))$ classical function-evaluation cost under the hypotheses of Theorem~\ref{thm:finite-grid-classification} (Lemma~\ref{lem:kernel-all-grids}).

\paragraph{Classical tractability of stand-alone kernels.}
An important boundary follows immediately from Fourier truncation: whenever $r=\mathrm{poly}(\log_2 N)$ (the exact polylogarithmic-access regime below), the truncated kernel $\widetilde{A}_f=U_r\widehat{C}U_r^\dagger$ has explicit rank at most $r$ in the discrete Fourier basis, and the compiler already computes the $r\times r$ matrix $\widehat{C}$ classically.
For a Hermitian truncation and a normalized initial state $\psi=U_r a$ supported on the retained Fourier modes, the expectation of $O$ after evolution under $\widetilde{A}_f$ is $a^\dagger e^{it\widehat{C}} O_r e^{-it\widehat{C}}a$, where $O_r=U_r^\dagger O U_r$.
Given $a$, $\widehat{C}$, and $O_r$ in classical form, dense diagonalization evaluates this expectation in $O(r^3)$ arithmetic operations at fixed time and working precision.
For Hermitian $A_f$, replacing $A_f$ by $\widetilde{A}_f$ changes the expectation by at most $2|t|\,\|O\|\,\|A_f-\widetilde{A}_f\|$.

\subsection{Information saturation under grid refinement}\label{subsec:analytic-classification}

Combining both cases yields our complexity classification for analytic continuum operators.

\begin{theorem}[Finite-grid analytic spacetime]\label{thm:finite-grid-classification}
Consider $(B,R)$-analytic sampled potentials ($s=D,p=1$) or dense quadrature kernels ($s=2D,p=2$) on $N=M^D$ periodic grid sites in fixed dimension $D$.
Assume $0<\epsilon\le B/4$, $L=\ln(B/\epsilon)$, $M\ge\max\{L/R,4\}$, and \begin{equation} R\ge R_{\min}(L;s)\equiv\frac{L}{\max\bigl\{L,\,e^{L/(16s)}-2\bigr\}}. \label{eq:main-radius-threshold} \end{equation}
Define the Fourier information content $I_F=(1+L/R)^s L$.
\begin{enumerate}[label=\textup{(\roman*)}]
\item \emph{Bandwidth-dominated regime ($n\le I_F$).}
Optimal worst-case local spacetime satisfies $V_*(N;\alpha)=\Omega(I_F)$, while an explicit $O(n)$-qubit Clifford+$T$ chain circuit (compiled with $\widetilde{O}(r^p C_{\rm eval}(b))$ classical function-evaluation cost) achieves $V_*(N;\alpha_s)=\widetilde{O}(nI_F+n^2 L)$.
On bandwidth-matched grids with $n=O(\ln(2+L/R))$, the bounds match up to logarithmic factors: \begin{equation} V_*(N;\alpha_s)=\widetilde{\Theta}(I_F) \qquad\bigl(=\widetilde{\Theta}(R^{-s}L^{s+1})\text{ for }L\ge R\bigr). \label{eq:compact-matched} \end{equation}
\item \emph{Address-dominated regime ($n>I_F$).}
Addressing dominates the lower bound, $V_*(N;\alpha)=\Omega(n)$, while the same circuit achieves $V_*(N;\alpha_s)=\widetilde{O}(n^2 L)$ (leaving an oversampled-grid routing gap discussed in Sec.~\ref{subsec:open-problems}).
\end{enumerate}
Here $\widetilde{O},\widetilde{\Theta}$ suppress polylogarithmic factors in $2+L/R$ and $2+n$.
The lower bounds hold at every admissible common subnormalization $\alpha$ (already for real potentials and for real, symmetric, strictly positive kernels), and the upper bounds hold at the $N$-independent Fourier subnormalization \begin{equation} \alpha_s=B+2^s B\bigl[\coth^s(\pi R/2)-1\bigr]+\epsilon. \label{eq:compact-alpha} \end{equation}
\end{theorem}

\noindent\emph{Scope of the radius threshold.}
The condition $R\ge R_{\min}(L;s)$ in Eq.~\eqref{eq:main-radius-threshold} is solely a sufficient clean-proof hypothesis for the worst-case packing \emph{lower bound} (ensuring that sharing the analytic budget across Fourier modes loses at most $L/4$ bits per coefficient; see Appendix~\ref{app:analytic-proofs} and Fig.~\ref{fig:analytic-radius-threshold}, where the plateau $R_{\min}=1$ extends until $L\simeq 68.0$ for $s=1$ and $L\simeq 380.6$ for $s=4$).
Throughout this paper, we assume $0<\epsilon\le B/4$ and $R\ge R_{\min}(L;pD)$ [Eq.~\eqref{eq:main-radius-threshold}] whenever we invoke the $r^pL$ packing lower bound or its consequences.
By contrast, our Fourier LCU \emph{upper bound} and subnormalization $\alpha_s$ in Eq.~\eqref{eq:compact-alpha} hold unconditionally for \emph{every} $R>0$ and every $\epsilon>0$ (Lemma~\ref{lem:analytic-compilers}).

\begin{figure}[tbp]
\centering
\begin{tikzpicture}
\definecolor{cOne}{RGB}{27,89,137}
\definecolor{cTwo}{RGB}{163,72,12}
\definecolor{cFour}{RGB}{0,107,89}
\begin{axis}[
  width=.96\columnwidth,height=4.9cm,
  xmin=1,xmax=4,ymin=0.8,ymax=8.2,
  xlabel={Analytic radius $R$},
  ylabel={Fourier normalization $\alpha_s/B$},
  xtick={1,2,3,4},ytick={1,2,4,6,8},
  axis x line*=bottom,axis y line*=left,tick align=outside,
  axis line style={black!65},tick style={black!65},
  ymajorgrids,major grid style={black!12},
  label style={font=\small},tick label style={font=\footnotesize},
  legend columns=3,
  legend style={at={(0.5,1.03)},anchor=south,draw=none,fill=none,font=\footnotesize,column sep=6pt},
  every axis plot/.append style={no marks,line width=1.15pt},
  samples=120,
]
\addplot[cOne,domain=1:4]
  {1 + 2*(((exp(1.5707963*x)+exp(-1.5707963*x))/(exp(1.5707963*x)-exp(-1.5707963*x))) - 1) + 0.01};
\addlegendentry{$s=1$}
\addplot[cTwo,dashed,domain=1:4]
  {1 + 4*((((exp(1.5707963*x)+exp(-1.5707963*x))/(exp(1.5707963*x)-exp(-1.5707963*x)))^2) - 1) + 0.01};
\addlegendentry{$s=2$}
\addplot[cFour,dashdotted,domain=1:4]
  {1 + 16*((((exp(1.5707963*x)+exp(-1.5707963*x))/(exp(1.5707963*x)-exp(-1.5707963*x)))^4) - 1) + 0.01};
\addlegendentry{$s=4$}
\addplot[black!55,dotted,line width=.9pt,domain=1:4,forget plot] {1.01};
\node[anchor=south east,font=\scriptsize,black!70] at (axis cs:3.98,1.08) {Limit $(1+\epsilon/B)=1.01$};
\node[anchor=north east,font=\scriptsize,black!75] at (axis cs:3.95,7.85) {$\epsilon/B=0.01$};
\end{axis}
\end{tikzpicture}
\caption{Normalized Fourier subnormalization $\alpha_s/B$ from Eq.~\eqref{eq:compact-alpha} for $s=1,2,4$ at relative error $\epsilon/B=10^{-2}$ in the large-radius regime $R\ge 1$.
At $R=3$, $\alpha_4/B\simeq 1.0203$, and the normalized Fourier scales $\alpha_s/B$ converge exponentially to $1+\epsilon/B=1.01$ as $R\to\infty$.
For narrow strips $R\ll 1$, $\alpha_s/B=\Theta((4/(\pi R))^s)$ diverges polynomially in $1/R$, motivating $R$-independent alternatives such as 1D dyadic GQSP.}
\label{fig:fourier-normalization-radius}
\end{figure}
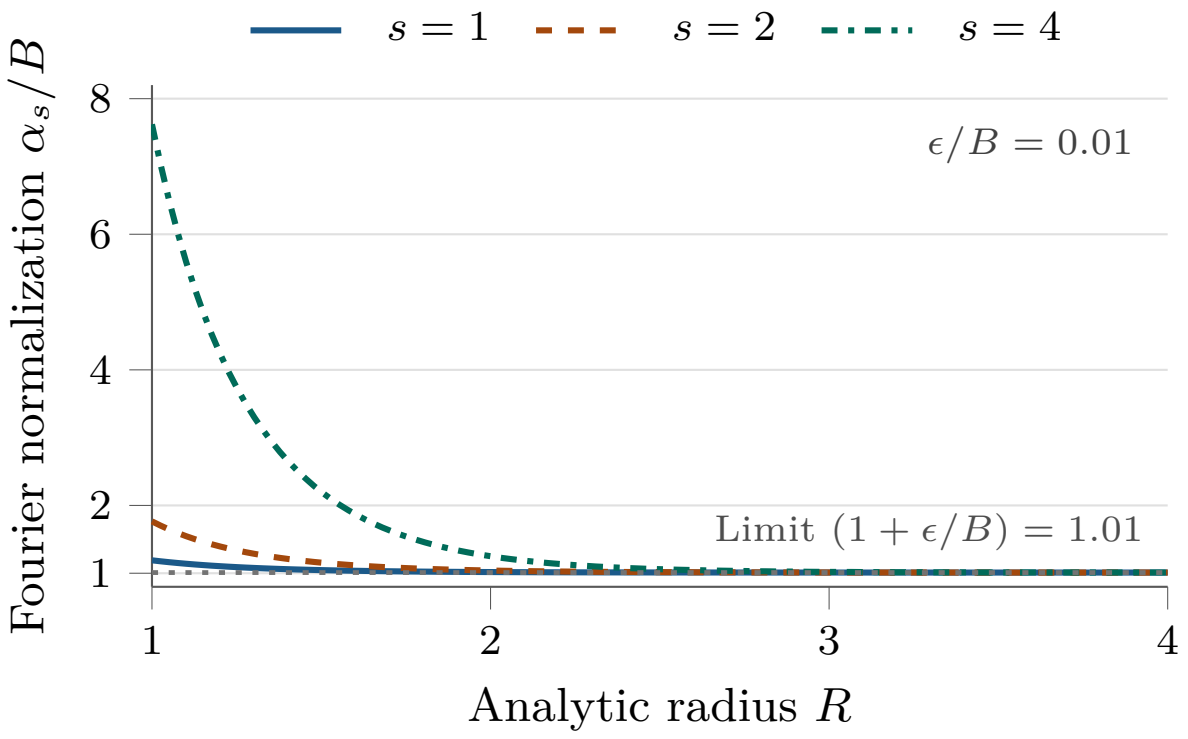

\paragraph{Subnormalization sharpness and small-$R$ tradeoffs.}
At fixed $(B,s,\epsilon)$, the certified Fourier scale $\alpha_s$ is independent of the grid size $N$ and converges exponentially to $B+\epsilon$ as $R\to\infty$ (Fig.~\ref{fig:fourier-normalization-radius}).
In both classes, the constant law $f\equiv B$ admits an exact block encoding at scale $B$ for every $R>0$.
However, for narrow analytic strips $R\ll 1$ (where $L/R\gg 1$ and the resolved bandwidth $r$ is large), $\coth(\pi R/2)\sim 2/(\pi R)$ causes the Fourier LCU scale to grow as $\alpha_s=\Theta(B[4/(\pi R)]^s)$.
Because downstream QSVT and qubitization algorithms pay $\alpha\cdot V$ multiplicatively, operating at $\alpha_s$ incurs an extra $R^{-s}$ query penalty at small $R$ even when per-call spacetime matches Eq.~\eqref{eq:compact-matched}.
In one dimension ($s=1$), dyadic GQSP (Lemma~\ref{lem:analytic-compilers}\textup{(ii)}) resolves this tradeoff completely: because GQSP requires only $|p_K(z)|\le 1$ on the unit circle $|z|=1$ (real $x\in\mathbb{T}$) rather than a bound on $\sum_k|\widehat{f}_k|$, rescaling $p_K$ achieves an $R$-independent subnormalization $(1+\eta)\norm{f}_\infty$ (or $2B$ directly in Lemma~\ref{lem:analytic-compilers}\textup{(ii)}) on a single signal ancilla while retaining the matching per-call spacetime $\widetilde{O}(R^{-1}L^2)$ on bandwidth-matched grids (Appendix~\ref{app:diagonal-compilers}).

\paragraph{Saturation under refinement and polylogarithmic-access criterion.}
Across general grid sizes $M\ge 2$, the mode-packing complexity obeys the exact identity $r^p L=\min\{N^p L,\,I_F\}$.
It grows as $N^p L$ on coarse grids until $M\ge M_{\rm sat}\equiv\lceil 1+L/R\rceil$ resolves the effective Fourier bandwidth, saturates at $I_F$ for all finer grids, and crosses over to addressing cost $n$ once $n>I_F$ ($N>2^{\lfloor I_F\rfloor}$).
For any fixed $(B,R)$-analytic potential at fixed accuracy $\epsilon$, the same truncated Fourier expansion serves every refined grid in $O(n^2\log_2(2+n))$ local spacetime after gate synthesis (Appendix~\ref{app:fine-circuit-forms}).
Together, Lemmas~\ref{lem:analytic-all-grids} and~\ref{lem:kernel-all-grids}(i) establish that uniform block encoding across the class in worst-case local spacetime polynomial in $n=\lceil\log_2 N\rceil$ \emph{requires} $r^p L=n^{O(1)}$ at every admissible common subnormalization, and at the Fourier scale $\alpha_s$ this condition is also \emph{sufficient} (within an $O(n^2)$ factor of the packing floor for every $M\ge 2$).
Conversely, in the unresolved regime $r=N$, even one call forces $\Omega(NL)$ spacetime for potentials and $\Omega(N^2 L)$ for quadrature kernels.

\section{Block-Encoding Cost Governed by Coupling Structure}\label{sec:generative}

Sections~\ref{sec:encodings} and~\ref{sec:analytic} examined \emph{where} nonzero matrix entries occur and \emph{what values} they take.
We now turn to \emph{how} different degrees of freedom are coupled.
Many physical operators couple $q$ internal degrees of freedom, such as orbitals, spins, or conserved fields, across $\Lambda$ heterogeneous relations.
Even when each coupling channel admits an efficient block encoding, how does the collective coupling structure determine the circuit cost and subnormalization of the full operator?

We first establish a minimax principle for assembling heterogeneous operator blocks, showing that the optimal worst-case subnormalization is governed by the spectral norm of the matrix of blockwise scale bounds (Sec.~\ref{subsec:assembly-tools}).
We then demonstrate why algebraic rank alone cannot predict block-encoding complexity (Sec.~\ref{subsec:rank-failure}).
Finally, we combine reversible transport, analytic coefficient encoding, and spectral assembly into a general multi-field compiler (Sec.~\ref{subsec:local-compiler}).
For independently varying analytic channels with disjoint matrix supports, we establish nearly tight spacetime bounds exhibiting an unavoidable $q^2\Lambda$ dependence.

\subsection{Optimal subnormalization from blockwise norm bounds}\label{subsec:assembly-tools}

When combining $q^2$ block-encoded suboperators $A_{\mu\nu}$ across internal fields, naive blockwise LCU pays $\sum_{\mu,\nu}c_{\mu\nu}$ and Frobenius-weighted Gram assembly pays $\norm{\mathcal{C}}_{\rm F}$, both inflating subnormalization unnecessarily on sparse or structured sector couplings.
Generalizing Perron--Frobenius eigenvector weighting from scalar symmetric quantum walks~\cite{lc_Childs2010} and weighted sparse embeddings~\cite{lc_Gilyen2019} to reducible, heterogeneous, non-Hermitian operator blocks yields a unique minimax subnormalization alongside a matching spectral error envelope.

\begin{proposition}[Optimal normalization from blockwise bounds]\label{res:Proposition-5.2}
Suppose the $q^2$ operator blocks $A_{\mu\nu}$ admit controlled block encodings with nonnegative scale bounds $\mathcal{C}=(c_{\mu\nu})\ne 0$ ($c_{\mu\nu}=0$ only for exact zero blocks), absolute error bounds $\mathcal{E}=(e_{\mu\nu})$, and gate counts $G_{\mu\nu}$.
Weighting row and column preparations by the Perron--Frobenius singular vectors of each connected bipartite component of $\mathcal{C}$ assembles $(A_{\mu\nu})$ with \begin{equation} \begin{gathered} \alpha=\norm{\mathcal{C}}_{\rm op},\qquad e\le\norm{\mathcal{E}}_{\rm op},\\ G=O\!\left(q^2+\sum_{c_{\mu\nu}>0}G_{\mu\nu}\right). \end{gathered} \label{eq:original-15} \end{equation}
For exact blocks, $\norm{\mathcal{C}}_{\rm op}$ is the smallest subnormalization guaranteed across all matrices obeying the blockwise bounds $\mathcal{C}$ (saturated by $\mathcal{C}\otimes I$).
\end{proposition}

Choosing row and column preparation amplitudes $r_{\mu\nu},s_{\mu\nu}$ with $r_{\mu\nu}s_{\mu\nu}=c_{\mu\nu}/\norm{\mathcal{C}}_{\rm op}$ and orthogonal failure flags (Appendix~\ref{app:assembly-proof}) reuses local workspace across all blocks.
On a field superposition with component norms $z_\nu=\norm{v_\nu}$, the $\mu$th output error is at most $(\mathcal{E}z)_\mu$, yielding $\norm{\Delta A\,v}\le\norm{\mathcal{E}}_{\rm op}\norm{v}$; thus uniform per-block error $\delta=\epsilon/(qW)$ produces total relation error at most $q\delta$.

\subparagraph{Numerical stability for near-reducible envelopes.}
Proposition~\ref{res:Proposition-5.2} is exact in exact arithmetic for every nonnegative matrix $\mathcal{C}$.
For finite-precision classical preprocessing on near-reducible or weakly coupled multi-sector envelopes (where exact Perron--Frobenius entries $u_\mu,v_\nu$ can become exponentially small in $q$), adding a uniform regularization floor $\eta/q$ to $\mathcal{C}$ before computing $u,v$ bounds $\min_\mu u_\mu$ and $\min_\nu v_\nu$ below by $\eta/(q\alpha')$ while increasing $\alpha$ by at most $\eta$, where $\alpha'$ is the regularized norm.
Only the singular vectors and the normalization use the regularized envelope. The numerators in Eq.~\eqref{eq:original-17} retain the original $c_{\mu\nu}$ (Appendix~\ref{app:assembly-proof}).

\subsection{Failure of algebraic rank as a quantum cost descriptor}\label{subsec:rank-failure}

Classical matrix compression often equates low algebraic rank with efficiency, yet algebraic rank is neither sufficient nor necessary for low quantum block-encoding complexity:
\begin{enumerate}
\item \emph{Rank one can force $\Omega(N)$ spacetime.}
Rank-one, norm-one sign outer products $A_z=N^{-1/2}\ket{z}\bra{0}$ ($z\in\{-1,+1\}^N$ chosen with pairwise Hamming distance $>N/4$) carry $\Omega(N)$ bits of pairwise separated operator entropy and force worst-case local spacetime $V_*=\Omega(N)$ at scale $\alpha=1$ and $\epsilon<1/4$ (Remark~\ref{rem:rank-one}).
A classical low-rank factorization is never a quantum resource certificate unless factor preparation is charged.
\item \emph{Rank $\Theta(N)$ can cost two parallel gates.}
Conversely, the antipodal two-orbital hop $H_N=X_{\rm orb}\otimes U_{\rm sh}^{N/2}$ has an exact $(1,0,0)$ block encoding with two parallel single-qubit $X$ gates (depth $1$, width $n+1$), yet any approximation within operator error $<1$ forces off-diagonal block rank at least $N/4$ ($N/2$ with both orbitals retained) across contiguous spatial quarters---and any direct unit-vector outer-product encoding of that spatial block~\cite[Lemma~3.4]{lc_Nguyen2022} pays nuclear-norm scale $\Omega(N)$ (Proposition~\ref{prop:diametric-orbital-rank}).
\end{enumerate}

\subsection{The spacetime cost of independent coupling channels}\label{subsec:local-compiler}\label{subsec:fixed-analytic-channels}

Combining the reversible partial injections of Sec.~\ref{sec:encodings}, the analytic diagonals of Sec.~\ref{sec:analytic}, and the spectral-envelope assembly of Proposition~\ref{res:Proposition-5.2} yields a general multi-field compiler.

\begin{definition}[Local analytic operator]\label{res:Definition-5.1}
Consider $N$ sites with $n=\Theta(\log_2 N)$ address bits, $q$ retained fields, and $\Lambda$ relations.
Site coordinates $x(I)$ admit the clean $O(n)$-gate Fourier access of Lemma~\ref{lem:analytic-compilers}\textup{(i)}.
For relation $\lambda$ and field pair $(\mu,\nu)\in E_\lambda$, let $F_{\lambda\mu\nu}$ be the sampled diagonal of a classically supplied $(B,R)$-analytic function at $x(I)$, and let partial injection $g_{\lambda\mu\nu}$ have transport $G_{\lambda\mu\nu}\ket{I}=\ket{g_{\lambda\mu\nu}(I)}$ on its domain and zero elsewhere, with clean forward/inverse maps and validity tests using $O(C_g)$ gates ($C_g\ge n$) and $w_g$ work qubits.
Set \begin{equation} A_\lambda=\sum_{(\mu,\nu)\in E_\lambda}\ket{\mu}\bra{\nu}\otimes G_{\lambda\mu\nu}F_{\lambda\mu\nu}, \label{eq:original-4} \end{equation} allow $\mathcal{A}_\lambda\in\{A_\lambda,A_\lambda^\dagger\}$, and form \begin{equation} A=\sum_{\lambda=1}^{\Lambda} w_\lambda\mathcal{A}_\lambda,\qquad W=\sum_{\lambda=1}^{\Lambda}|w_\lambda|>0. \label{eq:original-5} \end{equation}
A nonnegative matrix $B_\lambda$ gives entrywise analytic bounds at radius $R$ (each at most $B$), vanishing on absent blocks.
\end{definition}

\begin{theorem}[Local-rule compiler]\label{res:Theorem-5}
For the local analytic operator $A$ of Definition~\ref{res:Definition-5.1}, set $k_R=1+R^{-1}\ln(2+qWB/\epsilon)$ and $b_D=1+2^D[\coth^D(\pi R/2)-1]$.
Given the coefficient laws and reversible moves, $A$ admits an error-$\epsilon$ block encoding with \begin{equation} \alpha_A\le b_D\sum_{\lambda=1}^{\Lambda}|w_\lambda|\,\norm{B_\lambda}_{\rm op}+\epsilon\le b_D qWB+\epsilon, \label{eq:original-7} \end{equation} and arbitrary-gate count, serial depth, and total width satisfying \begin{align} G_A,\,T_{\rm serial}&=\widetilde{O}\!\left(q^2\Lambda\bigl[C_g+k_R^D\bigr]\right), \label{eq:original-8}\\ Q_A&=O\!\left(w_g+\log_2(Nq\Lambda)+D\log_2(1+k_R)\right), \label{eq:original-9} \end{align} where $\widetilde{O}$ suppresses logarithmic factors in $2+qWB/\epsilon$ and $2+R^{-1}$.
\end{theorem}

At fixed field count, relation count, weights, analytic certificate, and accuracy, Theorem~\ref{res:Theorem-5} compiles $A$ in $O(C_g)$ gates and $O(w_g+\log_2 N)$ width, composing directly with the geometric navigation circuits of Sec.~\ref{sec:encodings} while preserving spectral-envelope weights (Appendix~\ref{app:generative-compilation}).
For instance, on a two-orbital chain with onsite diagonal bound $B_v$, orbital mixing bound $B_u$, and diagonal forward hopping bound $B_t$, Proposition~\ref{res:Proposition-5.2} gives spectral-envelope norms $B_v+B_u$ and $B_t$---contributing $B_t$ per hopping direction rather than the Frobenius norm $\sqrt{2}B_t$ (Appendix~\ref{app:orbital-example}, Eq.~\eqref{eq:original-38}).

The factor $q^2\Lambda$ in Eq.~\eqref{eq:original-8} is information-theoretically unavoidable whenever channels vary independently, because structural packing entropies add across disjoint matrix supports.
For $\Lambda$ distinct translations $P_\lambda$ on $\mathbb{Z}_M^D$, define the family $\mathfrak{A}_{\rm tr}$ of operators \begin{equation} A_{\boldsymbol f}=\sum_{\lambda,\mu,\nu}\ket{\mu}\bra{\nu}\otimes P_\lambda F_{f_{\lambda\mu\nu}} \label{eq:fixed-family} \end{equation} with $q^2\Lambda$ independently specified real $(B,R)$-analytic coefficient laws at common scale \begin{equation} \alpha_{\rm tr}=b_D q\Lambda B+\epsilon. \label{eq:fixed-normalization} \end{equation}

\begin{theorem}[Spacetime for independent analytic channels]\label{thm:fixed-connectivity}
Fix $D\ge 1$, $B>0$, $0<R\le 1$, and $L=\ln(B/\epsilon)\ge 16D\ln(2+L/R)$.
On the grid $M=2^{\lceil\log_2(4L/R)\rceil}$, $N=M^D$, take $q\ge 1$ and $1\le\Lambda\le N$ with $\ln(2q\Lambda)\le c_0 L$ for fixed $c_0>0$.
For the family $\mathfrak{A}_{\rm tr}$ in Eq.~\eqref{eq:fixed-family}, optimal worst-case local spacetime obeys \begin{equation} V_*(\mathfrak{A}_{\rm tr};\alpha_{\rm tr},\epsilon)=\widetilde{\Theta}\bigl(q^2\Lambda R^{-D}L^{D+1}\bigr), \label{eq:fixed-joint-bounds} \end{equation} with no logarithmic loss in the lower bound and at most an $O([1+\log_2(2q\Lambda)+\log_2(2+L/R)]^2)$ factor in the upper bound.
\end{theorem}

Because the $\Lambda$ translations have disjoint matrix supports, differing in any single channel $(\lambda,\mu,\nu)$ isolates a separated matrix element, raising the scalar packing size $P_{\rm an}$ to $P_{\rm an}^{q^2\Lambda}$ (Appendix~\ref{app:fixed-connectivity-proof}).

\ifdefined\PhysicalApplicationsInput
  \PhysicalApplicationsInput
\else
\section{From Operator Access to Physical Simulation}\label{sec:hamiltonian-simulation}

We connect per-call circuit cost and subnormalization to two physical applications.
Sections~\ref{subsec:general-ham-sim}--\ref{subsec:osc-analytic-mass} develop Hamiltonian simulation bounds and apply them to BQP-complete families of coupled harmonic oscillators.
Section~\ref{sec:applications} treats continuum PDE Jacobians and uses all-to-all diffusion to compare two encodings of the same flux stencil.

\subsection{Simulation complexity from analytic coupling laws}\label{subsec:general-ham-sim}

Consider a Hermitian operator on $N$ sites with $q$ internal states per site ($\ket{x,\nu}=\ket{x}\otimes\ket{\nu}$): \begin{subequations}\label{eq:collective-coupling-class} \begin{equation} H=\sum_x\sum_{y\in\mathcal{N}(x)}\ket{y}\bra{x}\otimes T_{yx},\qquad T_{xy}=T_{yx}^\dagger, \label{eq:hopping-site-blocks} \end{equation} with site degree $d_{\max}=\max_x|\mathcal{N}(x)|$.
Under analytic coupling rules, relation $\lambda$ contributes forward site blocks \begin{equation} \bigl[A_{yx}^{(\lambda)}\bigr]_{\mu\nu}=f_{\lambda\mu\nu}(z_x)\,\mathbf{1}_{\{y=g_{\lambda\mu\nu}(x)\}}, \label{eq:hopping-site-rule} \end{equation} \end{subequations} where $z_x$ is the $D$-dimensional coordinate of site $x$, each relation contributes $w_\lambda A_{yx}^{(\lambda)}$ or $w_\lambda(A_{xy}^{(\lambda)})^\dagger$ with analytic bound matrices $B_\lambda$ (entrywise at most $B$) at radius $R$, and clean move circuits obey Definition~\ref{res:Definition-5.1}.
For matching lower bounds, consider the periodic-grid Hermitian hopping family on $\mathbb{Z}_M^D$ with $q^2\Lambda$ independent real $(B,R)$-analytic forward functions across $2\Lambda$ distinct shifts $\{\pm s_1,\ldots,\pm s_\Lambda\}$: \begin{equation} \bigl[T_{j+s_\lambda,j}\bigr]_{\mu\nu}=f_{\lambda\mu\nu}(j/M),\qquad T_{j,j+s_\lambda}=T_{j+s_\lambda,j}^\dagger. \label{eq:hermitian-analytic-hopping} \end{equation}

\begin{corollary}[Simulation from analytic coupling rules]\label{cor:collective-couplings}
\emph{(i) Transition probabilities.}
For the analytic input in Eq.~\eqref{eq:collective-coupling-class} and absolute operator error $\eta>0$, put $b_D=1+2^D[\coth^D(\pi R/2)-1]$ and $k_\eta=1+R^{-1}\ln(2+qWB/\eta)$.
Then $H$ admits a controlled block encoding with \begin{equation} \begin{aligned} \alpha&\le\bar{\alpha}_\eta=b_D\sum_\lambda |w_\lambda|\,\norm{B_\lambda}_{\rm op}+\eta,\\ G_\eta&=\widetilde{O}\!\left(q^2\Lambda[C_g+k_\eta^D]\right),\\ Q_\eta&=O\!\left(w_g+\log_2(Nq\Lambda)+D\log_2(1+k_\eta)\right). \end{aligned} \label{eq:hopping-call-resources} \end{equation}
For $0<\xi,\beta<1$ and $|t|\eta\le\xi/16$, $P(t)=|\bra{o}e^{-iHt}\ket{i}|^2$ can be estimated to additive error $\xi$ with confidence at least $1-\beta$ using $O(1+\bar{\alpha}_\eta|t|+\ln(1/\xi))$ controlled qubitization/GQSP walks per shot and $N_{\rm shots}=\lceil 2\xi^{-2}\ln(2/\beta)\rceil$ independent shots.

\emph{(ii) Optimal Hamiltonian access.}
For the Hermitian hopping family in Eq.~\eqref{eq:hermitian-analytic-hopping}, under the hypotheses of Theorem~\ref{thm:fixed-connectivity} with $0<\eta\le B/4$, $L=\ln(B/\eta)$, and common scale $\alpha_H=2b_D q\Lambda B+\eta$, optimal worst-case local spacetime obeys \begin{equation} V_*(\{H_{\boldsymbol f}\};\alpha_H,\eta)=\widetilde{\Theta}\bigl(q^2\Lambda R^{-D}L^{D+1}\bigr). \label{eq:hopping-joint-access} \end{equation}
\end{corollary}

\paragraph{Conditional walk-count separations.}
Within the bounded-polynomial walk model---where the simulator implements a bounded real-interval polynomial $p(\widetilde{H}/\alpha)$ of a Hermitian approximation $\widetilde{H}$ obeying $\norm{H}+\norm{\widetilde{H}-H}=O(g)$---reproducing an orthogonal transition ($\langle o|i\rangle=0$, $P(t)-\xi=\Omega(1)$) at fixed $\xi$ and $g|t|=\Theta(1)$ takes $O(1)$ walks per shot when $\alpha=O(g)$, yet requires $\Omega(\alpha/g)$ walks per shot whenever $\alpha/g\to\infty$ (Appendix~\ref{app:collective-bounds}).
In particular, any physical-basis monomial LCU approximating $H$ within error $\delta$ requires $\alpha\ge(|\bra{v}H\ket{j}|-\delta)_+/\norm{v}_\infty$, forcing $\alpha=\Omega(g\sqrt{K})$ whenever a localized basis state couples with strength $\Omega(g)$ to a delocalized collective mode satisfying $\norm{v}_\infty=O(K^{-1/2})$.
Likewise, $r$ non-overlapping strong intercluster couplings force a nuclear-norm scale $\Omega(r g/d_{\max}^2)$ for any direct unit-vector outer-product encoding of the intercluster block~\cite[Lemma~3.4]{lc_Nguyen2022}.

\subsection{BQP-complete energy estimation with analytic masses}\label{subsec:osc-analytic-mass}

We first test our continuum and collective-subnormalization laws on a provably BQP-complete physical simulation task.
Consider a network of $N=2^n$ coupled classical harmonic oscillators with zero initial displacements and only two masses given nonzero initial velocity.
At time $t$, we measure the fraction $P_v(t)$ of total energy $E$ present as kinetic energy at target oscillator $v$.
For a bounded-degree family with unit masses, bounded spring constants, and $\mathrm{poly}(n)$-size neighbor and spring circuits, distinguishing $P_v(t)\ge 1/\mathrm{poly}(n)$ from $P_v(t)\le e^{-\sqrt{n}}$ at polynomially bounded $t$ is BQP-complete~\cite[Theorem~3]{osc_Babbush2023}.

Let $m_j=m(x_j)$ at $x_j=j/N$, $\mathcal{M}=\operatorname{diag}(m_j)$, and $C_{\rm inc}$ be the oriented incidence matrix with spring weights $\sqrt{\kappa_e}$ (including wall pinning).
Writing $p=\mathcal{M}^{1/2}\dot{u}$ and $z=C_{\rm inc}^{\mathsf T}u$, Newton's equation $\mathcal{M}\ddot{u}=-C_{\rm inc}C_{\rm inc}^{\mathsf T}u$ maps to the first-order Schr\"odinger equation $i\partial_t\ket{\psi(t)}=H\ket{\psi(t)}$ with \begin{equation} \begin{gathered} H=\begin{pmatrix}0&B\\B^{\mathsf T}&0\end{pmatrix},\qquad B=\mathcal{M}^{-1/2}C_{\rm inc},\\ P_v(t)=\frac{m_v\dot{u}_v(t)^2}{2E}=|\bra{v_{\rm m}}e^{-iHt}\ket{\psi(0)}|^2. \end{gathered} \label{eq:osc-main-readout} \end{equation}
Factoring $B=m_{\min}^{-1/2}D_f C_{\rm inc}$ with $D_f=\operatorname{diag}(f(x_j))$ and $f(x)=\sqrt{m_{\min}/m(x)}$, the incidence encoding of $C_{\rm inc}$ attains subnormalization $\alpha_C=\sqrt{2d_{\max}\kappa_{\max}}$ (where $d_{\max}$ bounds incident springs including pinning)~\cite{osc_Babbush2023}; hence encoding $D_f$ at scale $a_f$ yields total scale $a_f\alpha_{\rm osc}$ with $\alpha_{\rm osc}=\sqrt{2d_{\max}\kappa_{\max}/m_{\min}}$.
Here $m_{\min}$ and $m_{\max}$ denote the extrema of $m$ on $\mathbb T$.

To separate classical hardness from quantum circuit comparison cleanly, we analyze three complementary regimes.

\paragraph{1. Exact BQP-completeness certificate inside the analytic-mass class.}
Let $A_0=4I-W$ be the unit-mass stiffness matrix of Ref.~\cite{osc_Babbush2023} ($\sum_{j\ne i}W_{ij}\le 2\sqrt{2}$).
For any fixed positive analytic mass law with contrast $\chi=m_{\max}/m_{\min}<2$, setting intersite springs $\kappa_{ij}=W_{ij}\sqrt{m_i m_j}$ and pinning springs $\kappa_i^{\rm pin}=4m_i-\sum_{j\ne i}\kappa_{ij}>0$ yields stiffness $F=\mathcal{M}^{1/2}A_0\mathcal{M}^{1/2}$ (Appendix~\ref{app:osc-analytic-mass}).
Mass-weighted coordinates $y=\mathcal{M}^{1/2}u$ then obey \begin{equation} \ddot{y}=-A_0 y,\qquad P_v(t)=\dot{y}_v(t)^2/(2E). \label{eq:osc-main-equivalence} \end{equation}
Launching the two input sites with their original mass-weighted velocities reproduces the exact BQP-complete signal $P_v(t)$ at the same site and time.
Even when a classical algorithm is given this reduction explicitly and changes variables to $y=\mathcal{M}^{1/2}u$, solving $\ddot{y}=-A_0 y$ remains BQP-complete; thus smooth analytic masses do \emph{not} make coupled oscillators classically tractable.
Because a competing \emph{quantum} compiler supplied with this specific reduction rule can also exploit Eq.~\eqref{eq:osc-main-equivalence} to eliminate $D_f$, we benchmark our mass-block circuits separately on general spring networks where springs are \emph{not} engineered to cancel $\mathcal{M}^{-1/2}$.

\paragraph{2. Mass-block compilation on general simple-spring networks.}
Consider a physical spring network with simple or uniform springs $\kappa_e$ and a smooth nonconstant analytic mass profile $m(x)$, where $\mathcal{M}^{-1/2}F\mathcal{M}^{-1/2}$ carries site-dependent off-diagonal entries $-\kappa_{ij}/\sqrt{m_i m_j}$ and does not reduce to a unit-mass stencil.
When $f(x)=\sqrt{m_{\min}/m(x)}$ has nonnegative Fourier coefficients (summing to $f(0)=1$), Lemma~\ref{lem:analytic-compilers}\textup{(i)} encodes $D_f$ at \emph{exact unit scale} $a_f=1$: for the sinusoidal mass $m(x)=m_0[1-\rho\cos(2\pi x)]$ ($0<\rho<1$), at $\rho=1/4$ ($\chi=5/3<2$) just 21 Fourier modes achieve uniform error below $2.8\times 10^{-7}$.
An exact closed-form circuit follows for the three-mode analytic profile ($\chi=16/9<2$) \begin{equation} m(x)=m_{\min}\left[\frac{8}{7+\cos(2\pi x)}\right]^2, \label{eq:osc-main-exact-mass} \end{equation} whose mass factor $D_f=\frac{14}{16}I+\frac{1}{16}D_++\frac{1}{16}D_-$ ($D_\pm\ket{j}=e^{\pm 2\pi i j/N}\ket{j}$) has exact Fourier weights $(14/16,1/16,1/16)$.
Four selector qubits realize $D_f$ at unit scale using at most $2n$ singly-controlled single-qubit phase gates and $O(1)$ additional gates on $n+O(1)$ qubits (40 controlled phases at $N=2^{20}$).
Moreover, at target block error $\delta$, omitting the low-order address bits $\ell<n-b_{\rm ph}$ with $b_{\rm ph}=\lceil\log_2(4\pi/\delta)\rceil$ perturbs $D_\pm$ by at most $\sum_{\ell<n-b_{\rm ph}}2\pi\cdot 2^{\ell-n}<\delta/2$, reducing the phase count further to $2\min\{n,b_{\rm ph}\}=O(\log_2(1/\delta))$ independent of $N$ once $n>b_{\rm ph}$, and synthesizing to $O(\min\{n,b_{\rm ph}\}\log_2(2+b_{\rm ph}/\delta))$ Clifford+$T$ gates.

For a \emph{generic} $(B,R)$-analytic positive mass profile whose $f(x)$ has sign-changing Fourier coefficients, direct Fourier LCU can incur subnormalization $a_f=\sum_k|\widehat{f}_k|>1$ (inflating $\alpha_{\rm osc}$ relative to reversible arithmetic).
Strict inequality holds exactly when the nonzero Fourier terms cannot all align in phase at any one point. For $f(x)=(7-\cos(2\pi x))/8$, $a_f=1$ despite two negative coefficients, since all terms align at $x=1/2$.
However, because $\norm{f}_{L^\infty(\mathbb{T})}=1$ by construction regardless of complex-strip bounds or Fourier signs, 1D dyadic GQSP (Lemma~\ref{lem:analytic-compilers}\textup{(ii)}, rescaling the unit-circle polynomial $p_K(z)$ by $1+\eta$ with $\eta>\delta/2$) encodes $D_f$ for \emph{every} smooth 1D analytic positive mass law at near-unit scale $a_f=1+\eta$ (independent of $R$) using only a \emph{single} signal~ancilla and $O(K_f\min\{n,\log_2(K_f/\delta)\})$ controlled phases---completely eliminating coherent $b$-bit fixed-point registers and inverse-square-root arithmetic.

\begin{table*}[t]
\centering\small
\caption{Comparison of quantum implementations of the smooth analytic mass factor $D_f=\operatorname{diag}(\sqrt{m_{\min}/m(j/N)})$ on $N=2^n$ oscillators at target block error $\delta$ ($b=\Theta(\log_2(1/\delta))$ precision bits).
Total oscillator subnormalization is $a_f\alpha_{\rm osc}$ with $\alpha_{\rm osc}=\sqrt{2d_{\max}\kappa_{\max}/m_{\min}}$, and all methods incur the same spring-incidence cost $G_{\rm spr}$ per call.}
\label{tab:osc-comparison}
\setlength{\tabcolsep}{3.5pt}
\begin{tabularx}{\textwidth}{@{}>{\raggedright\arraybackslash}p{.215\textwidth}>{\raggedright\arraybackslash}p{.135\textwidth}>{\raggedright\arraybackslash}p{.215\textwidth}>{\raggedright\arraybackslash}p{.14\textwidth}>{\raggedright\arraybackslash}X@{}}
\toprule
\textbf{Mass-factor circuit} & \textbf{Mass scale $a_f$} & \textbf{Gates per call ($G_f$)} & \textbf{Extra ancillas} & \textbf{Mechanism \& scope}\\
\midrule
Entrywise diagonal rotations~\cite{osc_Luangsirapornchai2025} & Exact $1$ & $N=2^n$ addressed rotations ($2^{20}$ at $N=2^{20}$) & $O(1)$ & Unstructured table of $N$ masses; exponential in $n$.\\
\addlinespace[2pt]
Reversible fixed-point oracle (cf.~\cite{osc_Babbush2023}) & Exact $1$ & $\mathrm{poly}(n,b)$ Toffolis ($\Theta(b^2)$ schoolbook / $\widetilde{O}(b)$ fast mult.) & $\Omega(b)$ fixed-point registers & Coherently evaluates $m(x_j)$, $1/\sqrt{\cdot}$, comparator/rotation, and uncomputes; arbitrary poly-computable $m(x)$.\\
\addlinespace[2pt]
Fourier LCU (\textbf{this work}, Eq.~\eqref{eq:osc-main-exact-mass}) & Exact $1$ (pos.\ Fourier); $\sum_k|\widehat{f}_k|\ge 1$ in general & $\le 2\min\{n,b_{\rm ph}\}$ ctrl.\ phases (3-mode); $O(K_f+b\log_2 K_f)$ general & $4+O(1)$ (3-mode); $O(\log_2 K_f)$ general & Factors $e^{\pm 2\pi i k x_j}$ into single-bit phases; eliminates coherent $1/\sqrt{\cdot}$ arithmetic.\\
\addlinespace[2pt]
1D dyadic GQSP (\textbf{this work}, Lem.~\ref{lem:analytic-compilers}\textup{(ii)}) & $1+\eta$ (or $2$), indep.\ of $R$ & $O(K_f\min\{n,\log_2(K_f/\delta)\})$ ctrl.\ phases & $1$ signal ancilla & Unit-circle polynomial in $D_1$; near-optimal $\alpha_{\rm osc}$ for \emph{every} smooth 1D analytic $m(x)$ with zero $b$-bit registers.\\
\bottomrule
\end{tabularx}
\end{table*}

Table~\ref{tab:osc-comparison} summarizes these tradeoffs.
Combining the unit-scale three-mode mass block with qubitized GQSP (Corollary~\ref{cor:collective-couplings}\textup{(i)}), each shot costs \begin{equation} O\!\left(G_{\rm io}+\bigl[1+\alpha_{\rm osc}|t|+\ln(1/\xi)\bigr](G_{\rm spr}+\min\{n,b_{\rm ph}\})\right) \label{eq:osc-main-gates} \end{equation} arbitrary one- and two-qubit gates ($O(\xi^{-2}\ln(2/\beta))$ shots), where $G_{\rm spr}$ charges controlled spring access and walk reflections and $G_{\rm io}$ charges preparation and readout.

\paragraph{3. Collective spring ports under $K$-replica splitting.}
The same observable exhibits a clean subnormalization separation in the microscopic basis.
Splitting selected base sites into $K$ synchronized replicas ($m_i/K$, $\kappa_{ij}/(s_i s_j)$, $\kappa_i^{\rm pin}/K$, leaving launch and detector sites unsplit) preserves $P_v(t)$ identically.
Collective incidence ports prepare uniform replica superpositions using $O(\log_2 K)$ extra gates and maintain $O(1)$ subnormalization in $K$.
By contrast, across an order-one bond between an unsplit and a split site, any microscopic monomial LCU approximating the full Hamiltonian requires $\alpha=\Omega(\sqrt{K})$, and uniform sparse access requires $\alpha=\Theta(K)$ (Appendix~\ref{app:osc-analytic-mass}).
This comparison isolates the subnormalization penalty paid by basis-agnostic microscopic encodings on the replicated Hilbert space; for synchronized initializations, direct symmetry reduction to the base network also achieves $K$-independent evolution cost.

\subsection{Block-encoding complexity of PDE Jacobians}\label{sec:applications}

Turning from unitary dynamics to continuum PDEs, a finite-difference stencil or finite-volume flux balance specifies which neighboring cell values enter a discrete residual and with what geometric and material weights---defining the linear generator $J_h$ directly, or the Jacobian $J_h=D\mathcal{R}_h(\bar{u})$ obtained by linearizing a nonlinear residual $\mathcal{R}_h$ around a supplied reference state $\bar{u}$.
Compiling $J_h$ via Theorem~\ref{res:Theorem-5} pairs analytic stencil or flux derivatives with reversible mesh moves: coordinate shifts on uniform grids and subface-split partial injections across coarse--fine adaptive-mesh interfaces (Proposition~\ref{res:Proposition-C.3}).

\begin{corollary}[Block encodings of local Jacobians]\label{cor:pde-interface}
Let $J_h$ be a finite-difference or finite-volume Jacobian with fixed spatial dimension and field count, a bounded number of stencil relations, and $(B_h,R_h)$-analytic coefficients including physical mesh weights, with $R_h\ge R_0>0$ independent of $h$.
Given the coordinate and coefficient access of Definition~\ref{res:Definition-5.1} and polylogarithmic gate and workspace costs for the forward/inverse moves and validity tests, $J_h$ admits an error-$\epsilon$ block encoding with \begin{equation} \begin{aligned} \alpha_{J_h}&=O(B_h+\epsilon),\\ G_{J_h},\,Q_{J_h}&=\operatorname{poly}\!\bigl(\log_2 N,\,\log_2(2+B_h/\epsilon)\bigr). \end{aligned} \label{eq:pde-summary} \end{equation}
One controlled call encodes $I-\Delta t J_h$ at subnormalization at most $1+|\Delta t|\alpha_{J_h}$ and absolute error at most $|\Delta t|\epsilon$.
\end{corollary}

The shifted block $I-\Delta t J_h$ supplies the system matrix for a backward-Euler solve.
For forward evolution of $\dot{u}_h=J_h u_h$ via Schr\"odingerization~\cite{JinLiuYu2024,JinLiuMaPengYu2025}, the controlled encoding of $J_h$ and its adjoint yield the two Hermitian components $(J_h+J_h^\dagger)/2$ and $(J_h-J_h^\dagger)/(2i)$ used in the dilated Hamiltonian (Appendix~\ref{app:pde-proof}).

Corollary~\ref{cor:pde-interface} treats the field count as fixed.
To see how the assembly envelope affects the normalization as $q$ grows, consider a finite-volume flux that couples every pair of fields.
Let $u(x,\tau)$ describe $q\ge2$ conserved concentration perturbations on the unit circle, with quadratic free energy $\tfrac12\int u^{\mathsf T}u\,dx$.
The symmetric Onsager mobility $K(x)$ relates all concentration gradients to the fluxes $-K(x)\partial_xu$~\cite{pde_Onsager1931}.
Let $M=\binom q2$, choose a strength $c>0$ per unordered pair, and write $s_q=(q-1)c$ for the total cross-coupling strength per row.
We take \begin{equation} \begin{aligned} \partial_\tau u&=\partial_x\!\left(K(x)\partial_x u\right),\\ K_{aa}(x)&=\kappa_0\rho s_q,\\ K_{ab}(x)=K_{ba}(x)&=\kappa_0 c\cos(2\pi\nu_{ab}x),\quad a<b . \end{aligned} \label{eq:cross-continuum} \end{equation}
Here $0\le a,b<q$, $\kappa_0>0$, and $\rho>1$.
At fixed $c$ the $M$ pair strengths sum to $\kappa_0Mc=\Theta(q^2)$.
Diagonal dominance places the spectrum of $K(x)/(\kappa_0s_q)$ in $[\rho-1,\rho+1]$ for every $q$ and $x$.
The model thus keeps the ellipticity ratio bounded while the number of couplings grows.

Take $N=2^n$ cells of width $h=1/N$, centered at $(j+1/2)h$, with faces at $jh$.
For positive integer harmonics let $\nu_{\max}=\max_{a<b}\nu_{ab}$ and take $N>2\nu_{\max}$.
With $U_{\rm sh}\ket j=\ket{j+1\bmod N}$ and $D_h=(I-U_{\rm sh})/h$, define $\mathcal D_h=I_q\otimes D_h$ and $K_h=\sum_jK(jh)\otimes\ket j\bra j$.
The conservative flux stencil is \begin{equation} J_h=-\mathcal D_h^\dagger K_h\mathcal D_h . \label{eq:cross-generator} \end{equation}
Both encodings use the same face data and encode each difference at its exact scale $2/h$.
Their normalization ratio for $J_h$ therefore depends only on how they assemble the mobility $K_h$.

\begin{figure*}[!tbp]
\centering
\begingroup
\definecolor{qfieldblue}{RGB}{30,84,130}
\definecolor{qfieldorange}{RGB}{161,70,21}
\pgfplotstableread{
q env fDistinct fShared normCoarse normFine ratioDistinct ratioShared excessCoarse excessFine
2 12 12 12 11.99624297107 11.99812137521 1 1 0.0313183797 0.0156576578
4 36 48 36 35.95615209903 35.97806308765 1.333333333333 1 0.1219482576 0.0609730221
8 84 168 84 83.56640123671 83.78245632754 2 1 0.5188673401 0.2596530133
12 132 352 132 130.4341292873 131.2102896935 2.666666666667 1 1.200506893 0.6018661405
16 180 600 180 176.1950828199 178.066180165 3.333333333333 1 2.159491127 1.08601186
24 276 1288 276 263.2398318819 269.3515432204 4.666666666667 1 4.847354607 2.468319543
32 372 2232 372 343.2881102781 356.4369627062 6 1 8.363787985 4.366280415
48 564 4888 564 483.5799338355 515.6855458166 8.666666666667 1 16.63014954 9.368975837
64 756 8568 756 608.8029161281 655.9926275314 11.33333333333 1 24.17811741 15.24519762
}\qfielddata
\pgfplotsset{qfieldaxis/.style={/pgfplots/.cd,
  width=\linewidth,height=5.15cm,
  xmin=-1,xmax=67,xtick={2,16,32,48,64},xlabel={Number of fields $q$},
  axis lines*=left,axis line style={black!65},tick align=outside,
  tick style={black!65},minor tick num=0,ymajorgrids=true,
  grid style={black!14,line width=0.3pt},label style={font=\small},
  tick label style={font=\footnotesize},legend cell align=left,
  legend style={at={(0.025,0.98)},anchor=north west,draw=none,
    fill=white,font=\footnotesize,cells={anchor=west},inner sep=2pt},
  clip marker paths=false}}
\begin{minipage}[t]{.487\linewidth}
\small\textbf{(a)}\enspace Normalization by harmonic assignment\par\smallskip
\centering
\begin{tikzpicture}
\begin{axis}[qfieldaxis,ymin=0.45,ymax=12.2,ytick={1,3,5,7,9,11},
  ylabel={Scale ratio $\alpha_{\rm F}/\alpha_{\rm env}$}]
\addplot[qfieldblue,very thick,domain=2:64,samples=2,forget plot] {(x+4)/6};
\addplot[qfieldorange,thick,dashed,domain=2:64,samples=2,forget plot] {1};
\addplot[qfieldorange,only marks,mark=square*,mark size=2.6pt,
  mark options={solid,fill=white},forget plot] table[x=q,y=ratioShared]{\qfielddata};
\addplot[qfieldblue,only marks,mark=*,mark size=1.85pt,forget plot]
  table[x=q,y=ratioDistinct]{\qfielddata};
\addlegendimage{qfieldblue,very thick,mark=*,mark size=1.8pt}
\addlegendentry{Distinct harmonics}
\addlegendimage{qfieldorange,thick,dashed,mark=square*,mark size=2.1pt,
  mark options={solid,fill=white}}
\addlegendentry{Shared harmonic}
\end{axis}
\end{tikzpicture}
\end{minipage}\hfill
\begin{minipage}[t]{.487\linewidth}
\small\textbf{(b)}\enspace Envelope and generator norm\par\smallskip
\centering
\begin{tikzpicture}
\begin{axis}[qfieldaxis,ymin=-0.75,ymax=26,ytick={0,5,10,15,20,25},
  ylabel={Envelope excess (\%)}]
\addplot[qfieldblue,very thick,mark=*,mark size=1.9pt]
  table[x=q,y=excessCoarse]{\qfielddata};
\addlegendentry{$N=4096$ cells}
\addplot[qfieldorange,thick,dashed,mark=square*,mark size=2.2pt,
  mark options={solid,fill=white}] table[x=q,y=excessFine]{\qfielddata};
\addlegendentry{$N=8192$ cells}
\end{axis}
\end{tikzpicture}
\end{minipage}
\endgroup
\caption{All-to-all diffusion with $\rho=2$ and unit cross-coupling strength per unordered pair.
(a) Lines give the exact Fourier-to-envelope normalization ratios $(q+4)/6$ and $1$.
Markers use spectral norms of the sampled Fourier coefficient matrices and field envelope at $N=4096$.
(b) With distinct harmonics, the excess is $100(\alpha_{\rm env}/\|J_h\|-1)$.
Markers use the largest eigenvalue of the full $qN$-dimensional matrix $-J_h$.
Lines join measured values.
Both meshes resolve every assigned harmonic, up to $\nu_{\max}=2016$ at $q=64$.}
\label{fig:qfield-scaling}
\end{figure*}
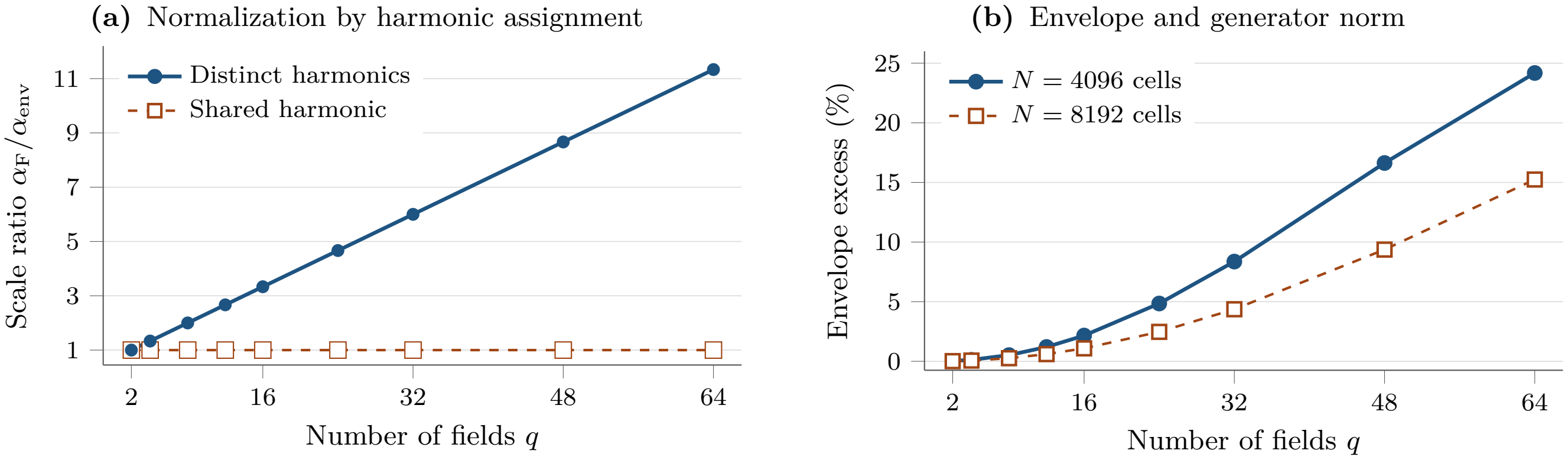

In the field basis, each off-diagonal cosine block admits a unit-scale encoding before multiplication by $\kappa_0 c$.
The matrix $\mathcal C_q$ of block scales is therefore $K(0)$.
It is nonnegative with constant row sum $\kappa_0s_q(\rho+1)$ and Perron vector $\mathbf1/\sqrt q$.
Proposition~\ref{res:Proposition-5.2} yields \begin{equation} \begin{aligned} \|K_h\|=\|\mathcal C_q\|&=\kappa_0s_q(\rho+1),\\ \alpha_{\rm env}&=4\|\mathcal C_q\|/h^2 . \end{aligned} \label{eq:cross-envelope} \end{equation}
The coefficient equality holds on every grid because the face $j=0$ attains the row sum.

For the Fourier-mode LCU, group all pairs that carry the same harmonic $\ell$ before assigning LCU weights.
Let $A_\ell$ be the $q\times q$ adjacency matrix of that set of unordered pairs and $C_\ell$ the diagonal face matrix with entries $\cos(2\pi\ell j/N)$.
The expansion is \begin{equation} K_h/\kappa_0=\rho s_q I_{qN}+c\sum_\ell A_\ell\otimes C_\ell . \label{eq:cross-fourier} \end{equation}
The two opposite phase unitaries encode $C_\ell$ at its norm of one.
Giving each field coefficient its spectral norm yields \begin{equation} \alpha_{\rm F}=\frac{4\kappa_0}{h^2} \left(\rho s_q+c\sum_\ell\|A_\ell\|\right). \label{eq:qfield-fourier-scale} \end{equation}
When each pair has its own harmonic, each $A_\ell$ swaps two fields and vanishes on the others, so $\|A_\ell\|=1$.
When all pairs share one harmonic, the single adjacency matrix is $\mathbf1\mathbf1^{\mathsf T}-I_q$ with norm $q-1$.
Equations~\eqref{eq:cross-envelope} and~\eqref{eq:qfield-fourier-scale} give the exact gain \begin{equation} \frac{\alpha_{\rm F}}{\alpha_{\rm env}}= \begin{cases} (\rho+q/2)/(\rho+1),&\text{distinct harmonics},\\ 1,&\text{shared harmonic}. \end{cases} \label{eq:dense-gain} \end{equation}
For distinct harmonics the Fourier sum counts all $M$ pairs, while the field envelope counts the $q-1$ neighbors of one field.
At fixed $c$, $\rho$, and $\kappa_0$, the corresponding generator scales are $\Theta(q^2/h^2)$ and $\Theta(q/h^2)$, giving a $\Theta(q)$ gain.
Rescaling $c$ to $1/(q-1)$ keeps the physical row strength fixed and leaves the gain unchanged.
Among equal-strength coupling graphs at the same ellipticity margin, the complete graph attains the largest gain.
A star gives a gain of order $\sqrt q$ (Appendix~\ref{app:cross-diffusion}, Eq.~\eqref{eq:dense-graph-bound}).
The distinct assignment uses modes $1$ to $M$, hence its bandwidth grows with $q$ and the grid must satisfy $N>q(q-1)$.
The circuit uses this explicit harmonic rule.

Figure~\ref{fig:qfield-scaling} tests this prediction at $\rho=2$ and $c=1$.
At $q=64$, the $2{,}016$ pair profiles give measured generator scales of $756\kappa_0/h^2$ by field assembly and $8{,}568\kappa_0/h^2$ by distinct-mode LCU.
The ratio is $34/3$ and the shared-harmonic control gives one.
The envelope exceeds the measured norm of $J_h$ by $24.18\%$ on $4096$ cells and $15.25\%$ on $8192$ cells.
Table~\ref{tab:cross-diffusion-norm} gives a refinement test at $q=16$.
Appendix~\ref{app:cross-diffusion} proves asymptotic sharpness when $\nu_{\max}/N\to0$ and gives a circuit that groups couplings by field displacement and also attains the envelope.

The choice of assembly also affects the backward-Euler solve in Corollary~\ref{cor:pde-interface}.
Uniform positivity of $K_h$ gives exactly $q$ spatially constant null modes of $J_h$.
Thus $I-\Delta t J_h$ has smallest singular value one for $\Delta t>0$, and adding the identity gives inverse normalized gap $z=1+\Delta t\,\alpha$.
For distinct harmonics set $t_h=4\Delta t\,\kappa_0s_q/h^2$.
The ratio tends to the inverse gain, \begin{equation} \frac{z_{\rm env}}{z_{\rm F}}= \frac{1+t_h(\rho+1)}{1+t_h(\rho+q/2)} \longrightarrow \frac{\rho+1}{\rho+q/2}\quad(t_h\to\infty) \label{eq:cross-gap} \end{equation} at fixed $q$.
This changes the leading normalized-gap factor in the certified query bound at fixed solution accuracy~\cite{Dalzell2024Shortcut}.
Direct classical application of the dense field stencil costs $O(Nq^2)$ arithmetic operations.
At fixed $q$ a cyclic block-tridiagonal solve costs $O(N)$, while both unpreconditioned quantum gap bounds grow as $\Theta(N^2)$ at fixed $\Delta t$.
Circuit cost, preparation, and readout enter the end-to-end comparison discussed in Sec.~\ref{subsec:open-problems}.

For normalized initial data $\psi$, Jensen's inequality gives \begin{equation} \|e^{\tau J_h}\psi\|^2\ge \exp[-2\tau\langle\psi,(-J_h)\psi\rangle]. \label{eq:jensen-survival} \end{equation}
The cell-centered cosine $\psi_j=\sqrt{2/N}\cos[2\pi(j+1/2)h]\ket0$ in one field has initial energy $4\kappa_0\rho s_q h^{-2}\sin^2(\pi h)\le4\pi^2\kappa_0\rho s_q$.
The resulting survival bound is uniform in mesh size, and also in field count when the diffusion time $\tau\kappa_0s_q$ is held fixed.

\fi
\section{Discussion and Outlook}\label{sec:discussion}
\label{subsec:principles}

We have identified two complementary principles governing the cost of quantum operator access.
The information a task must resolve and the resources needed to route it coherently constrain the circuit cost per call.
The organization and factorization of physical couplings govern the achievable subnormalization and thereby influence the number of calls.
Together, these principles explain how analytic regularity can enable efficient access to dense operators and how different ways of assembling the same couplings can lead to substantially different query costs.

The connectivity separations suggest two routes around the input bottleneck in quantum simulation.
Choosing vertex labels that expose a simple navigation rule can reduce the cost of access, provided that state preparation and readout remain efficient in those coordinates (Theorem~\ref{thm:graph-labeling}).
Even when the full adjacency matrix is expensive to encode under every labeling, the observable may be insensitive to the very information that makes access costly.
For quantum walks on trees with matched leaves, a single circuit can sample the final tree level without loading the matching.
At fixed evolution time and accuracy, measuring the level instead of the individual vertex reduces the optimal worst-case gate count from $\Theta(N)$ to $\Theta(\log N)$ with unrestricted workspace (Corollary~\ref{cor:observable-resolution}).
An important open question is whether the information that makes an operator expensive to encode can be separated from the information that makes its dynamics difficult to predict classically.

\label{subsec:speedup-audit}
The same structure that simplifies quantum access can also facilitate classical prediction.
For example, the Fourier representation of an analytic kernel permits efficient classical evolution within the retained modes when the initial state and observable are available in that basis (Sec.~\ref{subsec:analytic-kernel-matrices}).
In the compensated oscillator networks, kinetic-energy estimation remains BQP-complete even when the change to mass-weighted coordinates is available to both quantum and classical algorithms (Sec.~\ref{subsec:osc-analytic-mass}).
A fair assessment of a proposed exponential speedup must therefore give both algorithms the same physical inputs and require the same accuracy.
The comparison must account for the cost per call, the number of calls, and the costs of preprocessing, state preparation, and readout.

\label{subsec:open-problems}
On finely resolved grids, it remains open whether improved routing can close the gap between the linear lower bound and the nearly quadratic upper bound on circuit spacetime in the address length.
For coupled diffusion, a useful next step is to determine how much of the gain in subnormalization translates into shorter runtimes once conditioning and fault-tolerant circuit costs are included.
The oscillator networks offer a complementary way to explore the role of measurement resolution.
By extending the kinetic-energy measurement from a single site to progressively larger regions, one could track how the quantum and classical costs of predicting the same observable change with resolution.
Of particular interest is whether coarse graining can simplify the quantum circuit well before it yields an efficient classical description of the measured dynamics.

\begin{acknowledgments}
This work has been supported by the National Natural Science Foundation of China (Grant No. 12404564) and the Anhui Province Science and Technology Innovation (Grant Nos. 202423s06050001 and 202423r06050002).
\end{acknowledgments}

\section*{Data and Code Availability}
Appendix~\ref{app:cross-diffusion} specifies the full flux stencil, harmonic assignments, and spectral checks for Fig.~\ref{fig:qfield-scaling} and Table~\ref{tab:cross-diffusion-norm}.
The figure data are embedded in the manuscript source.
The accompanying Python script reproduces the field-count sweep using NumPy and SciPy.
The companion scripts for the geometric circuits (Tables~\ref{tab:geom-columns}--\ref{tab:geom-gates}) and the oscillator truncation checks (Sec.~\ref{subsec:osc-analytic-mass}) will be made publicly available upon publication.

\appendix
\numberwithin{equation}{section}

\section{Notation and Block-Encoding Arithmetic}\label{app:nomenclature}

\subsection{Unified notation}

Tables~\ref{tab:notation} and~\ref{tab:notation-applications} collect symbols used across sections; proof-local symbols are defined where they occur.
Spatial dimension $D\ge 1$ is fixed and finite throughout all asymptotic bounds.

\begin{table*}[tp]
\centering\small
\caption{Main-text notation for circuit resources, graph connectivity, and analytic operators.}
\label{tab:notation}
\begin{tabularx}{\textwidth}{@{}>{\raggedright\arraybackslash}p{.31\textwidth}>{\raggedright\arraybackslash}X@{}}
\toprule
\textbf{Symbol} & \textbf{Meaning}\\
\midrule
\multicolumn{2}{@{}l}{\textit{Block encodings and circuit resources}}\\
$A$, $U$, $(\alpha,a,\epsilon)$ & The unitary $U$ encodes $A$ at subnormalization $\alpha$ with $a$ zero-initialized ancillas and absolute operator-norm error at most $\epsilon$.\\
$\norm{\cdot}_{\rm op}$, $e$ & Spectral operator norm and absolute encoding error in the block-composition rules.\\
$N$, $n$ & Number of sites or vertices and number of address qubits $n=\lceil\log_2 N\rceil$.\\
$G$, $Q$, $T$, $V$, $V_*$ & Logical gate count, allocated qubits, circuit depth, spacetime $V=QT$, and optimal worst-case spacetime.\\
$Q_{\rm cap}$, $Q_n$ & Width cap and logarithmic-width choice $Q_n=\Theta(n)$, with $Q_{\rm cap}=\infty$ denoting unrestricted workspace.\\
$G_*(Q_{\rm cap})$, $V_*^{\rm all}(Q_{\rm cap})$ & Optimal worst-case gate count and spacetime for arbitrary-pair Clifford+$T$ circuits at the stated width.\\
$G_{\rm arb}$, $G_{\rm fin}$, $V_{\rm chain}$ & Arbitrary one- and two-qubit gate count, synthesized Clifford+$T$ gate count, and nearest-neighbor chain spacetime.\\
$P$, $S$, $S_{\rm eff}$ & Number of targets in an operator-norm packing, its entropy $S=\log_2 P$ in bits, and packing entropy at the resolution of the specified task.\\
$b$, $C_{\rm eval}(b)$ & Precision in bits and classical cost of evaluating a supplied coefficient to absolute error $2^{-b}$.\\
$\sigma_{\min}(A)$, $\Gamma_*$ & Smallest singular value of $A$ and inverse surviving norm in nonunitary evolution.\\
\addlinespace[3pt]
\multicolumn{2}{@{}l}{\textit{Graph connectivity}}\\
$A_G$, $g_\lambda$, $D_\lambda$, $\mathcal{V}$ & Unit-weight adjacency and the partial moves $g_\lambda:D_\lambda\to\mathcal{V}$ on valid vertex addresses.\\
$\operatorname{Rot}_G$, $P_\Phi$, $p$ & Port rotation map, clean tagged navigation involution, and exponent in the classical $O(n^p)$ navigation-time bound.\\
$d_{\max}$, $\alpha_{d_{\max}}$, $\alpha_\Lambda$ & Maximum degree and exact encoding scales obtained by rounding the degree bound or the number $\Lambda$ of moves up to a power of two.\\
$B_{\rm tab}$, $r_{Q_{\rm cap}}(x)$, $K_{Q_{\rm cap}}$ & Hardwired table bits per instance, grouped-lookup rate for $x$ bits, and number of elementary gate instructions at the width cap.\\
$N_h$, $U_{\rm sh}$, $E$, $e$, $A_E$ & Half-ring size $N_h=N/2$, cyclic shift, set of antipodal chord positions, chord count $e=|E|$, and resulting hopping matrix.\\
$\mathcal{R}_e$, $k$, $S_e$ & Family of placements of $e$ chords, smaller count $k=\min\{e,N_h-e\}$, and placement entropy $S_e=\log_2\binom{N_h}{e}$.\\
$\mathcal{F}$, $P_{\mathcal{F}}$, $V_x(\mathcal{F})$ & Allowed placement family, its cardinality, and worst-case line spacetime for navigation ($x=\mathrm{nav}$) or block encoding ($x=\mathrm{be}$).\\
$G_\epsilon^{\rm nav}$, $G_\epsilon^{\rm be}$, $\overline{G}_\epsilon^{\rm be}$ & Gate counts for clean navigation, block encoding in supplied labels, and block encoding minimized over vertex relabelings.\\
$S_{\rm label}$, $S_{\rm top}$, $S_{\rm obs}$ & Base-two logarithms of the counts of labeled graphs ($|\mathcal F|$), represented topologies ($|\mathcal T|$), and response laws for the allowed preparations and readouts ($|\mathcal O|$).\\
$G$, $T$, $O$, $K$ & In the graph entropy decomposition, the labeled graph, its topology, its response law, and a graph invariant such as the bond count.\\
$L_N$, $H_N$ & In the relabeling results, the layered cycle product and the marked binary tree with matched leaves.\\
\addlinespace[3pt]
\multicolumn{2}{@{}l}{\textit{Analytic potentials and quadrature kernels}}\\
$D$, $M$, $X_M$ & Fixed spatial dimension, grid points per axis, and periodic grid of $N=M^D$ sites.\\
$\mathcal{A}(B,R)$, $B$, $R$ & Analytic coefficient class, amplitude bound, and analyticity radius in the derivative bounds.\\
$p$, $s$, $F_f$, $A_f$ & A sampled diagonal potential $F_f$ uses $(p,s)=(1,D)$ and a quadrature matrix $A_f$ with entries $f(x,y)/N$ uses $(p,s)=(2,2D)$.\\
$L$, $r$, $I_F$ & Logarithmic precision $L=\ln(B/\epsilon)$, effective Fourier mode count per register $r=[\min\{M,1+L/R\}]^D$, and Fourier information content $I_F=(1+L/R)^s L$.\\
$R_{\min}(L;s)$, $M_{\rm sat}$, $\alpha_s$ & Sufficient radius threshold for the packing lower bound, grid side at Fourier saturation, and Fourier LCU subnormalization.\\
\bottomrule
\end{tabularx}
\end{table*}

\begin{table*}[tp]
\centering\small
\caption{Main-text notation for coupled operators and their physical applications.}
\label{tab:notation-applications}
\begin{tabularx}{\textwidth}{@{}>{\raggedright\arraybackslash}p{.31\textwidth}>{\raggedright\arraybackslash}X@{}}
\toprule
\textbf{Symbol} & \textbf{Meaning}\\
\midrule
\multicolumn{2}{@{}l}{\textit{Coupled operators and Hamiltonian simulation}}\\
$q$, $\Lambda$, $E_\lambda$ & Number of internal fields, number of spatial relations, and set of active field pairs $(\mu,\nu)$ for relation $\lambda$.\\
$A_\lambda$, $\mathcal{A}_\lambda$, $w_\lambda$, $W$ & Forward relation operator, its selected orientation ($A_\lambda$ or $A_\lambda^\dagger$), its weight, and total absolute weight $W=\sum_\lambda|w_\lambda|$.\\
$F_{\lambda\mu\nu}$, $g_{\lambda\mu\nu}$, $G_{\lambda\mu\nu}$ & Sampled coefficient diagonal, partial site map, and corresponding transport operator for one relation and field pair.\\
$C_g$, $w_g$, $B_\lambda$ & Gate budget and work qubits for reversible moves and validity tests, and matrix of entrywise analytic bounds for one relation.\\
$\mathcal{C}=(c_{\mu\nu})$, $\mathcal{E}=(e_{\mu\nu})$, $G_{\mu\nu}$ & Matrices of block scale bounds and absolute error bounds, and gate count for controlled encoding of block $A_{\mu\nu}$.\\
$k_R$, $b_D$, $\alpha_A$ & Fourier cutoff parameter, dimension-dependent Fourier scale factor, and subnormalization for the assembled local operator.\\
$G_A$, $T_{\rm serial}$, $Q_A$ & Arbitrary gate count, serial depth, and total qubit count for the compiled local operator.\\
$P_\lambda$, $A_{\boldsymbol f}$, $\mathfrak{A}_{\rm tr}$ & Grid translation, operator assembled from independently chosen coefficient functions, and family of such operators.\\
$\alpha_{\rm tr}$, $\alpha_H$ & Common encoding scales for independent translation channels and for the Hermitian hopping family, respectively.\\
$H$, $T_{yx}$, $t$, $P(t)$ & Hamiltonian, hopping block from site $x$ to site $y$, evolution time, and transition probability from the prepared state to the measured state.\\
$\eta$, $k_\eta$, $\bar{\alpha}_\eta$, $G_\eta$, $Q_\eta$ & Hamiltonian encoding error, corresponding Fourier cutoff parameter, certified scale bound, gate count, and qubit count per controlled call.\\
$\xi$, $\beta$, $N_{\rm shots}$ & Additive error tolerance for an estimated probability, allowed failure probability, and number of independent measurement shots.\\
\addlinespace[3pt]
\multicolumn{2}{@{}l}{\textit{Coupled oscillators}}\\
$\mathcal{M}$, $C_{\rm inc}$, $B$ & Diagonal mass matrix with entries $m_j$, oriented incidence matrix weighted by $\sqrt{\kappa_e}$, and mass-weighted incidence block $B=\mathcal{M}^{-1/2}C_{\rm inc}$.\\
$D_f$, $a_f$, $\alpha_C$, $\alpha_{\rm osc}$ & Diagonal mass factor for $f(x)=\sqrt{m_{\min}/m(x)}$, its encoding scale, the spring-incidence scale, and the base oscillator scale giving total scale $a_f\alpha_{\rm osc}$.\\
$E$, $P_v(t)$, $\chi$ & Total energy, fraction of that energy present as kinetic energy at oscillator $v$ at time $t$, and mass contrast $\chi=m_{\max}/m_{\min}$.\\
$\delta$, $b_{\rm ph}$, $K_f$, $K$ & Mass-block error tolerance, phase-bit cutoff, Fourier mode cutoff for the mass factor, and number of synchronized replicas of a split site.\\
$G_f$, $G_{\rm spr}$, $G_{\rm io}$ & Mass-block gate count per call, controlled spring-access and walk-reflection cost, and state-preparation and readout cost.\\
\addlinespace[3pt]
\multicolumn{2}{@{}l}{\textit{Discrete Jacobians and all-to-all diffusion}}\\
$h$, $J_h$, $\mathcal{R}_h$, $\bar{u}$ & Mesh spacing, discrete generator or Jacobian, nonlinear residual, and reference state for the linearization $J_h=D\mathcal{R}_h(\bar{u})$.\\
$B_h$, $R_h$, $\alpha_{J_h}$, $G_{J_h}$, $Q_{J_h}$ & Analytic amplitude and radius for mesh-weighted coefficients, Jacobian encoding scale, gate count, and qubit count.\\
$K(x)$, $K_h$, $D_h$, $\mathcal D_h$ & Continuum mobility, face-sampled mobility, scalar discrete difference, and its extension to all $q$ fields.\\
$M$, $c$, $s_q$ & In the diffusion model, $M=\binom{q}{2}$ counts unordered field pairs, $c$ is the strength per pair, and $s_q=(q-1)c$ is the cross-coupling strength per row.\\
$\kappa_0$, $\rho$, $\nu_{ab}$, $\nu_{\max}$ & Overall mobility scale, ratio of the diagonal mobility to $\kappa_0s_q$, spatial harmonic of field pair $(a,b)$, and largest assigned harmonic.\\
$A_\ell$, $C_\ell$, $\mathcal C_q$ & Field-pair adjacency for harmonic $\ell$, diagonal face cosine for that harmonic, and matrix of field-block scales $\mathcal C_q=K(0)$.\\
$\alpha_{\rm env}$, $\alpha_{\rm F}$ & Subnormalizations of the same generator $J_h$ under field-envelope assembly and grouped Fourier LCU, respectively.\\
$\Delta t$, $t_h$, $z_{\rm env}$, $z_{\rm F}$ & Backward-Euler time step, scaled step $t_h=4\Delta t\,\kappa_0s_q/h^2$, and inverse normalized gaps $z=1+\Delta t\,\alpha$ for the two encodings.\\
\bottomrule
\end{tabularx}
\end{table*}

\subsection{Block-encoding arithmetic, gate synthesis, and error propagation}\label{app:arithmetic}\label{subsec:block-arithmetic}
\label{app:end-to-end}
For the sum in Table~\ref{tab:composition-rules}, prepare label amplitudes $\sqrt{|w_j|\alpha_j/\alpha}$ and select the controlled modules with coefficient phases~\cite{lc_Gilyen2019}.
The normalization is $\alpha=\sum_j|w_j|\alpha_j$ and the error satisfies $e\le\sum_j|w_j|e_j$.
Preparation and binary traversal add $O(t)$ gates for $t$ nonzero terms, with reusable workspace.

Independent compression registers encode the product.
Expanding $AB-\widetilde A\widetilde B$ and using $\|A\|\le m_A$, $\|B\|\le m_B$ gives $e_{AB}\le e_A m_B+(m_A+e_A)e_B$, with normalization $\alpha_{AB}=\alpha_A\alpha_B$.
Tensor products obey the same bound.
Adjoint preserves both quantities, and padded direct sums take their maxima.
Sparse row and column overlap gives $\alpha_{\rm sparse}=\|A\|_{\max}\sqrt{s_rs_c}$.
Charge the position, value, padding and port-erasure circuits.

\paragraph{Gate synthesis and routing.}
For $G\ge1$ arbitrary gates on $Q$ wires, synthesize elementary rotations to $O(\eta/(\alpha G))$ error each.
Telescoping bounds the added matrix error by $\eta$.
Routing each pair and restoring the wire order costs $O(Q)$ depth, giving \begin{equation} \begin{aligned} G_{\rm fin}&=O\!\left(G\log_2(2+\alpha G/\eta)\right),\\ V_{\rm chain}&=O\!\left(Q^2G\log_2(2+\alpha G/\eta)\right). \end{aligned} \label{eq:synthesis-conversion} \end{equation}
Padding to $\alpha_0\ge\alpha$ uses one additional rotation of success amplitude $\alpha/\alpha_0$, charged to the same budget.

\paragraph{Perturbation bounds for the matrix inverse.}
For $\sigma_{\min}(A)\ge\sigma_*>e=\|A-\widetilde A\|$, the inverse identity and $\sigma_{\min}(\widetilde A)\ge\sigma_*-e$ imply \begin{equation} \|A^{-1}-\widetilde A^{-1}\| \le\frac{e}{\sigma_*(\sigma_*-e)}. \label{eq:original-41} \end{equation}
A unitary compression is a contraction, so every block encoding obeys $\alpha\ge\|A\|-\epsilon$.
\section{Resource bounds for analytic potentials and kernels}\label{app:analytic-proofs}

Fix $D$, $M\ge2$, $N=M^D$, $n=\lceil\log_2 N\rceil$, and $0<\epsilon<B$.
Write $s=pD$, with $p=1$ for potentials and $p=2$ for kernels.
At $L=\ln(B/\epsilon)$ the effective number of mode tuples is $r^p$, where $r=[\min\{M,1+L/R\}]^D$.
Both Fourier circuits use $\alpha_0=\alpha_s$ from Eq.~\eqref{eq:compact-alpha}.

\begin{figure}[tbp]
\centering
\begin{tikzpicture}
\definecolor{radiusblue}{RGB}{27,89,137}
\definecolor{radiusorange}{RGB}{163,72,12}
\definecolor{radiusgreen}{RGB}{0,107,89}
\begin{axis}[
 width=.94\columnwidth,height=4.8cm,
 xmin=0,xmax=800,ymode=log,ymin=.001,ymax=2.4,
 xlabel={Logarithmic precision $L=\ln(B/\epsilon)$},
 ylabel={Radius threshold $R_{\min}$},
 xtick={0,200,400,600,800},ytick={.001,.01,.1,1},
 yticklabels={$10^{-3}$,$10^{-2}$,$10^{-1}$,$1$},minor ytick={},
 axis x line*=bottom,axis y line*=left,tick align=outside,
 axis line style={black!65},tick style={black!65},
 ymajorgrids,major grid style={black!14},
 label style={font=\small},tick label style={font=\footnotesize},
 every axis plot/.append style={no marks,line width=1.1pt},samples=100,
]
\addplot[black!58,samples=2] coordinates {(0,1) (380.608842829,1)};
\addplot[radiusblue,domain=67.968788143:800] {x/(exp(x/16)-2)};
\addplot[radiusorange,dashed,domain=163.483980696:800] {x/(exp(x/32)-2)};
\addplot[radiusgreen,dashdotted,domain=380.608842829:800] {x/(exp(x/64)-2)};
\fill[radiusblue] (axis cs:67.968788143,1) circle[radius=1.7pt];
\fill[radiusorange] (axis cs:163.483980696,1) circle[radius=1.7pt];
\fill[radiusgreen] (axis cs:380.608842829,1) circle[radius=1.7pt];
\node[above,font=\scriptsize] at (axis cs:67.968788143,1) {$68.0$};
\node[above,font=\scriptsize] at (axis cs:163.483980696,1) {$163.5$};
\node[above,font=\scriptsize] at (axis cs:380.608842829,1) {$380.6$};
\node[right,text=radiusblue,font=\footnotesize] at (axis cs:119.04,.07) {$s=1$};
\node[right,text=radiusorange,font=\footnotesize] at (axis cs:263.48,.07) {$s=2$};
\node[right,text=radiusgreen,font=\footnotesize] at (axis cs:577.12,.07) {$s=4$};
\end{axis}
\end{tikzpicture}
\caption{Radius and precision covered by the finite-grid bounds.
For each $s$, radii on or above its curve satisfy Eq.~\eqref{eq:analytic-radius-threshold}.
The markers at $L\simeq68.0,\,163.5,\,380.6$ give the end of the plateau $R_{\min}=1$ for $s=1,2,4$, respectively.
The $s=2$ curve describes both a two-dimensional potential and a one-dimensional kernel.}
\label{fig:analytic-radius-threshold}
\end{figure}
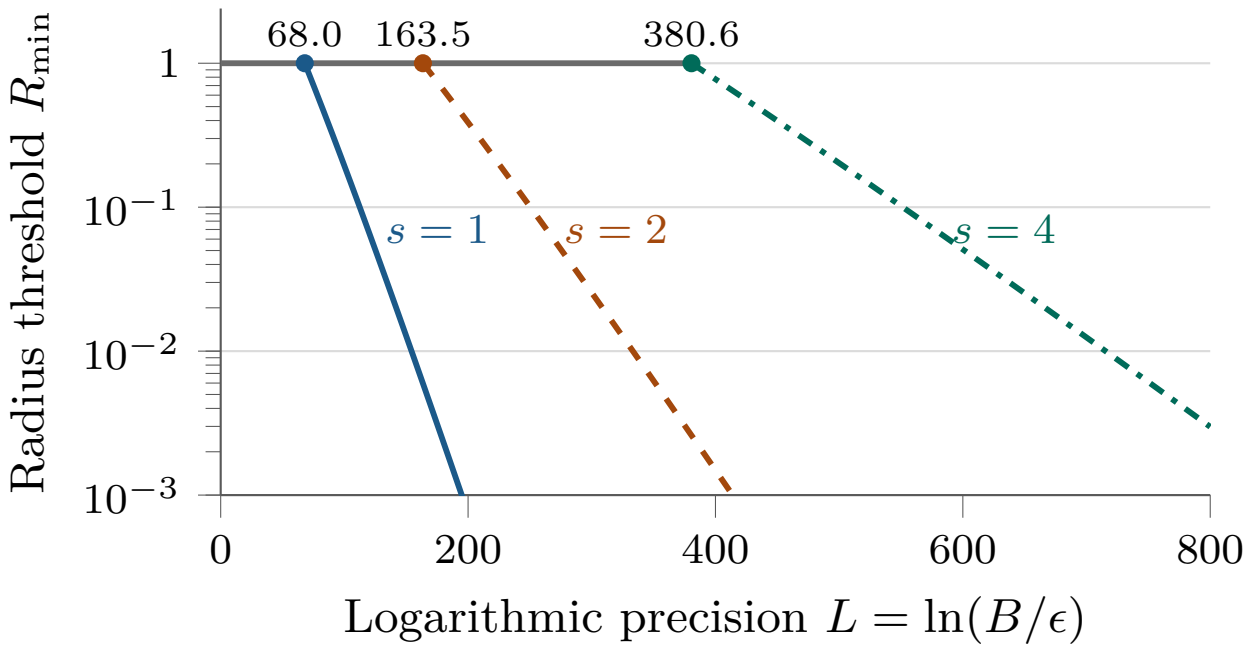

\paragraph{Radius and precision.}
The regimes $R\ge1$ and $L\ge16s\ln(2+L/R)$ have union \begin{equation} R\ge R_{\min}(L;s),\qquad R_{\min}(L;s)=\frac{L}{\max\{L,e^{L/(16s)}-2\}}. \label{eq:analytic-radius-threshold} \end{equation}
In the second regime, sharing the analytic budget across $N_m$ Fourier terms costs $\ln N_m\le s\ln(2+L/R)\le L/16$, leaving order $L$ bits per independent coefficient.
Figure~\ref{fig:analytic-radius-threshold} shows where the radius restriction weakens.

\subsection{Block encodings of sampled potentials}
\label{app:diagonal-compilers}\label{app:analytic-upper}

\begin{applemma}[Spacetime for sampled potentials on arbitrary grids]\label{lem:analytic-all-grids}\label{prop:analytic-all-grids}
Suppose $R\ge R_{\min}(L;D)$.
For the class of real sampled $(B,R)$-analytic potentials, every admissible common normalization gives $V_*\ge c_D\max\{n,r\log_2(B/\epsilon)\}$.
For real or complex potentials, folding the modes onto the grid at $\alpha_0=\alpha_D$ gives \begin{equation} \begin{gathered} G_{\rm arb}=O(r+n\log_2(2+r)), \qquad Q=O(n),\\ V_*(N;\alpha_0)\le C_Dn [r\log_2(2+r)+n]\\ {}\times[\log_2(B/\epsilon)+\log_2(2+n)]. \end{gathered} \label{eq:analytic-allgrid-upper} \end{equation}
Hence the optimal spacetime satisfies \begin{equation} c_D\le \frac{V_*(N;\alpha_0)} {\max\{n,r\log_2(B/\epsilon)\}} \le C_D n^2. \label{eq:analytic-grid-match} \end{equation}
\end{applemma}

\begin{proof}
On a fixed bounded-degree architecture, at most $\exp[O(V)]$ finite-alphabet circuits have spacetime at most $V$.
At common normalization a circuit serves at most one of $P$ targets separated by more than $2\epsilon$, hence \begin{equation} V\ge c\log_2 P,\qquad V\ge n=\lceil\log_2 N\rceil . \label{eq:capacity-local} \end{equation}
Take $\mathcal I_m=\{-m,\ldots,m\}^D$, $2m+1\le M$, $r_m=(2m+1)^D$, and $f_c(x)=\sum_{k\in\mathcal I_m}c_ke^{2\pi i k\cdot x}$.
Discrete Fourier orthogonality gives $|c_k-c'_k|\le\|F_{f_c}-F_{f_{c'}}\|$.
Spacing one coefficient by $\Delta>2\epsilon$ thus separates the operators.

There are $N_m=r_m=(2m+1)^s$ Fourier terms.
Set $a=Be^{-2\pi sRm}/N_m$ and $J=1+\lfloor a/\Delta\rfloor$.
Choose real coefficients from $\{0,\Delta,\ldots,(J-1)\Delta\}$ with $c_{-k}=c_k$.
This gives $P=J^{(N_m+1)/2}$ real potentials.
For $m>0$, applying $t^j\le j!e^t$ in each of the $s$ variables gives \[ \begin{gathered} \|\partial^\beta f\|_\infty \le N_m a(2\pi m)^{|\beta|}\\ {}\le N_m a e^{2\pi sRm}R^{-|\beta|}\beta! =B R^{-|\beta|}\beta!. \end{gathered} \]
The case $m=0$ consists of constants of magnitude at most $B$.

In the high-precision range, \begin{equation} L\ge16D\ln(2+L/R). \label{eq:original-1} \end{equation}
Take \[ m=\min\!\left\{\left\lfloor\frac{M-1}{2}\right\rfloor, \left\lfloor\frac{L}{4\pi sR}\right\rfloor\right\}, \qquad \Delta=4\epsilon . \]
Then $2\pi sRm\le L/2$ and $\ln(4N_m)\le3s\ln(2+L/R)\le L/4$.
The number of levels per free coefficient satisfies $\ln J\ge\ln(a/\Delta)=L-2\pi sRm-\ln(4N_m)\ge L/4$.

For $R\ge1$ and $0<\epsilon\le B/4$, take instead \[ m=\min\!\left\{\left\lfloor\frac{M-1}{2}\right\rfloor, \left\lfloor\frac{L}{16\pi sR}\right\rfloor\right\}, \qquad \Delta=3\epsilon . \]
Now $2\pi sRm\le L/8$ and $\ln N_m\le2sm\le L/(8\pi)$.
Using $L\ge\ln4$ gives $\ln J\ge\ln(a/\Delta) \ge\bigl(\tfrac78-\tfrac{1}{8\pi}-\tfrac{\ln 3}{\ln 4}\bigr)L\ge L/32$.
For either cutoff, $2m+1=\Theta_D(\min\{M,1+L/R\})$, including $m=0$.
Hence $r_m=\Theta_D(r)$ and $\log_2 P=\Omega_D(rL)$.
If $B/4<\epsilon<B$, Eq.~\eqref{eq:analytic-radius-threshold} requires $R\ge1$, so $rL=O_D(1)$.
Equation~\eqref{eq:capacity-local} then gives $V_*\ge c_D\max\{n,rL\}$ throughout the stated range.

At $\alpha_D$, Eqs.~\eqref{eq:analytic-folded-resources} and~\eqref{eq:analytic-local-depth}, including synthesis, give Eq.~\eqref{eq:analytic-allgrid-upper}.
For $\epsilon\le B/4$, $\log_2(2+r)=O_D(\min\{L,n\})$ and $\log_2(2+n)=O(n)$.
Substitution yields \begin{equation} \frac{V_*(N;\alpha_D)}{\max\{n,r\log_2(B/\epsilon)\}}\le C_Dn^2. \label{eq:analytic-grid-ratio} \end{equation}
For $B/4<\epsilon<B$, $r=O_D(1)$ gives $V=O_D(n^2\log_2(2+n))$ and the denominator is at least $n$.
\end{proof}

\begin{figure}[tb]
\centering
\resizebox{\columnwidth}{!}{\begin{tikzpicture}[
  x=0.90cm, y=0.90cm, font=\footnotesize,
  gate/.style={draw, fill=white, rounded corners=1pt,
               minimum width=8mm, minimum height=4.6mm, inner xsep=3pt},
  block/.style={gate, align=center, minimum width=24mm, minimum height=9mm}
]
\newcommand{\analyticwires}[2]{\node[anchor=west, font=\footnotesize\bfseries] at (-0.72,0.55) {#1};
  \draw (0,0) node[left] {$\ket{#2}$} -- (6.85,0) node[right] {$\bra{#2}$};
  \draw (0,-0.62) node[left] {$\ket{x}$} -- (6.85,-0.62);
}

\analyticwires{(a) Direct Fourier LCU}{0^a}
\node[gate]  at (1.00,0)     {$P_c$};
\node[block] at (3.40,-0.31) {select Fourier phase\\
                              $\scriptstyle e^{i\arg c_k}D_k$};
\node[gate]  at (5.85,0)     {$P_c^\dagger$};

\begin{scope}[shift={(0,-2.05)}]
  \analyticwires{(b) GQSP}{0}
  \node[gate] at (1.00,0) {$R_0$};
  \draw[dashed, rounded corners=2pt] (2.02,0.37) rectangle (4.78,-0.96);
  \node[fill=white, inner sep=1pt, font=\scriptsize]
    at (3.40,0.37) {$j=1,\ldots,d$};
  \draw (2.67,0) -- (2.67,-0.62);
  \draw[fill=white] (2.67,0) circle[radius=1.7pt];
  \node[gate] at (2.67,-0.62) {$U_N$};
  \node[gate] at (4.14,0)     {$R_j$};
  \node[gate] at (5.85,-0.62) {$U_N^{-K}$};
\end{scope}

\begin{scope}[shift={(0,-4.15)}]
  \analyticwires{(c) Chebyshev, real one-variable case}{0^b}
  \node[gate]  at (1.00,0)     {$H_s$};
  \node[block] at (3.40,-0.31) {select even or odd\\QSVT on $Z_1$};
  \node[gate]  at (5.85,0)     {$H_s$};
\end{scope}
\end{tikzpicture}}
\caption{Each circuit has a zero-ancilla block approximating $F_f/\alpha$ to operator-norm error $\epsilon/\alpha$ at its own normalization $\alpha$.
In (a), $P_c\ket{0}\propto\sum_k\sqrt{|c_k|}\ket{k}$ and $D_k\ket{x}=e^{2\pi i k\cdot x}\ket{x}$.
In (b), $U_N=D_1$ and the signal rotations $R_j$ use at most $d=2K$ controlled queries for Fourier cutoff $K$.
In (c), $Z_1\ket{x}=(2x-1)\ket{x}$ and the Hadamard gates $H_s$ coherently combine the even and odd polynomial parts.}
\label{fig:analytic-upper-circuits}
\end{figure}
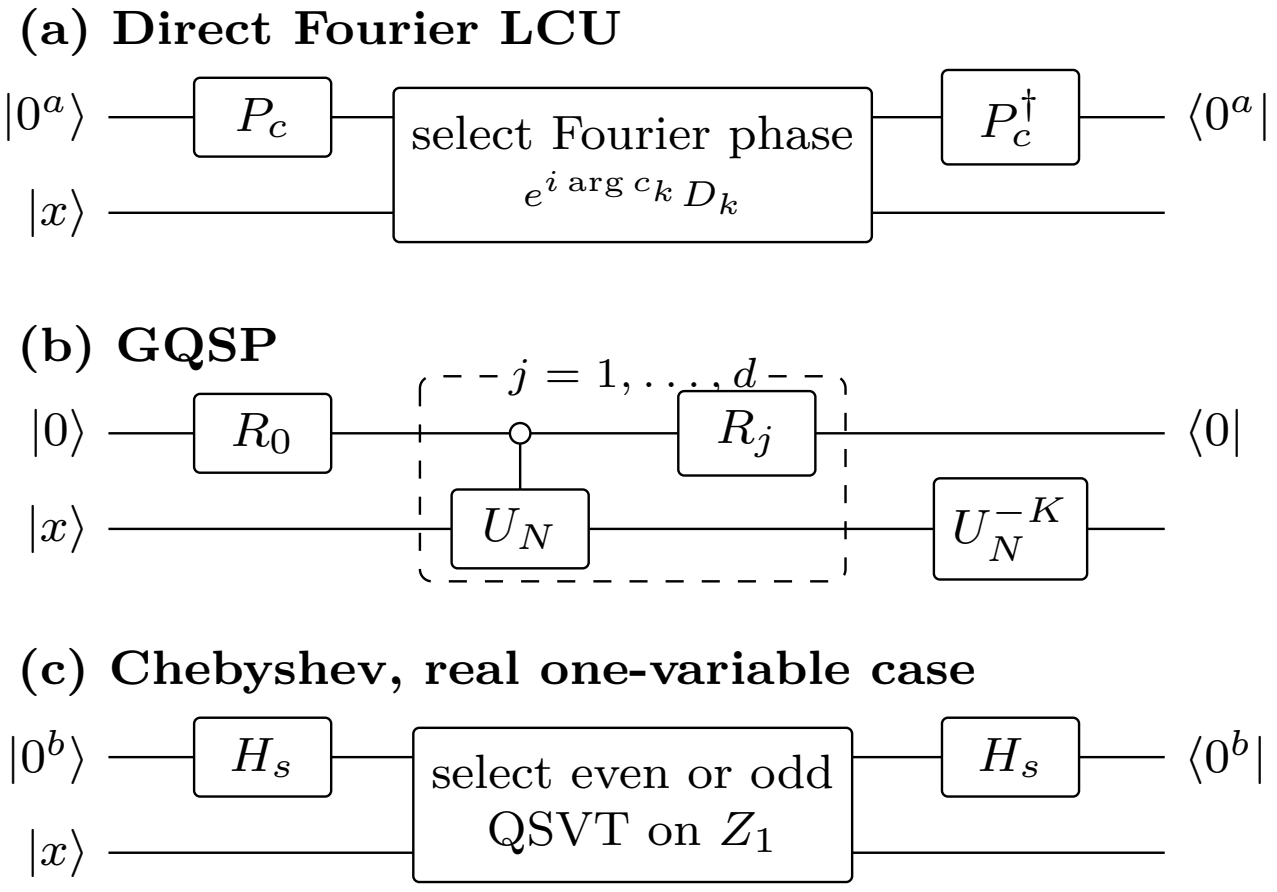

Figure~\ref{fig:analytic-upper-circuits} shows the three circuits.
Direct Fourier LCU uses a register of Fourier coefficients.
GQSP uses the same approximation as a polynomial in the grid-phase unitary on a one-dimensional dyadic grid.
The Chebyshev construction uses supplied block encodings of the coordinates.

\begin{applemma}[Block encodings of sampled analytic diagonals]
\label{lem:analytic-compilers}
Let $f:\mathbb T^D\to\mathbb C$ be $(B,R)$-analytic in fixed dimension $D$, and let $F_f=\operatorname{diag}_I f(x(I))$ on all padded $n$-bit addresses of $N\ge2$ sites, with $n=\Theta(\log_2 N)$.
The constructions are indexed as \textup{(i)} Fourier LCU, \textup{(ii)} dyadic GQSP, and \textup{(iii)} Chebyshev approximation.
For $\delta>0$, set \begin{equation} K_f=1+\frac{\ln(2+B/\delta)+D\ln(1+R^{-1})}{R}. \label{eq:lc-cutoff} \end{equation}
If $x_j(I)=z_j(I)/Q_j\bmod 1$ with fixed positive denominators, $O(n)$ total bits, and clean reversible evaluation in $O(n)$ gates and work qubits, Fourier LCU encodes $F_f$ to absolute error $\delta$ with \begin{align} \alpha_f&\le B+2^DB[\coth^D(\pi R/2)-1]+\delta, \label{eq:lc-lcu-alpha}\\ G_{\rm arb}&=O_D\!\left(K_f^D+n\log_2(2+K_f)\right). \label{eq:lc-shared-select} \end{align}
The gate bound also bounds serial depth.
The circuit uses $O(D\log_2(2+K_f))$ signal qubits and $O(n)$ additional work qubits.

For Chebyshev approximation, take exact, controlled normalization-one encodings of $Z_j=2\operatorname{diag}_I(x_j(I))-\mathbb I$, $x_j(I)\in[0,1]$, and their adjoints, with per-call gate, width, and signal-qubit bounds $G_Z,Q_Z,a_Z$.
For $0<\delta\le B$, put $A_D=4^DB(1+R^{-1})^D$ and $m=m_D(\delta)=\lceil\ln(4DA_D/\delta)/\ln(1+R)\rceil$.
The tensor construction uses normalization $A_D+\delta$ and width $O(Q_Z+\log_2(m+2))$.
For real $f$ and $D=1$, normalization $2B+\delta$ and width $O(Q_Z+1)$ suffice.
On the dyadic grid $D=1$, $x(j)=j/2^n$, GQSP uses normalization $2B$ and $n+O(1)$ qubits at Fourier cutoff $1\le K=O(K_f)$ for $0<R\le1$ and $0<\delta<B$.
Alternatively, the Chebyshev and GQSP encodings use $O_D((m+1)^{D+1}(G_Z+a_Z+1))$ (with exponent one for real univariate $f$) and $O(nK)$ arbitrary one- and two-qubit gates, respectively.
\end{applemma}

\begin{proof}
Taylor summation gives $|f(z)|\le B(1-u/R)^{-D}$ on $|\operatorname{Im}z_j|\le u<R$.
Shifting the Fourier contours by $R/2$ gives $|\widehat f_k|\le2^DB e^{-\pi R\|k\|_1}$, with $|\widehat f_0|\le B$.
Summing the nonzero modes gives at most $2^DB[\coth^D(\pi R/2)-1]$.
The tail outside $\|k\|_\infty\le K$ is $O_D(B(1+R^{-1})^D e^{-\pi R(K+1)})$.
Taking this tail and the total coefficient error of an oversampled classical Fourier transform each at most $\delta/8$ gives \begin{equation} 1\le K=O_D(K_f),\qquad \|f-p_K\|_\infty\le\delta/4. \label{eq:lc-gqsp-cutoff} \end{equation}
For coefficients $c_k$ of $p_K$, prepare amplitudes $\sqrt{|c_k|/\sum_\ell|c_\ell|}$, select $e^{i\arg c_k}e^{2\pi i k\cdot x(I)}$, and unprepare.
The normalization is $\sum_k|c_k|$ (use a flagged zero block if it vanishes).
Coefficient preparation and phases cost $O_D((2K+1)^D)$ gates.
The binary products $k_jz_j(I)/Q_j$ add $O_D(n\log_2(2+K))$ controlled phases, proving~\eqref{eq:lc-shared-select}~\cite{lc_Mottonen2005,lc_Rosenkranz2025}.

The Bernstein ellipse of parameter $\rho=1+R$ in $2x_j-1$ lies in $|\operatorname{Im}x_j|<R/2$.
Hence $|a_\nu|\le4^DB\rho^{-|\nu|_1}$ for the tensor Chebyshev coefficients, and the omitted sum is at most $DA_D\rho^{-(m+1)}\le\delta/4$.
Round to total error $\delta/4$.
The $(m+1)^D$ products each use at most $Dm$ QSVT steps and share $O_D(\log_2(m+2))$ selector qubits.
For real univariate $f$, the even and odd parts of the approximant each have norm at most $B+\delta/2$.
An equal-weight sum of their QSVT encodings gives normalization $2B+\delta$ in $O(m+1)$ calls with constant additional signal space~\cite{lc_Gilyen2019}.
If $G_Z$ includes signal reflections, $G_Z+1$ suffices per call.
With $b=\log_2(2+\alpha G_{\rm arb}/\delta)$, Eq.~\eqref{eq:synthesis-conversion} gives $O(G_{\rm arb}b)$ finite gates and $O(Q^2G_{\rm arb}b)$ chain spacetime for either Chebyshev circuit of width $Q$.

For GQSP, write $z=e^{2\pi ix}$.
Then $z^Kp_K(z)/(2B)$ has degree at most $2K$ and modulus at most $5/8$ on $|z|=1$.
Apply it to $U|j\rangle=e^{2\pi i j/2^n}|j\rangle$, then multiply by $U^{-K}$~\cite[Theorem~13]{lc_MotlaghWiebe2024}.
Each controlled query costs $O(n)$ gates and depth by a signal-qubit sweep.
One rotation pads to any $\alpha\ge2B$, so on a Clifford+$T$ chain \begin{equation} G_{\rm fin}=O(Kn b),\qquad V=O(Kn^2 b). \label{eq:lc-gqsp-spacetime} \end{equation}
\end{proof}

\paragraph{Folding and local compilation on a uniform grid.}

Allocate $\epsilon/2$ to Fourier truncation and coefficient approximation.
The preceding tail bound admits the cutoff \[ K=\max\left\{0,\left\lceil\frac1{\pi R} \ln\frac{2^{D+4}DB\coth^{D-1}(\pi R/2)} {\epsilon(1-e^{-\pi R})}\right\rceil\right\}. \]
Under Eq.~\eqref{eq:analytic-radius-threshold}, $K+1=O(1+L/R)$.
The retained coefficients have absolute sum at most $B+2^DB[\coth^D(\pi R/2)-1]+\epsilon/2$.
At $j/M$, the sum for residue class $\ell$ is \begin{equation} d_\ell=\sum_{\substack{k\in\{-K,\ldots,K\}^D\\k\equiv\ell\pmod M}}c_k. \label{eq:analytic-folded-coefficients} \end{equation}
For any representatives of the occurring residue classes, \begin{equation} \widetilde f(j/M)=\sum_\ell d_\ell e^{2\pi i \ell\cdot j/M}, \qquad \sum_\ell|d_\ell|\le\sum_k|c_k|. \label{eq:analytic-folding-identity} \end{equation}
Use residues $0,\ldots,M-1$ when $M\le2K+1$ and the signed frequencies otherwise.
The padded coefficient register has $O(r)$ states.
Preparation and its inverse take $O(r)$ gates.
Selecting the binary frequency-coordinate phases costs $O(n\log_2(2+r))$ gates, including the $O(n)$ valid-grid mask.
Thus \begin{equation} G=O(r+n\log_2(2+r)),\qquad Q=O(n), \label{eq:analytic-folded-resources} \end{equation}
Use a flagged zero block for a vanishing array and otherwise pad the folded LCU to $\alpha_0$.
Equation~\eqref{eq:analytic-folding-identity} preserves both the samples and their accuracy.

\textit{Local depth.}
Route the $O(r)$ preparation gates within the $O(\log_2(2+r))$ coefficient wires.
Sweep that register across the coordinate and work registers by adjacent swaps.
Blocks of lengths $a,b$ cross in $a+b-1$ layers.
Apply the commuting bilinear phase at each frequency-coordinate crossing and reverse the swaps.
This costs $O(n)$ depth since $r\le N$.
Adjacent prefix flags compute and uncompute the coordinate mask in $O(n)$ depth, including fixed input and output permutations.
Before rotation synthesis, \begin{equation} T_{\rm loc}=O(r\log_2(2+r)+n), \qquad Q=O(n) \label{eq:analytic-local-depth} \end{equation}

For $\epsilon\le B/4$, the radius hypothesis yields $\log_2(2+r)=O_D(L)$ and $\log_2(2+\alpha_0 G/\epsilon)=O_D(L+\log_2(2+n))$.
For $\epsilon>B/4$, $R\ge1$, $r=O_D(1)$ and $G=O_D(n)$ give the same synthesis bound.
Choose per-rotation error $O(\epsilon/(\alpha_0G))$ so the telescoped matrix error is at most $\epsilon/2$.
Multiplying Eq.~\eqref{eq:analytic-local-depth} by the synthesis factor and width proves Eq.~\eqref{eq:analytic-allgrid-upper}.

\paragraph{Comparison at Fourier resolution.}
Apply the GQSP construction with $\delta=\epsilon$, $D=1$, and $0<R\le1$ on a dyadic grid with $N\ge1+L/R$ satisfying the assumptions of Remark~\ref{rem:joint-fourier-resolution}.
For $R<1$ the precision condition~\eqref{eq:original-1} absorbs the $\ln(1+R^{-1})$ term in Eq.~\eqref{eq:lc-cutoff}.
At $R=1$ this term is constant.
In both cases $K=O(L/R)$ and $n=O(\log_2(2+L/R))$.
Pad both constructions to $\alpha=\max\{2B,\alpha_1\}$.
The Fourier normalization satisfies $\alpha_1=O(B(1+R^{-1}))$ on this range, so $\log_2(2+\alpha Kn/\epsilon)=O(\log_2(B/\epsilon))$.
Substitution into Eq.~\eqref{eq:lc-gqsp-spacetime} gives \begin{equation} V=O\!\left(R^{-1}L\log_2(B/\epsilon)\log_2^2(2+L/R)\right). \label{eq:lc-gqsp-match} \end{equation}
At this normalization, which is within a factor of two of $\alpha_1$, both circuits attain the $R^{-1}L^2$ lower bound of Eq.~\eqref{eq:fourier-resolution-bound} within a factor $O(\log_2^2(2+L/R))$.
Before synthesis, the direct Fourier circuit uses $O(K+n\log_2(2+K))$ arbitrary gates in one dimension, and GQSP uses $O(Kn)$ with native normalization $2B$.
Coefficient calculation, GQSP phase finding, and numerical rotation synthesis~\cite{lc_RossSelinger2016} enter the classical preprocessing cost.

\subsection{Block encodings of quadrature kernels}
\label{app:kernel-proofs}

\begin{applemma}[Spacetime for quadrature kernels on arbitrary grids]
\label{lem:kernel-all-grids}\label{prop:kernel-all-grids}
Let $A_f$ be the quadrature matrix~\eqref{eq:ak-matrix} of a jointly $(B,R)$-analytic kernel on $X_M$, with $M\ge2$ and $0<\epsilon<B$.
\begin{enumerate}[label=(\roman*)]
\item \emph{Fourier bounds.}
Suppose $R\ge R_{\min}(L;2D)$.
For the class of real kernels, every admissible common normalization gives $V_*\ge c_D\max\{n,r^2\log_2(B/\epsilon)\}$.
For real or complex kernels, folding both frequency indices at $\alpha_0=\alpha_{2D}$ gives \begin{equation} \begin{gathered} G_{\rm arb}=O(r^2+n\log_2(2+r)), \qquad Q=O(n),\\ V_*(N;\alpha_0)\le C_Dn [r^2\log_2(2+r)+n]\\ {}\times[\log_2(B/\epsilon)+\log_2(2+n)]. \end{gathered} \label{eq:kernel-allgrid-upper} \end{equation}
Hence the optimal spacetime satisfies \begin{equation} c_D\le \frac{V_*(N;\alpha_0)} {\max\{n,r^2\log_2(B/\epsilon)\}} \le C_Dn^2. \label{eq:ak-grid-match} \end{equation}
\item \emph{Chebyshev circuit.}
Suppose the $2D$ coordinate contractions have exact block encodings with adjoints and controls as in Lemma~\ref{lem:analytic-compilers}(iii).
Take $m=m_{2D}(\epsilon/2)$.
For per-call gate count $G_Z$, signal size $a_Z$, and width $Q_Z$, the circuit has \[ \begin{gathered} \alpha_{\mathrm P}=2^{4D}B(1+R^{-1})^{2D}+\epsilon,\\ G_{\mathrm P}=O((m+1)^{2D+1}(G_Z+a_Z+1)+n),\\ Q_{\mathrm P}=O(Q_Z+n+\log_2(m+2)). \end{gathered} \]
Its nearest-neighbor Clifford+$T$ spacetime satisfies \begin{equation} V_*(N;\alpha_{\mathrm P}) =\widetilde O(Q_{\mathrm P}^2G_{\mathrm P}). \label{eq:ak-upper-polynomial} \end{equation}
The suppressed factor is $\log_2(2+\alpha_{\mathrm P}G_{\mathrm P}/\epsilon)$.
The \hyperref[proof:kernel-chebyshev]{Chebyshev construction} in Appendix~\ref{app:kernel-proofs} applies to every integer $M\ge2$.
\end{enumerate}
\end{applemma}

\begin{proof}
\leavevmode\phantomsection\label{app:analytic-packing}\label{app:kernel-extensions}\textit{Worst-case lower bound.}
Assume the radius hypothesis in part~(i) and set $s=2D$.
We apply the packing argument of Lemma~\ref{lem:analytic-all-grids} directly to real symmetric kernels with strictly positive entries.
Use its mode box $\mathcal I_m=\{-m,\ldots,m\}^D$, with $2m+1\le M$, and set $N_m=|\mathcal I_m|^2$.
For a real coefficient matrix $C$, put \[ g_C(x,y)=\sum_{k,l\in\mathcal I_m}c_{kl}e^{2\pi i(k\cdot x-l\cdot y)}, \qquad f_C=B/2+g_C . \]
Impose $c_{-k,-l}=c_{kl}$ and $c_{lk}=c_{kl}$.
These symmetries make $g_C$ real and symmetric and leave at least $N_m/4$ independent coefficients.
Choose each from $\{0,\Delta,\ldots,(h-1)\Delta\}$, where $a=(B/4)e^{-2\pi sRm}/N_m$ and $h=1+\lfloor a/\Delta\rfloor$.
The derivative estimate in Lemma~\ref{lem:analytic-all-grids}, with budget $B/4$, shows that $f_C$ is $(B,R)$-analytic and $B/4\le f_C(x,y)\le3B/4$.

The grid characters $u_k(x)=e^{2\pi i k\cdot x}/\sqrt N$ form the orthonormal columns of a matrix $U$.
Since $A_{g_C}=UCU^\dagger$, the common background cancels and \begin{equation} \|A_{f_C}-A_{f_{C'}}\|=\|C-C'\|\ge\max_{k,l}|c_{kl}-c'_{kl}|. \label{eq:ak-separation} \end{equation}
By Eq.~\eqref{eq:analytic-radius-threshold}, either $R\ge1$ or \begin{equation} L\ge16s\ln(2+L/R). \label{eq:ak-precision} \end{equation}
Under Eq.~\eqref{eq:ak-precision}, take the high-precision cutoff of Lemma~\ref{lem:analytic-all-grids} with $s=2D$ and $\Delta=4\epsilon$.
Then $2\pi sRm\le L/2$ and $\ln(16N_m)\le3s\ln(2+L/R)\le L/4$, so $\ln h\ge L-2\pi sRm-\ln(16N_m)\ge L/4$.
For $R\ge1$ and $\epsilon\le B/16$, use its large-radius cutoff with $L'=\ln[B/(4\epsilon)]\ge L/2$ and $\Delta=3\epsilon$.
This gives $\ln h=\Omega(L')=\Omega(L)$.
In both cases $N_m=\Theta_D(r^2)$ and at least $h^{N_m/4}$ targets are pairwise more than $2\epsilon$ apart.
In the remaining range $R\ge1$, $\epsilon>B/16$, we have $r^2L=O_D(1)$.
The counting and width bounds in Eq.~\eqref{eq:capacity-local} therefore give $V_*\ge c_D\max\{n,r^2\log_2(B/\epsilon)\}$ at every admissible common normalization.
This lower bound also applies to the construction in part~(ii) throughout the same radius range.

\textit{Compression.}
Let $D_f$ be the zero-extended diagonal with entries $f(x,y)$, $J|\psi\rangle=|\psi\rangle|+_N\rangle$ the isometry appending the uniform valid-grid state, and $\mathcal{W}_{\rm swap}$ the register swap.
Then \begin{equation} J^\dagger D_f \mathcal{W}_{\rm swap} J =\frac1N\sum_{x,y\in X_M} f(x,y)|x\rangle\langle y|=A_f . \label{eq:ak-compression} \end{equation}
Compression preserves normalization and contracts the error.
Use $\delta=\epsilon/2$ for $D_f$.
For non-dyadic $M$, follow the binary prefixes of $M-1$.
Use a Hadamard on a full subtree and choose a child at a boundary prefix with amplitude $\sqrt{w_i/(w_0+w_1)}$, where $w_i$ counts its valid leaves.
The probabilities telescope to $1/M$.
Adjacent prefix flags can be cleared from the completed address.
Over fixed $D$, preparation, its inverse and the swap add $O(n)$ gates, wires and local depth.

\par\smallskip\noindent\textit{Fourier upper bound.}
Under the radius hypothesis of part~(i), apply Lemma~\ref{lem:analytic-compilers}(i) and the uniform-grid folding identity~\eqref{eq:analytic-folding-identity} in $2D$ variables at error $\delta$.
The cutoff satisfies $K+1=O(1+L/R)$.
Folding both indices modulo $M$ leaves $O(\min\{M,2K+1\}^{2D})=O(r^2)$ coefficients.
The normalization before padding is at most $B+2^{2D}B[\coth^{2D}(\pi R/2)-1]+\delta$.
Pad to $\alpha_{2D}$ and apply Eq.~\eqref{eq:ak-compression}.
Including the valid-address masks and uniform-state preparations, Eqs.~\eqref{eq:analytic-folded-resources} and~\eqref{eq:analytic-local-depth} give \[ \begin{gathered} G_{\rm arb}=O(r^2+n\log_2(2+r)),\qquad Q=O(n),\\ T_{\rm loc}=O(r^2\log_2(2+r)+n) \end{gathered} \] before synthesis.
The synthesis estimate in Appendix~\ref{app:diagonal-compilers}, with $2D$ variables, multiplies this depth by $O(\log_2(B/\epsilon)+\log_2(2+n))$ at additional matrix error at most $\epsilon/2$.
Multiplying by $Q$ gives Eq.~\eqref{eq:kernel-allgrid-upper}.
For $\epsilon\le B/4$, the comparison leading to Eq.~\eqref{eq:analytic-grid-ratio} applies with $r^2$ coefficient pairs and the same $\log_2(2+r)$ factor.
For $B/4<\epsilon<B$, $R\ge1$ gives $r=O_D(1)$ and spacetime $O_D(n^2\log_2(2+n))$, while the denominator in Eq.~\eqref{eq:ak-grid-match} is at least $n$.
Together with the lower bound this proves Eq.~\eqref{eq:ak-grid-match}.

\par\smallskip\noindent\phantomsection\label{proof:kernel-chebyshev}\textit{Chebyshev upper bound.}
Under the coordinate-access hypotheses of part~(ii), apply Lemma~\ref{lem:analytic-compilers}(iii) in $2D$ variables with $m=m_{2D}(\delta)$.
Its tensor construction has diagonal error at most $\delta/2$ before synthesis and normalization $2^{4D}B(1+R^{-1})^{2D}+\delta$.
Mask the invalid addresses, apply Eq.~\eqref{eq:ak-compression}, and pad to $\alpha_{\rm P}$.
The mask and compression add $O(n)$ gates and wires, giving \[ \begin{gathered} G_{\rm P}=O((m+1)^{2D+1}(G_Z+a_Z+1)+n),\\ Q_{\rm P}=O(Q_Z+n+\log_2(m+2)). \end{gathered} \]
Applying Eq.~\eqref{eq:synthesis-conversion} to the complete circuit with additional error at most $\epsilon/2$ gives total error at most $\epsilon$ and spacetime $O(Q_{\rm P}^2G_{\rm P}\log_2(2+\alpha_{\rm P}G_{\rm P}/\epsilon))$.
This proves Eq.~\eqref{eq:ak-upper-polynomial} for every $R>0$.
\end{proof}

\subsection{Proof of Theorem~\ref{thm:finite-grid-classification}}\label{app:proof-theorem-1}

\begin{proof}[Proof of Theorem~\ref{thm:finite-grid-classification}]
\leavevmode\phantomsection\label{proof:finite-grid-classification}Put $x=L/R$, $p=s/D$, and $H=(1+x)^s$, so $I_F=HL$.
The radius hypothesis is Eq.~\eqref{eq:analytic-radius-threshold}.
Apply Lemma~\ref{lem:analytic-all-grids} for a potential and Lemma~\ref{lem:kernel-all-grids}(i) for a kernel.
Since $M\ge x$ and $M\ge2$, $\tfrac12(1+x)\le\min\{M,1+x\}\le1+x$.
Hence $r^p=\Theta_D(H)$, with $r^p=H$ when $M\ge1+x$.
Using $\log_2(B/\epsilon)=L/\ln 2$, the two lemmas give \[ V_*(N;\alpha)\ge c_D\max\{n,I_F\} \] at every admissible common normalization $\alpha$.

The coefficient packings in the lemma proofs have $\Theta_D(r^p)$ independent coefficients and $\Theta(L)$ bits per free coefficient.
In the remaining kernel range $R\ge1$ and $B/16<\epsilon\le B/4$, $I_F=\Theta_D(1)$.
The constant kernels $f\equiv B/4$ and $f\equiv B$ have operator-norm separation $3B/4>2\epsilon$.
Thus in both classes the packing has $\log_2 P=\Theta_D(I_F)$.

At normalization $\alpha_s$, Eqs.~\eqref{eq:analytic-allgrid-upper} and~\eqref{eq:kernel-allgrid-upper} give $O(n)$-qubit circuits with \[ V_*(N;\alpha_s)\le C_D n \bigl[H\log_2(2+x)+n\bigr]\bigl[L+\log_2(2+n)\bigr]. \]
Here $\log_2(2+x)=O_D(L)$.
For $R\ge1$ this follows from $x\le L$ and $L\ge\ln 4$.
For $R<1$ the radius hypothesis gives $L\ge16s\ln(2+x)$.

If $n\le I_F$, then $\log_2(2+n)\le\log_2(2+HL)=O_D(L)$, so $V_*(N;\alpha_s)\le C_D[nI_F\log_2(2+x)+n^2L]$.
If $n>I_F$, then $H\log_2(2+x)=O_D(HL)=O_D(n)$, so $V_*(N;\alpha_s)\le C_Dn^2[L+\log_2(2+n)]$.
Suppressing the logarithmic factors in $2+x$ and $2+n$ gives the general upper bounds in parts~(i) and~(ii).
On bandwidth-matched grids with $n=O(\ln(2+x))$, Remark~\ref{rem:joint-fourier-resolution} below immediately gives Eq.~\eqref{eq:compact-matched}.
\end{proof}
\begin{apprem}[Fourier resolution and polynomial oversampling]
\label{rem:joint-fourier-resolution}
Under the radius and accuracy assumptions of Theorem~\ref{thm:finite-grid-classification}, put $x=L/R$ and $p=s/D$.
Suppose $M\ge x$ and $2\le n\le\kappa\ln(2+x)$ for fixed $\kappa>0$.
Then $r^pL=\Theta_D(I_F)$ and $n=O_\kappa(I_F)$.
Equations~\eqref{eq:analytic-grid-match} and~\eqref{eq:ak-grid-match} therefore give \begin{equation} c_D I_F\le V_*(N;\alpha_s) \le C_{D,\kappa} I_F\ln^2(2+x). \label{eq:fourier-resolution-bound} \end{equation}
The lower bound holds at every admissible common normalization.
If $x\ge1$, then $x\le1+x\le2x$ gives $I_F=\Theta_D(R^{-s}L^{s+1})$.
Consequently, \[ V_*(N;\alpha_s)=\widetilde\Theta(R^{-s}L^{s+1}). \]
\end{apprem}

\subsection{Grid refinement for a fixed potential}
\label{app:fine-circuit-forms}\label{app:analytic-separation}
Fix $f$, an analytic certificate $(B,R)$, and $\epsilon>0$ independently of $N$.
A uniform Fourier approximation to $f$ controls the sampled diagonal error on every grid, so the same coefficient approximation serves the full application register as $N$ grows.
At fixed $D,B,R,\epsilon$, the local Fourier construction gives \begin{equation} G_{\rm arb}=O(n),\qquad Q=O(n),\qquad V=O(n^2\log_2 n). \label{eq:fixed-function-growing-grid} \end{equation}

This upper bound holds for every $R>0$.
The class-wide lower bound uses the additional radius hypothesis~\eqref{eq:analytic-radius-threshold}.

\begin{proof}
Apply Lemma~\ref{lem:analytic-compilers}(i) at error $\epsilon/2$.
The Fourier cutoff and the size of the coefficient register are constant at fixed $D,B,R,\epsilon$.
The phase sweep and valid-address mask of Appendix~\ref{app:diagonal-compilers} have $O(n)$ depth and width.
Padding to $\alpha_D$ and synthesizing the $O(n)$ rotations to give additional matrix error at most $\epsilon/2$ multiplies the depth by $O(\log_2(2+n))$.
This gives Eq.~\eqref{eq:fixed-function-growing-grid}.
For the independent-site comparison in Section~\ref{sec:analytic}, the $2^N$ sign diagonals are pairwise $2B$ apart.
At fixed $0<\epsilon<B/4$, Eq.~\eqref{eq:capacity-local} gives their $\Omega(N)$ worst-case spacetime at any admissible common normalization.
\end{proof}
\paragraph{Coarse lookup on a dyadic grid.}
Consider a real potential in $\mathcal{A}(B,R)$ on a one-dimensional grid of $N=2^n$ sites.
For $b\le n$, let $x_b=2^{-b}\lfloor 2^b x\rfloor$ retain the first $b$ coordinate bits.
Definition~\ref{res:Definition-3.1} gives $\|f'\|_\infty\le B/R$, hence \[ \max_{x\in X_N}|f(x)-f(x_b)|\le (B/R)2^{-b}. \]
Choose the smallest nonnegative $b$ for which this bound is at most $\epsilon/2$.
For $n\ge b$, a lookup on the $b$ most significant bits loads the $2^b$ coarse values.
At scale $B$, its controlled rotations can be synthesized within the remaining absolute matrix error $\epsilon/2$, including padding if a larger fixed scale is required.
At fixed $B,R,\epsilon$, the active bits and adjacent work qubits occupy a constant-length segment of the line.
The depth is therefore independent of $n$, and counting the full address register gives $V=\Theta(n)$, attaining the width lower bound in Eq.~\eqref{eq:capacity-local}.
When the tolerance varies, the table has $O(1+B/(R\epsilon))$ entries.
\paragraph{Examples of analytic certificates.}
The entire potential $\cos(2\pi x)$ admits any finite radius with $B(R)=\cosh(2\pi R)$.
For $f_\rho(x)=[\cosh(2\pi\rho)-\cos(2\pi x)]^{-1}$, poles at $\pm i\rho$ restrict $R<\rho$ and $B(R)=[\cosh(2\pi\rho)-\cosh(2\pi R)]^{-1}$ suffices.
For example, $\rho=1/2$, $R=1/4$, $L=100$ satisfies $R_{\min}(100;1)\simeq0.194$.
Equation~\eqref{eq:fixed-function-growing-grid} holds for each fixed analytic potential at fixed accuracy.
\section{Graph navigation and circuit lower bounds}\label{app:connectivity-proofs}

\subsection{Circuit bounds from graph connectivity}
\label{app:transport}\label{app:capacity}\label{app:geometric-information}
Theorem~\ref{thm:connectivity-spacetime} compares the number of distinguishable graphs with the resources required to implement their navigation maps.
We give the encoding and counting lemmas first, followed by the lookup construction and the proof of the theorem.

\begin{appdefinition}[Connectivity presentations and constructive cost certificates]\label{res:Definition-C.1}
A presentation consists of a valid address set $V\subseteq\{0,1\}^{n_{\rm addr}}$, with $|V|=N\ge2$ and padded address length $n_{\rm addr}=\Theta(n)$, $n=\lceil\log_2 N\rceil$, and partial injections $g_\lambda:D_\lambda\to R_\lambda$ with $D_\lambda,R_\lambda\subseteq V$ for $0\le\lambda<\Lambda$.
Set $T_\lambda=\sum_{x\in D_\lambda}|g_\lambda(x)\rangle\langle x|$, $A_G=\sum_\lambda T_\lambda$, $s=\lceil\log_2\Lambda\rceil$, and $\nu=n_{\rm addr}+s+1$.
Structural operators vanish on invalid addresses.
The tagged navigation involution is \begin{equation} \Phi(\lambda,b,x)=\begin{cases} (\lambda,1,g_\lambda(x)),&\lambda<\Lambda,\ b=0,\ x\in D_\lambda,\\ (\lambda,0,g_\lambda^{-1}(x)),&\lambda<\Lambda,\ b=1,\ x\in R_\lambda,\\ (\lambda,b,x),&\text{otherwise}. \end{cases}\label{eq:original-10} \end{equation}
Write $P_\Phi$ for its permutation unitary.
The constructive transport circuits use exact Clifford+$T$ realizations of classical reversible gates, with arbitrary wire pairs; lookups, controls, wire permutations, and initialized workspace are charged.
Let $G_0^{\rm nav}$ and $G_0^{\rm be}(A;\alpha)$ denote the least exact gate costs for clean navigation and block encoding, respectively.
Connectivity logarithms are base two.
The approximate costs and free-relabeling benchmark are defined in Section~\ref{sec:encodings}.

\paragraph{Gate and workspace bounds for navigation.}
A generative expression $\mathcal E$ computes the complete map~\eqref{eq:original-10}, including label selection and validity predicates, using bounded-fan-in Boolean operations and the following primitives.
A linear word primitive on $w$ bits costs $O(w)$: addition, subtraction, comparison, fixed-modulus reduction of a word of bounded multiple-modulus range, bitwise logic, fixed shifts, paid wire permutations, and selection among equal-width fields of total width $w$.
Multiplication of two $w$-bit words costs $O(w^2)$.
A deterministic finite-state scan has fixed alphabet, $r$ states, and input length $\ell$.
An explicit lookup table has $m$ records of $b$ bits.
Set \begin{equation} \begin{gathered} \mathcal C(\mathcal E)=\nu+\sum_{\rm linear}w+\sum_{\rm multiplications}w^2\\ {}+\sum_{\rm scans}r\ell+\sum_{\rm tables}\left[m(b+1)+\log_2(2m)\right]. \end{gathered} \label{eq:original-11} \end{equation}
Every standalone Boolean gate contributes one unit to the first sum.
Repeated uses and all branches contribute.
A family is $(p,\chi)$-regular under its specified presentations if, for a fixed $p\ge1$, its descriptions uniformly generate expressions satisfying \begin{equation} \mathcal C(\mathcal E)\le c\,\chi(\theta)\nu^p,\qquad\chi(\theta)\ge1,\label{eq:original-12} \end{equation} where $c$ is independent of $N$ and the structural parameters $\theta$.
This certificate uses the direct cost of reading a table.
For fixed records, Lemma~\ref{lem:grouped-lookup} gives the grouped lookup bound under its word and address hypotheses.
\end{appdefinition}

\paragraph{Navigation errors and padded addresses.}\label{app:navigation-error}
For a navigation circuit $U$ with $a$ initialized ancillary qubits, let $J|z\rangle=|0^a\rangle|z\rangle$.
The clean approximation condition used in Definition~\ref{res:Definition-4.1} is $\|UJ-JP_\Phi\|\le\epsilon$.
In Eq.~\eqref{eq:original-23}, each permutation of the valid vertices is extended by the identity on padded addresses.
Structural matrices vanish on invalid addresses, while $P_\Phi$ acts there as the identity.

\begin{applemma}[Exact circuits for partial injections]\label{res:Lemma-C.1}
A $(p,\chi)$-regular presentation of $\Lambda$ partial injections (Definition~\ref{res:Definition-C.1}) admits exact clean navigation and an exact block encoding of $A_G$ with \begin{equation} \begin{gathered} G_0^{\rm nav},G_0^{\rm be}(A_G;\alpha_\Lambda)=O(\chi(\theta)\nu^p),\\ Q=O(\chi(\theta)\nu^p),\quad\alpha_\Lambda=2^{\lceil\log_2\Lambda\rceil}. \end{gathered} \label{eq:original-13} \end{equation}
For $\Lambda\le N^{c_0}$ and fixed $c_0$, this costs $O(\chi(\theta)[\log_2(2N)]^p)$ gates.

For a single move, suppose its forward and inverse maps and validity tests use $O(C_g)$ gates and $w_g$ work qubits.
Its exact normalization-one encoding uses $O(C_g+n)$ gates and serial depth and $O(w_g+n)$ initialized ancillas, all reusable except a constant-size success flag.
\end{applemma}
\begin{proof}
Compute each bounded-fan-in Boolean gate into a fresh zero bit using constantly many Clifford+$T$ gates.
Computing, copying the output, and reversing gives clean evaluation with gate count and width linear in Boolean circuit size.
Ripple-carry arithmetic, comparison, and a constant number of conditional subtractions implement the linear primitives.
Schoolbook multiplication uses $O(w^2)$ Boolean gates.
Dynamic field selection uses a one-hot decoder and a scan whose cost is linear in the fields' total width.

A fixed-alphabet finite-state scan uses one-hot state indicators; each input symbol costs $O(r)$ reversible operations, hence $O(r\ell)$ including retained histories and uncomputation.
For an $m$-record table of $b$-bit words, reversible traversal of a binary prefix tree and controlled XOR at its leaves cost $O(m(b+1)+\log_2(2m))$ gates.
The active stack and output use $O(b+\log_2(2m))$ wires; invalid addresses return zero.
Thus every primitive in Eq.~\eqref{eq:original-11} has the stated clean-evaluation cost.

Since $\Phi^2=I$, compute $\Phi(z)$ in a second register, swap the registers, and XOR a recomputation of $\Phi$ into the old input to clear it.
This realizes $P_\Phi$ exactly with $O(\mathcal C(\mathcal E))$ gates and qubits.
For $W=(I_\lambda\otimes X_b\otimes I_x)P_\Phi$, the $b=0$ compression on a valid label is $T_\lambda$ and on an invalid label is zero.
Preparing the uniform superposition of $2^s$ labels with $H^{\otimes s}$, applying $W$, and undoing preparation gives $A_G/2^s$.
This proves~\eqref{eq:original-13} without a free selection oracle.
For one relation, $s=0$ and the normalization is one.
Computing, swapping, and recomputing the tagged involution invokes the supplied clean forward/inverse and predicate circuits constantly many times, giving $O(C_g+n)$ gates and $O(w_g+n)$ initialized ancillas, with one success bit.
Gate count also bounds serial depth.
\end{proof}

\begin{applemma}[Circuit lower bounds from connectivity and packing]\label{res:Lemma-C.2}\label{lem:continuous-graph-capacity}
For block encodings fix a common admissible normalization $\alpha$.
The first two bounds use $0<\epsilon<1/4$ and the finite gate alphabet of Section~\ref{sec:encodings}.
\begin{enumerate}
\item If the off-diagonal support of $A_G$ connects all $N$ vertices, then \begin{equation} G_\epsilon^{\rm nav}(G),G_\epsilon^{\rm be}(A_G;\alpha)\ge\tfrac12\lceil\log_2 N\rceil.\label{eq:original-24} \end{equation}
For block encodings the bound also holds with arbitrary diagonal and edge weights of magnitude at least one on a connected spanning graph.
More generally, such transitions need only flip at least $\lceil\log_2 N\rceil$ distinct address bits.
\item If $P$ targets on $w$ fixed system wires have pairwise distance greater than $2\epsilon$, put $H=\log_2 P$.
Then \begin{equation} \begin{gathered} G_*\log_2(2+w+G_*)=\Omega(H),\\ G_*=\Omega\!\left(\frac{H}{\log_2(2+w+H)}\right). \end{gathered} \label{eq:original-25} \end{equation}
At width at most $Q_{\max}$, \begin{equation} G_*\log_2(2Q_{\max})=\Omega(H).\label{eq:original-26} \end{equation}
The packing bounds also hold for separated navigation unitaries.
Under free vertex labels the separation must hold for every pair of allowed relabelings.
\item For continuous one- and two-qubit gates, let $\epsilon>0$ and put $H=\log_2 P$ for $P$ matrices pairwise more than $4\epsilon$ apart in operator norm.
On arbitrary pairs of $Q$ wires, the worst-case spacetime $V$ for block encoding to error $\epsilon$ satisfies \[ V\left[\log_2(Q+1)+\log_2\left(2+\frac{\alpha V}{\epsilon}\right)\right]=\Omega(H). \]
On a fixed labeled bounded-degree architecture the wire-choice term $\log_2(Q+1)$ can be replaced by a constant.
\end{enumerate}
\end{applemma}

\begin{proof}[Proof]
For~\eqref{eq:original-24}, let $r$ system coordinates vary on $V$.
Since $N\le2^r$, $r\ge\lceil\log_2 N\rceil$.
Each such coordinate changes along some edge of a connected graph.
If the circuit never touches that wire, its compression is the identity on that wire tensored with an operator on the remaining wires.
Its matrix element between the endpoints of this edge is zero, whereas the target entry has magnitude at least one, contradicting error below one.
An untouched navigation wire likewise cannot implement a required flip.
Each gate touches at most two system coordinates, proving the bound and its extensions.

A circuit of at most $g$ gates touches at most $2g$ ancillary wires.
Discard untouched ancillas and rename the others canonically.
On $w+2g$ wires, a fixed finite alphabet admits at most $\exp O(g\log_2(2+w+g))$ circuits of length at most $g$.
At a common normalization one circuit cannot approximate two separated targets, proving the first bound in~\eqref{eq:original-25}.
If $g>H$ the second is immediate; otherwise replace $g$ inside the logarithm by $H$.
At width $Q_{\max}$ the count is $\exp O(g\log_2(2Q_{\max}))$, giving~\eqref{eq:original-26}.
Projecting clean navigation isometries onto zero ancillas gives the same separation argument.
If every relabeling preserves separation between classes, a circuit can serve at most one class.

With arbitrary wire pairs, a finite alphabet permits at most $\exp[O(V\log_2(Q+1))]$ circuits of spacetime $V$ at width $Q$.
Thus $V\log_2(Q+1)=\Omega(H)$ for a separated family with packing entropy $H$.
On a fixed labeled bounded-degree architecture the wire-choice factor is constant, giving $V=\Omega(H)$.

For continuous gates choose an operator-norm net of mesh $\delta=\epsilon/[2\alpha\max\{1,V\}]$ for each one- and two-qubit unitary group.
These groups have fixed dimension, so a gate can be specified on the net with $O(\log_2(2+1/\delta))$ bits.
Replacing at most $V$ gates by net points adds at most $\alpha V\delta\le\epsilon/2$ to the matrix error by telescoping.
Each target is then within $3\epsilon/2$ of its net circuit.
Two targets more than $4\epsilon$ apart require distinct net circuits.
Adding the gate-description bits to the wire-choice count above gives the continuous-gate bound on both architectures.
\end{proof}

\begin{applemma}[Reversible lookup of hardwired words]\label{lem:grouped-lookup}
Let $t_j$ be $m\ge1$ hardwired $w$-bit words, $w\ge1$, with $a=\lceil\log_2 m\rceil$ and $a+w=O(n)$.
Padding to $2^a$ words with zeros gives an exact clean lookup $|j,z\rangle\mapsto|j,z\mathbin{\oplus}t_j\rangle$ using \[ \begin{gathered} O\!\left(n+\frac{mw}{\log_2(2+n)}\right) \ \text{gates on }O(n)\text{ qubits},\\ O\!\left(n+\frac{mw}{\log_2(2+n+mw)}\right) \ \text{gates at unrestricted width}. \end{gathered} \]
\end{applemma}
\begin{proof}
Divide the padded table into blocks of $r$ consecutive words, where $r$ is a power of two.
The low $\log_2 r$ address bits select one position in a block.
Decode these bits down a binary prefix tree to obtain the $r$ position indicators in $O(r)$ gates and qubits.
For each subset $U$ of the $r$ positions, compute a flag $F_U$ that says whether the low address lies in $U$.
Start with $F_\varnothing=0$.
For nonempty $U$, remove one position $i$ and XOR its indicator and $F_{U\setminus\{i\}}$ into a fresh bit.
The two indicators are disjoint.
In order of increasing subset size this prepares every flag with $O(2^r)$ gates and qubits.

The high address bits select a block.
Traverse their prefix tree depth first, computing each child flag on descent and clearing it on return.
The traversal takes $O(2^a/r)$ gates and $O(a+1)$ work bits.
For each block and each output bit, take $U$ to be the positions where that bit of the stored word is one.
A Toffoli controlled by the block flag and $F_U$ toggles the output bit.
The hardwired choice of the wire for $F_U$ specifies the pattern, and this gate is charged for every output written.
Reverse the subset and position computations at the end.
The input address is preserved and all workspace is clean.
The circuit uses $O(a+w+2^r+2^a w/r)$ gates and $O(a+w+2^r)$ qubits.
Toffoli and the Boolean operations above have constant-size exact implementations over the stated elementary alphabet.

At width cap $Q_n$, choose the largest power of two at most $\min\{2^a,\log_2(2+n)\}$.
Then $2^r=O(n)$ and $2^a<2m$.
If the cap $2^a$ is attained, there is only one block and its $w$ writes cost $O(n)$.
Otherwise $r=\Theta(\log_2(2+n))$, proving the first bound.
For unrestricted width use $\max\{1,\tfrac12\log_2(2+n+mw)\}$ in place of $\log_2(2+n)$.
Now $2^r=O(\sqrt{2+n+mw})$, absorbed by $O(n+mw/\log_2(2+n+mw))$.
The same block count proves the second bound.
\end{proof}

\begin{proof}[Proof of Theorem~\ref{thm:connectivity-spacetime}]
\emph{(i) Packing.}

Lemma~\ref{res:Lemma-C.2} gives $g\ge n/2$ for connected spanning support, as well as the finite-width and unrestricted-width packing bounds.
For $n=\lceil\log_2 N\rceil$ and $S$ bits of packing entropy, these imply

\begin{align} G_*(Q_n)&=\Omega\!\left(n+\frac{S}{\log_2(2+n)}\right), \label{eq:geometry-width-bounds}\\ G_*(\infty)&=\Omega\!\left(n+\frac{S}{\log_2(2+n+S)}\right). \label{eq:geometry-unrestricted-bounds} \end{align}

At unrestricted width, $V\ge\max\{n,g\}$ also implies $V\log_2(2+V)=\Omega(S)$.

\par\smallskip\noindent\emph{(ii) Direct navigation.}
A rotation algorithm taking $t=O(n^p)$ charged bit operations gives a Boolean circuit of size $O(t\log_2(2+t))$~\cite{nav_PippengerFischer1979}.
Hardwire the instance after accounting for parameter reads.
Compute into fresh bits, copy the answer and reverse.
Serial execution uses $\widetilde O(n^p)$ gates and wires, hence $\widetilde O(n^{2p})$ spacetime.

To see the normalization, use $\alpha_{d_{\max}}$ port states and a flag $b$.
On a valid port the permutation sends $(v,i,b)$ to $(w,j,b)$ using the rotation.
On a missing port or invalid address it fixes $(v,i)$ and flips $b$.
This is an involution because the return port leads back and the valid and missing ports are disjoint.
Computing the involution into a clean register, swapping and evaluating again clears the old input at the same asymptotic cost.
Start and end with the uniform port state and with $b=0$.
Each valid port from $v$ to $w$ contributes $1/\alpha_{d_{\max}}$ to the block entry $(w,v)$, including edge multiplicities, and a missing port contributes zero.

For the presentation by partial injections, prepare the uniform superposition of $\alpha_\Lambda$ labels, apply $P_\Phi$, flip the tag and undo label preparation.
The zero-tag block on label $\lambda$ is the partial move on its domain and is zero for a padded label (Lemma~\ref{res:Lemma-C.1}).
For constant $\Lambda$ the surrounding operations take $O(1)$ gates and depth.
A width-$Q_n$ implementation of the full move of depth $h$ thus has volume $O(n(1+h))$.
In particular, $O(n^{p+1})$ follows when a reversible implementation has depth $O(n^p)$ on $O(n)$ total wires.

\par\smallskip\noindent\emph{(iii) Table-assisted navigation.}

Apply Lemma~\ref{lem:grouped-lookup} to each hardwired table and to its uncomputation.
The number of reads is bounded.
At unrestricted width use the common cutoff $\max\{1,\tfrac12\log_2(2+n+B_{\rm tab})\}$, capped by the padded word count of each table.
Preparing the subset flags then takes $O(\sqrt{2+n+B_{\rm tab}})$ gates, and a single block needs $O(n)$ writes.
Including the arithmetic gives $O(n+r_{Q_{\rm cap}}(B_{\rm tab}))$ gates at either width, as in Eq.~\eqref{eq:geometry-table-upper}.
See also Ref.~\cite{geom_NieZi2026}.

For spacetime, first take a single table of $m$ words of $w$ bits, pad its length to the next power of two with zero words, and write $B_0=mw$ for its original size.
Choose a width parameter $W\ge n$ large enough to hold an address and a word.
Partition the padded table into tiles of $H$ banks with $R$ words per bank.
Choose powers of two $H=\Theta(\max\{1,W/w\})$ and $R=\Theta(\log_2^2(2+W))$, padding a partial tile by zeros.
There are $O(1+B_0/[W\log_2^2(2+W)])$ tiles.

For each tile, interpret its contents as a binary matrix $Y$ with $Hw=O(W)$ rows and $R$ columns.
Decode the low address bits into the one-hot column vector $e_j$.
Over $\mathbb F_2$, $Ye_j$ contains the selected word from every bank.
The rectangular CNOT construction of Jiang \emph{et al.} (Lemma~4.4 of the arXiv version of Ref.~\cite{nav_Jiang2020}) computes $(e_j,0,0)\mapsto(e_j,Ye_j,0)$ in depth $O(\log_2(2+W))$ on $O(W)$ wires.
Its input matrix has $u$ rows and $\log_2^2 u$ columns.
Taking $u=\Theta(W)$ sufficiently large and padding $Y$ with zeros gives the required dimensions.

Decode the bank index, distribute each bank flag to its word, and XOR-reduce the masked candidates separately for each output bit.
XOR the selected word into the target conditioned on the tile index, then reverse the tile computation.
Binary prefix trees decode an index with $k$ possible values in $O(k)$ wires and $O(\log_2(2+k))$ depth by copying its control bits to the appropriate levels in parallel and then evaluating the tree.
Fanout, reductions, and a test of the high address bits have depth $O(\log_2(2+W))$ on $O(W)$ wires.
High bits outside the table address select a zero word.
The tile schedule implements one clean read in $O\bigl(W\log_2(2+W)+B_0/\log_2(2+W)\bigr)$ spacetime.
Use a common $W$ for all reads.
Their number is bounded, so their total table term is $O(B_{\rm tab}/\log_2(2+W))$.
The other work takes depth $O(\log_2(2+n))$ by hypothesis.
Choose $W=\Theta(n)$ under the cap $Q_n$, and $W=\Theta(\max\{n,\sqrt{B_{\rm tab}}\})$ at unrestricted width.
If $B_{\rm tab}\le n^2$, then $\log_2(2+n+B_{\rm tab})=\Theta(\log_2(2+n))$.
If $B_{\rm tab}>n^2$, the width term $O(\sqrt{B_{\rm tab}}\log_2(2+B_{\rm tab}))$ is $O(B_{\rm tab}/\log_2(2+B_{\rm tab}))$.
This proves Eq.~\eqref{eq:geometry-table-volume}.
\end{proof}

\paragraph{Matching bounds and address-dependent depth.}
For $B_{\rm tab}=O(n+S)$, the two gate upper bounds combine with the packing and connectivity lower bounds to give Eq.~\eqref{eq:geometry-table-rates}.
If $S\ge cn^2$, then $r_{Q_{\rm cap}}(S)=\Omega(n\log_2(2+n))$ at both width caps, so the gate lower bound already gives the required spacetime.
We prove the two depth criteria for the remaining case.

On input $\ket{0,x}$ an entry $|A_{yx}|\ge1$ gives output address $y$ with probability at least $p_0=((1-\epsilon)/\alpha)^2$, even when one also requires all block ancillas to be zero.
Here $p_0$ is bounded below by a positive constant.
Suppose two such row addresses in one column differ on $r$ bits.
In depth $T$ each output has at most $2^T$ inputs in its backward light cone, and each input reaches at most $2^T$ outputs.
Greedy selection therefore gives $k\ge r/4^T$ differing outputs with disjoint backward cones.
Their measurement outcomes on this product input are independent.
The two required bit patterns are opposite on these outputs, each with probability at least $p_0$.
The product of their probabilities is at most $4^{-k}$, since each bit contributes a factor $p(1-p)\le1/4$.
Hence $k\le\log_2(1/p_0)$, which forces $T=\Omega(\log_2(2+r))$.

For the indexed columns, fix $k$ with $K=2^k>2/p_0$.
Let $F$ be the union of the forward cones of the $k$ low index bits.
In each aligned block of $K$ indices, the other input bits are fixed.
The marginal on outputs outside $F$ is therefore the same within the block.
For every $j$ whose designated bit lies outside $F$, the restriction of $e_j$ to the designated bits outside $F$ is a distinct pattern of probability at least $p_0$.
At most $1/p_0$ such indices fit in a block.
Summing over full blocks places $\Omega(r)$ designated bits in $F$, since the final partial block has fewer than $K$ indices.
But $|F|\le k2^T$, giving the asserted depth.
In either case $Q\ge n$ yields the required spacetime for the instance in every allowed labeling.

\subsection{Navigation in geometric coordinates}
\label{app:geom-cases}\label{app:geom-worked}
Table~\ref{tab:graph-compiler-bounds} specifies the physical edges and boundary conditions.
The circuits below use the supplied coordinates and include direction selection, endpoint tests, and uncomputation.

\begin{appprop}[Navigation costs on structured meshes and graphs]
\label{prop:structured-navigation}
Let $n=\lceil\log_2 N\rceil$ and fix $0<\epsilon<1/4$.
At normalization $\alpha_\Lambda=2^{\lceil\log_2\Lambda\rceil}$, clean navigation and block encoding both have gate cost $\Theta(n)$ for fixed-dimensional grids, connected circulants with a fixed number of shifts, and complete rooted trees in their geometric addresses.
The same conclusion holds for a connected nested dyadic mesh whose level data, anchors, and validity tests can be computed reversibly with $O(n)$ gates and qubits.
For stored level records, Proposition~\ref{res:Proposition-C.3} gives the direct and grouped lookup costs.
For independently placed interior patches, Proposition~\ref{res:Proposition-C.4} gives $\Theta(n)$ gates at width $Q_n$ exactly when the anchor entropy is $O(n\log_2(2+n))$.
\end{appprop}

On $w$ address bits, give each of the $\Lambda$ moves an $s=\lceil\log_2\Lambda\rceil$-bit label.
Move $\lambda$ contributes $s_\lambda{\bf1}_{x\in D_\lambda}{\bf1}_{y=g_\lambda(x)}$ to $A_{yx}$, including multiplicities, with $s_\lambda=\pm1$.
On a valid transition, $\Phi$ follows the forward or inverse move according to the direction bit and flips that bit.
It fixes all other inputs, so invalid branches have zero projected block.

\begin{figure*}[t]
\centering
\begin{tikzpicture}[x=1cm,y=.74cm,>=stealth,
  cwire/.style={line width=.5pt}, cdot/.style={circle,fill,inner sep=1.3pt},
  cgate/.style={draw,fill=white,minimum width=.70cm,minimum height=.43cm,
      inner sep=1pt,font=\small}]
  \foreach \y/\lbl/\rhs in {3/{(\lambda,t)}/{(\lambda,t)},2/{D=(\beta,x)}/{\Phi(D)},
                             1/{C=0}/{0},0/{W=0}/{0}} {
    \draw[cwire] (0,\y)--(10.45,\y);
    \node[anchor=east] at (-.07,\y) {$\lbl$};
    \node[anchor=west] at (10.52,\y) {$\rhs$};}
  \foreach \a/\name in {.85/F,3.46/F^\dagger,6.82/F,9.43/F^\dagger}{
    \draw[cwire] (\a,0)--(\a,3);
    \node[cdot] at (\a,3) {};\node[cdot] at (\a,2) {};
    \node[cgate] at (\a,0) {$\name$};}
  \foreach \a in {2.16,8.13}{
    \draw[cwire] (\a,0)--(\a,2);
    \node[cdot] at (\a,2) {};\node[cdot] at (\a,0) {};
    \node[cgate] at (\a,1) {$J$};}
  \draw[cwire] (5.12,1)--(5.12,2);
  \foreach \y in {1,2}{\draw[cwire] (5.02,\y-.13)--(5.22,\y+.13)
                            (5.02,\y+.13)--(5.22,\y-.13);}
  \foreach \a/\b/\lab in {.43/3.88/{write the candidate},6.40/9.85/{erase the old input}}{
    \draw[black!55] (\a,-.41)--(\a,-.52)--(\b,-.52)--(\b,-.41);
    \node[font=\footnotesize,below] at ({.5*(\a+\b)},-.51) {\lab};}
\end{tikzpicture}
\caption{Clean navigation for all the table entries.
Each line denotes a register.
Dots mark read dependencies of an arithmetic block.
$F$ computes the case predicates and candidate differences into $W$, and $J$ XORs the tagged result into $C$.
The middle operation exchanges the two data banks.
The threshold word $t$ is present only for the dyadic approximation to a Robin coefficient.}
\label{fig:geom-clean}
\end{figure*}
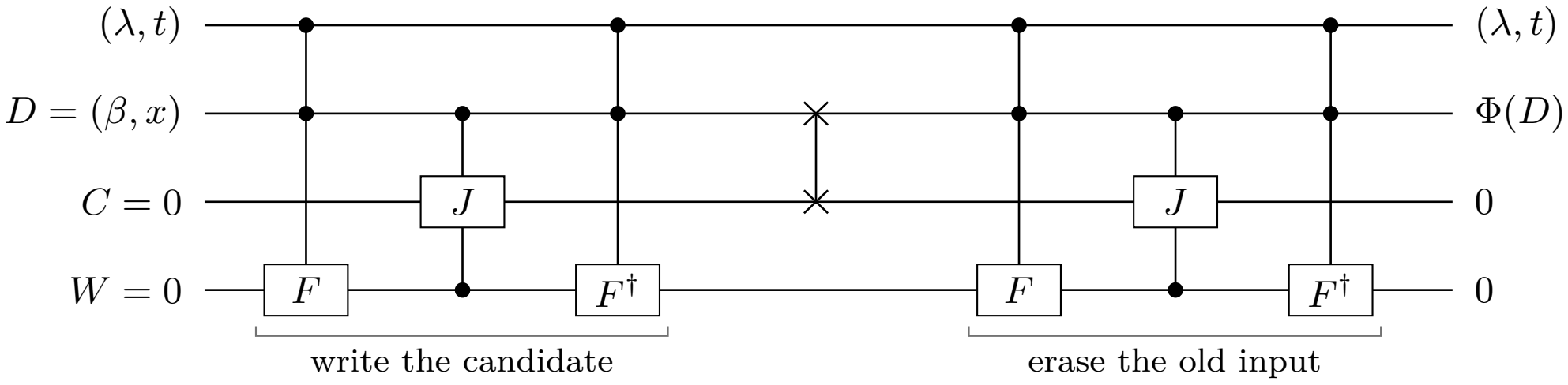

For disjoint guards $v_r$, $F$ computes $v_r$ and the address differences $x_i\oplus y_{r,i}$.
The guarded write $J$ copies the input and applies the accepted differences and tag flip.
Thus $F,J,F^\dagger$ XORs $\Phi(D)$ into the other bank.
Swap the banks and repeat to erase the old input using $\Phi^2=I$.
This charges two evaluations, two reversals, two writes and $3(w+1)$ CNOTs for the swap.
Preparing and unpreparing the selector around signed navigation and a tag flip gives $A/2^s$ by Lemma~\ref{res:Lemma-C.1}.
Unprepare the Robin threshold register as well.

\begin{table*}[t]\centering\small\setlength{\belowcaptionskip}{4pt}
\caption{Move count $\Lambda$, hardwired table bits $B_{\rm tab}$, and packing entropy $S$ in the supplied coordinates.
The block normalization is $\alpha=2^{\lceil\log_2\Lambda\rceil}$.
For $L_{\rm m}$ mesh levels with at most $n_0$ bits per coordinate, the level records use $O(L_{\rm m}n_0)$ bits.}
\label{tab:geom-resource-presentation}
\setlength{\tabcolsep}{3pt}
\begin{tabularx}{.88\textwidth}{@{}>{\raggedright\arraybackslash}Xccc@{}}
\toprule
Structural adjacency & $\Lambda$ & $B_{\rm tab}$ & $S$\\
\midrule
Grid in $d$ dimensions, prescribed sides and boundaries & $2d$ & $0$ & $0$\\
Complete $\Gamma$-ary tree, prescribed depth & $2\Gamma$ & $0$ & $0$\\
Dyadic mesh, fixed level count & $21$ & $O(n)$ & $O(n)$\\
Dyadic mesh, independent patches, common side $M$ & $21$ & $\Theta(S)$ & $\Theta(L_{\rm m}\log_2 M)$\\
\bottomrule
\end{tabularx}\end{table*}

Tables~\ref{tab:geom-columns} and~\ref{tab:geom-gates} use the same case numbers.
Cases 01--10 are grids and boundary conditions, 11--16 are trees, and 17--19 are adaptive meshes.

Table~\ref{tab:geom-columns} specifies one input instance of each case.
Grid rows are numbered from zero with $x$ the fastest coordinate.
Paths are ranked by length and then lexicographically, except for the path in integer order and the externally numbered heap.
Mesh cells are ranked by level, then $y$, then $x$, omitting removed cells.
Face bits are listed in increasing tangent order; unmarked faces are Neumann.
The nine paths in the listed pruned tree are $\varnothing,0,1,00,01,10,000,011,101$.
In the Robin example the target correction is $2/3$ per face.
Its four-bit threshold implements $11/16$, giving a corner diagonal of $27/8$ and absolute matrix error $1/24$.

\begin{table*}[t]
\centering\small
\caption{Physical input and one complete matrix column for each geometry.
The Robin row gives the target before coefficient rounding.
Vertex ranks refer to physical sites.
Padding has zero rows and columns.}
\label{tab:geom-columns}
\setlength{\tabcolsep}{3.5pt}\renewcommand{\arraystretch}{1.08}
\begin{tabularx}{\textwidth}{@{}>{\raggedright\arraybackslash}p{.045\textwidth}>{\raggedright\arraybackslash}p{.18\textwidth}>{\raggedright\arraybackslash}p{.33\textwidth}>{\raggedright\arraybackslash}X@{}}
\toprule Case & Geometry & Instance & Matrix column\\\midrule
01 & Open grid & $3\times3$, both axes open.
& $A\ket{4}=\ket{1}+\ket{3}+\ket{5}+\ket{7}$ \\
02 & Periodic grid & $5\times3$, both axes periodic.
& $A\ket{9}=\ket{4}+\ket{5}+\ket{8}+\ket{14}$ \\
03 & Mixed grid & $4\times3$, periodic $x$, open $y$.
& $A\ket{7}=\ket{3}+\ket{4}+\ket{6}+\ket{11}$ \\
04 & Neumann wall & $3\times3$, all faces Neumann.
& $A\ket{3}=-\ket{0}+3\ket{3}-\ket{4}-\ket{6}$ \\
05 & Dirichlet wall & $3\times3$, all faces Dirichlet.
& $A\ket{0}=6\ket{0}-\ket{1}-\ket{3}$ \\
06 & Robin wall & $3\times3$, $h=1$, $a=c=2$, $\epsilon=1/16$.
& $A\ket{0}=\tfrac{10}{3}\ket{0}-\ket{1}-\ket{3}$ \\
07 & Rectangular patches & $4\times4$, west $y<2$ and south $x<3$.
& $A\ket{0}=6\ket{0}-\ket{1}-\ket{4}$ \\
08 & Alternating face & $4\times4$, even rows of the west face.
& $A\ket{0}=4\ket{0}-\ket{1}-\ket{4}$ \\
09 & Independent face segment & $4\times4$, west prefix $(1,1,0)$.
& $A\ket{0}=4\ket{0}-\ket{1}-\ket{4}$ \\
10 & Independent whole face & $4\times4$, whole west face $(0,1,1,1)$.
& $A\ket{4}=-\ket{0}+5\ket{4}-\ket{5}-\ket{8}$ \\
11 & Complete tree & Height two, arity three.
& $A\ket{2}=\ket{0}+\ket{7}+\ket{8}+\ket{9}$ \\
12 & Listed pruned tree & Height three, the nine listed paths.
& $A\ket{4}=\ket{1}+\ket{7}$ \\
13 & No adjacent ones & Binary paths of length at most three.
& $A\ket{5}=\ket{2}+\ket{9}+\ket{10}$ \\
14 & Long path & Seven vertices in consecutive order.
& $A\ket{3}=\ket{2}+\ket{4}$ \\
15 & Tree shapes & Four scaffold leaves with types A, B, C, A.
& $A\ket{10}=\ket{5}+\ket{14}+\ket{15}$ \\
16 & Relabeled tree & Heap-to-label list $(3,0,6,2,5,1,4)$.
& $A\ket{0}=\ket{2}+\ket{3}+\ket{5}$ \\
17 & Fixed mesh & Sides $4,2$, anchor $(1,1)$.
& $A\ket{4}=\ket{0}+\ket{4}+\ket{7}+\ket{15}+\ket{17}$ \\
18 & Independent anchors & $L_{\rm m}=3$, side $8$, anchors $(2,2),(1,3)$.
& $A\ket{72}=\ket{21}+\ket{64}+\ket{72}+\ket{76}+\ket{96}+\ket{104}$ \\
19 & Generated anchors & $L_{\rm m}=3$, side $8$, level-parity rule.
& $A\ket{58}=\ket{50}+\ket{57}+\ket{58}+\ket{62}+\ket{96}+\ket{104}$ \\
\end{tabularx}
\end{table*}

Table~\ref{tab:geom-gates} gives the circuit costs.
In one forward $F$, $g_{\rm m}$ counts candidate arithmetic and record operations and $g_{\rm v}$ counts selector and endpoint tests.
Work shared between them is charged on first creation.
The column $g_J$ counts one guarded write, and $g_{\rm rev}=2(g_{\rm m}+g_{\rm v})$ counts the two $F^\dagger$ histories.
The old-input erasure also uses the second forward $F$ and second $J$.
In units of X, CNOT, or Toffoli, \[ G_{\rm nav}=2(g_{\rm m}+g_{\rm v})+g_{\rm rev}+2g_J+3(w+1). \]

\begin{table*}[t]
\centering\small
\caption{Costs for the instances in Table~\ref{tab:geom-columns}.
The widths $w/s/p$ are address, selector and Robin threshold bits.
$\alpha=2^s$ is the normalization.
The last column counts $T$ and $T^\dagger$ gates within $G_{\rm block}$ on arbitrary wire pairs.}
\label{tab:geom-gates}
\setlength{\tabcolsep}{4.2pt}\renewcommand{\arraystretch}{1.1}
\begin{tabular}{@{}lrrrrrrrrrr@{}}
\toprule Case & $w/s/p$ & $\alpha$ & $Q$ & $g_{\rm m}$ & $g_{\rm v}$ & $g_J$ & $g_{\rm rev}$ & $G_{\rm nav}$ & $G_{\rm block}$ & $T,T^\dagger$\\\midrule
01 & 4/2/0 & 4 & 65 & 26 & 57 & 17 & 166 & 381 & 1898 & 756 \\
02 & 5/2/0 & 4 & 97 & 76 & 57 & 20 & 266 & 590 & 2723 & 1064 \\
03 & 4/2/0 & 4 & 70 & 42 & 51 & 17 & 186 & 421 & 1938 & 756 \\
04 & 4/3/0 & 8 & 83 & 26 & 75 & 21 & 202 & 461 & 2952 & 1232 \\
05 & 4/4/0 & 16 & 121 & 26 & 121 & 25 & 294 & 653 & 4842 & 2072 \\
06 & 4/4/4 & 16 & 128 & 26 & 122 & 25 & 296 & 657 & 5134 & 2212 \\
07 & 4/4/0 & 16 & 107 & 26 & 106 & 23 & 264 & 589 & 4050 & 1708 \\
08 & 4/4/0 & 16 & 93 & 26 & 85 & 22 & 222 & 503 & 3572 & 1512 \\
09 & 4/4/0 & 16 & 99 & 26 & 109 & 22 & 270 & 599 & 4228 & 1792 \\
10 & 4/4/0 & 16 & 96 & 26 & 106 & 22 & 264 & 587 & 4104 & 1736 \\
11 & 6/3/0 & 8 & 135 & 49 & 133 & 14 & 364 & 777 & 3976 & 1596 \\
12 & 5/2/0 & 4 & 210 & 51 & 236 & 12 & 574 & 1190 & 7215 & 3010 \\
13 & 5/2/0 & 4 & 124 & 51 & 120 & 12 & 342 & 726 & 3615 & 1442 \\
14 & 3/1/0 & 2 & 45 & 24 & 34 & 12 & 116 & 268 & 1223 & 476 \\
15 & 8/2/0 & 4 & 312 & 90 & 370 & 18 & 920 & 1903 & 11540 & 4816 \\
16 & 3/2/0 & 4 & 85 & 144 & 61 & 8 & 410 & 848 & 5249 & 2198 \\
17 & 5/5/0 & 32 & 1745 & 346 & 2142 & 115 & 4976 & 10200 & 64643 & 27216 \\
18 & 8/5/0 & 32 & 1484 & 466 & 1661 & 170 & 4254 & 8875 & 57102 & 24108 \\
19 & 8/5/0 & 32 & 1071 & 380 & 1090 & 170 & 2940 & 6247 & 45234 & 19488 \\
\bottomrule
\end{tabular}
\end{table*}

Compile Boolean operations into fresh bits using X, CNOT, and Toffoli.
An XOR uses two CNOTs and an AND one Toffoli.
Compute $a\lor b=a\oplus b\oplus ab$ and select between $a$ and $b$ using $b\oplus f(a\oplus b)$.
For addition use propagate $p_i=a_i\oplus b_i$, generate $g_i=a_i b_i$, and carry $c_{i+1}=g_i\oplus p_i c_i$.
Subtract by complementing the subtrahend and setting the initial carry to one.
Evaluate a constant table by depth-first address-prefix traversal, XOR the selected word into its output, and clear each prefix on return.
The counts fold constants and reuse equal intermediate expressions.
The companion circuit-generation scripts referenced in the Data and Code Availability section provide the ordered primitive gate sequences and full physical matrices for all 19 instances.

For the elementary block count $G_{\rm block}$, replace each Toffoli by six CNOTs, two Hadamards and seven $T$ or $T^\dagger$ gates.
Include the selector sign, $2(s+p)$ preparation and inverse Hadamards, and the tag flip.
$Q$ counts all allocated wires, including both $(w+1)$-wire banks and all history qubits.
These are costs of the displayed construction for the specified inputs.

\begin{appprop}[Gate bounds for grids, circulants, and trees]\label{res:Proposition-C.1}
Use coordinate fields for a fixed-dimensional grid, residues modulo $N$ for a connected circulant with a fixed number of shifts, and a level register with padded child digits for a complete rooted tree.
These presentations are $(1,1)$-regular.
At fixed $0<\epsilon<1/4$ and $\alpha_\Lambda=2^{\lceil\log_2\Lambda\rceil}$, \[ G_\epsilon^{\rm nav}=\Theta(\log_2 N),\qquad G_\epsilon^{\rm be}(A_G;\alpha_\Lambda)=\Theta(\log_2 N). \]
Exact circuits attain the upper bounds on $O(\log_2 N)$ qubits, uniformly in tree arity and depth.
\end{appprop}

\subsubsection{Grids}
\label{app:geom-grid}\label{app:geom-wall}\label{app:geom-mask}\label{app:graph-families}
\begin{proof}[Grid and circulant cases of Proposition~\ref{res:Proposition-C.1}]
For a grid with sides $M_a\ge2$, use $\lceil\log_2 M_a\rceil$ bits on each axis, so the total address length is $\Theta(n)$.
Port $2a+u$ shifts by $(2u-1)\mathbf e_a$ after checking the coordinates.
Reverse the sign for the inverse, rejecting overflow on an open axis and reducing modulo $M_a$ on a periodic one.
Both ports contribute if a periodic axis has $M_a=2$.
A fixed modular displacement on a circulant uses the same addition and validity tests.
A single displacement has a normalization-one encoding with $O(n)$ gates, serial depth, and workspace.
There are a fixed number of directions.
Lemmas~\ref{res:Lemma-C.1} and~\ref{res:Lemma-C.2} give the matching gate bounds.
\end{proof}

For prescribed grid boundaries $S=0$.
Parallel carries take $O(n)$ gates and qubits in $O(\log_2(2+n))$ depth~\cite{nav_Draper2006}.
On a longest axis of length $M$, the two neighbors of $2^a-1$, with $a=\lfloor\log_2(M-1)\rfloor$, differ in $\Omega(n)$ bits as $M$ grows in fixed dimension.
The first depth criterion of Section~\ref{sec:encodings} gives the matching order.

The endpoint stencil $2u_0-u_1-u_g$ becomes $u_0-u_1$ under Neumann reflection $u_g=u_0$, and $3u_0-u_1$ under Dirichlet reflection $u_g=-u_0$.
With $v_e(x)$ indicating a valid neighbor in direction $\delta_e$, the all-Neumann matrix is \[ (A_{\rm N})_{yx}=\sum_{e=0}^{2d-1}v_e(x) \bigl({\bf1}_{y=x}-{\bf1}_{y=x+\delta_e}\bigr). \]
Each valid direction contributes a positive identity and a negative shift.
A Dirichlet face adds two positive identity ports, with corrections adding at corners.
Thus the all-Dirichlet case uses $8d$ ports before padding.

The Robin law $a(u_x+u_g)/2+c(u_g-u_x)/h=0$ adds $\kappa=2ah/(2c+ah)$ to the Neumann diagonal for $2c+ah\ne0$.
Use $K=\max(1,\lceil|\kappa|\rceil)$ signed identity copies per exterior face.
Set $p=\max\{0,\lceil\log_2[d/(2\epsilon)]\rceil\}$ and $m_\kappa=\lfloor 2^p|\kappa|+1/2\rfloor$.
For uniform $t\in\{0,\ldots,2^p-1\}$, copy $k$ accepts on its face when $k2^p+t<m_\kappa$.
This realizes $\operatorname{sgn}(\kappa)m_\kappa/2^p$ per face.
At most $d$ faces meet, giving error $\le d2^{-p-1}\le\epsilon$ at $\alpha=2^{\lceil\log_2(4d+2dK)\rceil}$.
Fixed $d$ and bounded $|\kappa|$ give $O(w+p)$ gates and wires.

Test the normal coordinate and the tangential intervals for each rectangular patch.
OR overlapping patches on the same face and add contributions from distinct faces.
An alternating face tests one low tangential bit.
At fixed dimension and patch count, forward, inverse and validity tests use $O(n)$ gates and wires, with depth $O(\log_2(2+n))$ on arbitrary pairs or $O(n)$ on a line.

Consider the cell-centered Laplacian $A_\sigma=-h^2\Delta_{h,\sigma}$ on $N=M^d$ cells, with fixed $d\ge2$ and $M$ a power of two.
Start with homogeneous Neumann conditions on every face.
On one face, let $x_0,\ldots,x_{b-1}$ be the first $b$ cells in binary order of their tangential coordinates.
Impose homogeneous Dirichlet conditions on that face at $x_j$ whenever $\sigma_j=1$, where $\sigma\in\{0,1\}^b$.
Then \[ A_\sigma=A_{\rm N} +2\sum_{j=0}^{b-1}\sigma_j\ket{x_j}\bra{x_j}, \] where $A_{\rm N}$ is the all-Neumann matrix.
Distinct masks give operators at distance exactly $2$ in operator norm, so $S=b$ at fixed absolute error $0<\epsilon<1/4$ in the supplied coordinates.

In a $d$-dimensional dyadic cube number the tangential coordinates in increasing axis order, using the first as the least significant field; their concatenation is the integer $j$ on this face.
Test the normal coordinate, $j<b$, and the hardwired bit $\sigma_j$.
Use full-width range tests before narrowing a lookup address.
At $b=0$ the two extra ports always reject.
With $4d$ Neumann ports and two copies of this guarded identity, the common normalization is $2^{\lceil\log_2(4d+2)\rceil}$.
A single XOR lookup of the bit during $F$ is undone in $F^\dagger$, giving four clean lookup calls across Fig.~\ref{fig:geom-clean}.
Direct traversal uses $O(n+b)$ gates on $O(n)$ qubits.

Let $H=2^{\lfloor\log_2 n\rfloor}$ and pad the bitmap to a power of two of at least $H^2$.
Tile it in $H$-by-$H$ squares.
Decode the two low $\log_2 H$-bit fields into one-hot row and column flags.
Each doubling stage copies the next bit along the active segment, conditionally exchanges the two halves, and clears the copies.
Adjacent swaps cost $O(2^j+\log_2 H)$ per stage, hence $O(H)$ depth overall.

Sweep the two groups of flags through one another.
Where row $i$ crosses column $j$, a hardwired one enables a Toffoli from their flags into the row accumulator.
XOR-reduce the accumulators, toggle the output under the high-bit tile test, and reverse the reduction and crossings.
Each tile costs $O(n)$ depth and leaves the flags clean.
With $O(1+b/H^2)$ tiles this gives depth $O(n+b/n)$ on $O(n)$ wires.
Four reads and the local shifts therefore cost $O(n^2+b)$ spacetime.

Proposition~\ref{prop:face-mask-rates} in Appendix~\ref{app:graph-proofs} gives the matching lower bounds and the threshold in the number of independent boundary labels.

\subsubsection{Trees}
\label{app:geom-tree}\label{app:geom-labels}
\begin{proof}[Tree case of Proposition~\ref{res:Proposition-C.1}]
For a complete $\Gamma$-ary tree with $L=h+1\ge2$ levels and $\Gamma\ge2$, $N=(\Gamma^L-1)/(\Gamma-1)$ and $\Lambda=2\Gamma$.
Store the level and $h$ path digits of $\lceil\log_2\Gamma\rceil$ bits, with zero padding.
The address length is $h\lceil\log_2\Gamma\rceil+\lceil\log_2 L\rceil=\Theta(n)$.
A one-hot level decoder locates the digit to append or erase.
The child digit comes from the relation label.
Testing the active digits and padding, updating one digit, and updating the level take $O(L\log_2\Gamma)$ gates in total.
Lemmas~\ref{res:Lemma-C.1} and~\ref{res:Lemma-C.2} give the matching gate bounds.
A single child move, its inverse, and the valid-vertex identity each have a normalization-one encoding.
Including the identity with all child moves gives normalization $\alpha_{1+2\Gamma}$.
\end{proof}

For fixed arity, a parallel level decoder and prefix tests give $O(\log_2(2+n))$ arbitrary-pair depth with $O(n)$ gates and qubits.
For the all-zero path at each level $j=0,\ldots,h-1$, appending child digit one produces $e_j$ on the low bits of the $h$ digit slots.
Here $h=\Theta(n)$, so the indexed-column depth criterion applies.

For a tree of arity at most $\Gamma$ and height $h$, the level field has $\lceil\log_2(h+1)\rceil$ bits and the $h$ digit slots each have $\lceil\log_2\Gamma\rceil$ bits.
Reject levels above $h$, active digits outside $0,\ldots,\Gamma-1$, and nonzero trailing slots.
If $\mathcal P$ is the allowed prefix-closed path set, the adjacency matrix is \[ A=\sum_{\substack{u\in\mathcal P,\ 0\le t<\Gamma\\ut\in\mathcal P}} \bigl(\ket{ut}\bra{u}+\ket{u}\bra{ut}\bigr). \]
Ports $t$ and $\Gamma+t$ append or erase digit $t$.
Append requires room and an accepted child.
Erase requires a positive level and final digit $t$.
Reverse the operation at tag one, keeping $t$ fixed.
At fixed arity, $h=O(\log_2 N)$ makes $w=O(n)$.
For an arbitrary explicit list of $N$ paths, membership is the OR of the $N$ equalities with their canonical $w$-bit words.
Evaluating the two endpoint predicates by serial equality tests and reversing them costs $O(Nw)$ gates on $O(w)$ wires at fixed arity.
For the no-consecutive-ones family test all adjacent pairs by AND and take their OR.
The zero padding makes this valid at every level.
Balanced reductions give $O(w)$ gates and $O(\log_2(2+w))$ arbitrary-pair depth including the inverse.
At least $2^{\lfloor h/2\rfloor}$ length-$h$ paths survive, by fixing every second digit to zero.
The all-zero paths and their final-1 children survive, so the complete-tree lower bounds persist.
A path of height $N-1$ uses one $w=\lceil\log_2 N\rceil$-bit integer and the two open grid ports on the interval $[0,N-1]$.

A balanced pruned tree retains the $\Theta(n)$ gate bound when its padded address has $O(n)$ bits and membership in the prefix set can be tested with $O(n)$ reversible gates and qubits.

In the scaffold example of Table~\ref{tab:geom-columns}, a two-bit record at each of $2^H$ leaves chooses one of three rooted attachments with path suffixes

\[ \begin{gathered} \mathrm A=\{\varnothing,0,00,000\},\quad \mathrm B=\{\varnothing,0,00,01\},\\ \mathrm C=\{\varnothing,0,1,00\}. \end{gathered} \]
Read the record at the binary scaffold address and test both endpoints.
For $N=5\cdot2^H-1$ this uses $2^{H+1}$ stored bits, $O(n+2^H)$ direct-lookup gates and $O(n)$ wires.

Proposition~\ref{prop:unlabelled-tree-packing} bounds the number of distinct unlabelled trees in this example.

A perfect binary tree has $2^{(N-1)/2}$ automorphisms, hence supplied numberings carry $S=\log_2(N!/2^{(N-1)/2})=\Theta(N\log_2 N)$.
For an external permutation $\pi$, read $\pi^{-1}$, perform the guarded heap move, and read $\pi$.
Two $N$-word tables attain Eq.~\eqref{eq:geometry-table-rates}.
Free heap labels give $S=0$ and $\Theta(n)$ gates.

\subsubsection{Meshes}
\label{app:adaptive-meshes}\label{app:geom-interface}\label{app:geom-placement}

For a two-dimensional dyadic mesh, let level $\ell$ have side $N_\ell=2^{n_\ell}$, with $n_0\ge\cdots\ge n_{L_{\rm m}-1}\ge1$.
A nonterminal level has one refined square of side $P_\ell=N_{\ell+1}/2$ and supplied integer anchor $\zeta_\ell$, with $0\le\zeta_{\ell,a}\le N_\ell-P_\ell$.
The refined and active sets are \[ \begin{gathered} H_\ell=\zeta_\ell+\{0,\ldots,P_\ell-1\}^2\quad(\ell<L_{\rm m}-1),\\ H_{L_{\rm m}-1}=\varnothing,\\ A_\ell=\{0,\ldots,N_\ell-1\}^2\setminus H_\ell. \end{gathered} \]
For a face direction $\delta=\sigma e_a$, $\sigma=\pm1$, and tangential color $s\in\{0,1\}$, set $(\rho_{\delta,s})_a=(1-\sigma)/2$ and $(\rho_{\delta,s})_{\bar a}=s$.
The identity, same-level, and adjacent-level moves are \[ \begin{aligned} g_{\rm self}(\ell,i)&=(\ell,i),\\ g_{\delta,0}(\ell,i)&=(\ell,i+\delta),\\ g_{\delta,+,s}(\ell,i)&=(\ell+1,2(i+\delta-\zeta_\ell)+\rho_{\delta,s}),\\ g_{\delta,-,s}(\ell,i)&=(\ell-1,\zeta_{\ell-1}+\lfloor(i+\delta)/2\rfloor). \end{aligned} \]
All endpoints must be active.
A same-level move stays within the array.
A coarse-to-fine move requires $\ell<L_{\rm m}-1$ and $i+\delta\in H_\ell$.
A fine-to-coarse move requires $\ell>0$, $i_{\bar a}\bmod2=s$, and an outward crossing at $i_a=N_\ell-1$ for $\sigma=1$ or at $i_a=0$ for $\sigma=-1$.

For the worked circuits write $\delta=(2u-1)\mathbf e_a$ and $e=2a+u$, where $a,u\in\{0,1\}$.
Port 0 selects the active-cell identity, $1+e$ a same-level shift, $5+2e+s$ a descent, and $13+2e+s$ an ascent.
The tangential parity $s$ selects one of the two fine neighbors.
Codes 21 through 31 reject.
The structural matrix has a unit entry on each active diagonal and each allowed face contact.
Signed intermediate coordinates are tested before their low bits are copied to the destination.

\begin{appprop}[Reversible navigation on nested dyadic meshes]\label{res:Proposition-C.3}
On the nested mesh with $N=\sum_\ell|A_\ell|$ active cells, let $n=\lceil\log_2 N\rceil$ and encode $(\ell,i_x,i_y)$ in $\lceil\log_2 L_{\rm m}\rceil+2n_0=\Theta(n)$ bits.
All 21 moves are partial injections.
Forward and inverse evaluation with validity tests costs $O(L_{\rm m}n_0)$ gates and serial depth by direct lookup, or $O(n+L_{\rm m}n_0/\log_2(2+n))$ by grouped lookup.
Both use $O(n_0+\log_2 L_{\rm m})$ reusable work qubits and give exact encodings at normalization one for each move and 32 for their sum, including empty moves.
\end{appprop}
\begin{proof}
Each nonterminal active array retains at least three quarters of its cells.
Thus $\max\{4^{n_0}/2,L_{\rm m}\}\le N\le L_{\rm m}4^{n_0}$ and $n=\Theta(n_0+\log_2 L)$.
Store one record per level containing its array size, the endpoints of its square hole, and a flag for the terminal level.
Each record has $O(n_0)$ bits, including an extra coordinate bit for a right endpoint.
Input and output activity, face crossing, and parity require records only for the source level and the adjacent target level.
After these reads, a constant number of comparisons, additions, subtractions, fixed shifts, and level updates cost $O(n)$ gates and qubits, including selection of the move and the tests for out-of-range levels.

A direct depth-first traversal of the level prefixes reads each requested record in $O(L_{\rm m}n_0+\log_2 L_{\rm m})$ gates with $O(n_0+\log_2 L_{\rm m})$ workspace.
Alternatively, Lemma~\ref{lem:grouped-lookup} reads it in $O(n+L_{\rm m}n_0/\log_2(2+n))$ gates on $O(n)$ qubits.
Only constantly many reads are used, including the inverse computation and uncomputation.

For output coordinate $j$, the inputs are recovered, respectively, as \[ \begin{gathered} j,\qquad j-\delta,\\ \zeta_\ell+(j-\rho_{\delta,s})/2-\delta,\qquad 2(j-\zeta_{\ell-1})+\rho_{\delta,s}-\delta. \end{gathered} \]

The outward normal and tangential parity fix both remainders in the inverse maps.
Test image membership by reconstructing a candidate source, checking its domain, and verifying its forward image.
There are one identity, four same-level, eight coarse-to-fine, and eight fine-to-coarse branches.
Lemma~\ref{res:Lemma-C.1} gives the individual and joint encodings.
Substituting an $O(n)$-gate generator for the level reads gives $O(n)$ gates per move.
Connected support then gives the $\Omega(n)$ lower bound in Proposition~\ref{prop:structured-navigation}.
\end{proof}

The comparisons, shifts, and additions after the record reads have $O(\log_2(2+n))$ arbitrary-pair depth.
At fixed $L_{\rm m}$, the records contain $O(n)$ bits and have $S=0$ when prescribed.
The coarsest patch spans at most half the side, leaving a full row with the grid's binary carry.
The active cells on each level are connected.
A full side of the parent patch faces active parent cells, and part of the corresponding child boundary survives.
The interface moves therefore connect the levels.
These observations give the fixed-level spacetime bound in Corollary~\ref{cor:connectivity-geometries}.

For a fixed record layout, use five $n_0+1$-bit fields for the side length and the two lower and two exclusive upper patch endpoints, plus a nonterminal bit.
Padded level codes return zero.
The source and trial target each require one record during $F$, hence eight clean record accesses in the full circuit.
For layers of common side $M=2^u\ge8$, one generator uses $\zeta_\ell=\bigl(M/4+(\ell\bmod2),\,M/4-(\ell\bmod2)\bigr)$ for $0\le\ell<L_{\rm m}-1$.
Select the two coordinates by the low level bit, add $M/2$ for the upper endpoints, and use a full-width level comparison to disable the hole at the terminal level.
This uses $O(u+\lceil\log_2 L_{\rm m}\rceil)$ gates and wires through cleanup and requires no table reads.

Take $L_{\rm m}\ge2$ layers of side $M=2^b\ge8$ in Proposition~\ref{res:Proposition-C.3}.
In each of the first $L_{\rm m}-1$ layers independently anchor a square of side $M/2$ at $\zeta_\ell\in\{1,\ldots,M/2-1\}^2$.
The final layer is fully active.
Then $N=(3L_{\rm m}+1)M^2/4$.
Write $n=\lceil\log_2 N\rceil$ and $S=2(L_{\rm m}-1)\log_2(M/2-1)$.

\begin{appprop}[Gate complexity of independently placed mesh patches]\label{res:Proposition-C.4}
In fixed layer coordinates, keep all 21 moves including the valid-cell identity.
At fixed $0<\epsilon<1/4$, clean navigation and normalization-32 block encoding of the independently placed patches both have optimal worst-case gate counts

\begin{align} G_*(Q_n)&=\Theta\!\left(n+\frac{S}{\log_2(2+n)}\right),\label{eq:prop41-anchors}\\ G_*(\infty)&=\Theta\!\left(n+\frac{S}{\log_2(2+n+S)}\right).\label{eq:original-45} \end{align}

The presentation is $(1,L)$-regular, with $S=\Theta(L_{\rm m}b)=\Theta(L_{\rm m}\log_2(2+N/L_{\rm m}))$.
\end{appprop}

\begin{proof}
Tangential color and the outward normal fix the remainders in the inverse maps of Proposition~\ref{res:Proposition-C.3}.
Reconstruct the source and retest its domain.
The address has $\lceil\log_2 L_{\rm m}\rceil+2b=\Theta(n)$ bits.
A constant number of reads from $2b(L_{\rm m}-1)=\Theta(S)$ anchor bits and $O(n)$ arithmetic gives both upper bounds by Lemma~\ref{lem:grouped-lookup}.
The direct traversal certifies $(1,L)$-regularity.

Interior patches leave connected layers joined by interface moves.
A changed anchor changes one active-cell diagonal by one and changes the tagged identity on that cell.
All $(M/2-1)^{2(L_{\rm m}-1)}$ choices are thus separated for both tasks.
Lemma~\ref{res:Lemma-C.2} gives the width-dependent lower bounds.

\end{proof}
The final level contains a full row on which a carry changes at least $b-1$ bits.
If $b\ge\log_2 L_{\rm m}$, this is $\Omega(n)$.
If $b<\log_2 L_{\rm m}$, $n=\Theta(b+\log_2 L_{\rm m})$ and $S=\Omega(n^2)$.
These are the two cases of the matching spacetime criterion in Corollary~\ref{cor:connectivity-geometries}.
At width $Q_n$ the gate count stays at $\Theta(n)$ up to $S=O(n\log_2(2+n))$ and grows as $\Theta(S/\log_2(2+n))$ above this threshold.
For $L_{\rm m}=\Theta((\log_2 N)^a)$ with fixed $a>0$, $b=\Theta(n)$ and $S=\Theta(n^{a+1})$.
The bounds in Eqs.~\eqref{eq:prop41-anchors} and~\eqref{eq:original-45} then give $\Theta((\log_2 N)^{a+1}/\log_2\log_2 N)$ gates.

\subsection{Complexity transitions on the defect ring}\label{app:ring-navigation-bounds}
For the ring in Eq.~\eqref{eq:ring-nav-adjacency}, write $N_h=N/2$, $e=|E|$, $k=\min\{e,N_h-e\}$, and $S_e=\log_2\binom{N_h}{e}$.
The site labels are fixed.
Both navigation and block encoding are compiled on a nearest-neighbor qubit line.

\begin{proof}[Proof of Proposition~\ref{prop:ring-nav-placements}]
For $E\ne E'$, choose $a$ in their symmetric difference.
The $(\bar a,a)$ entries differ by one, hence $\|A_E-A_{E'}\|\geq1>2\epsilon$.
The third-port queries also give different answers at $a$.
Each task therefore distinguishes all $\binom{N_h}{e}$ placements.
Equation~\eqref{eq:capacity-local} gives $\Omega(S_e)$ spacetime.
For the block encoding this counts the operators themselves and applies to every compiler.
The rim neighbors $1$ and $N-1$ of vertex zero differ in $n-1$ bits.
Changing the rim port must influence these outputs, which requires depth $\Omega(n)$ on a line.
For a block encoding on the zero input, each of the two rim addresses has probability at least $p_0=((1-\epsilon)/4)^2$.
In depth $T$ one can select $\Omega(n/(1+T))$ differing output bits with disjoint backward cones.
Their outcomes on this product input are independent.
If $s$ such bits are selected, the product of the probabilities of the two opposite patterns is at most $4^{-s}$ and at least $p_0^2$.
Thus $s=O(1)$ and $T=\Omega(n)$.
In both tasks the $n$ system wires give spacetime $\Omega(n^2)$.

List the smaller of $E$ and its complement.
Testing its $k$ entries by reversible comparisons, inverting the answer for a complement list, and computing the rim shifts take $O((k+1)n)$ depth and $O(n)$ width including uncomputation.
Alternatively, the bitmap of $E$ has $N_h=N/2$ bits.
The one-bit line schedule in Appendix~\ref{app:geom-mask} gives $O(n^2+N_h)$ spacetime including lookup and cleanup.
The two shifts, the partial diametric move, and a padded zero branch give an exact block encoding at $\alpha=4$ by Lemma~\ref{res:Lemma-C.1}.
Finally, $S_e=\Theta(k\log_2(N_h/k))$ for $k\geq1$, and $S_e=0$ for $k=0$.
\end{proof}

At half occupancy, a parity rule for the bond locations costs $O(n)$ depth on $O(n)$ qubits.
The rim lower bound still applies.
Allowing all placements at that density gives $S_e=\Theta(N)$, and the bitmap construction attains this order.
The parity singleton and the full half-filled family thus attain the $\Theta(n^2)$ and $\Theta(N)$ costs in Proposition~\ref{prop:ring-placement-promises}.

\begin{proof}[Proof of Proposition~\ref{prop:ring-placement-promises}]
Distinct placements disagree on a diametric port and their Hamiltonians differ by one in some entry.
Thus each circuit serves at most one placement.
The circuit count in Eq.~\eqref{eq:capacity-local} gives $\Omega(\log_2 P_{\mathcal{F}})$ spacetime, in addition to the $\Omega(n^2)$ rim bound of Proposition~\ref{prop:ring-nav-placements}.

For even $0\le w\le N_h$, occupy any $w/2$ of the first $w$ candidate positions and exactly the even positions outside this window.
A $w$-bit lookup inside the window and a parity test outside give $O(n^2+w)$ spacetime (Appendix~\ref{app:geom-mask}).
Choose the smallest even $w$ with $\binom{w}{w/2}\ge P_{\mathcal{F}}$.
Minimality and $\binom{2j}{j}\ge2^j$ give $w=O(1+\log_2 P_{\mathcal{F}})$.
Any $P_{\mathcal{F}}$ of these placements attain the first upper bound.
For the maximum, take a size-$P_{\mathcal{F}}$ promise containing a worst-case placement for task $x$ in $\mathcal R_{N_h/2}$.
Its cost is exactly $V_x(\mathcal R_{N_h/2})$.
\end{proof}

\subsection{Vertex relabeling and marked-tree measurements}
\label{app:graph-proofs}
\begin{proof}[Proof of Theorem~\ref{thm:graph-labeling}]
We first give the counting argument that selects one hard instance for both widths.
Suppose there are $P=2^S$ targets and at the fixed normalization and accuracy each circuit can serve at most one target.
By Lemma~\ref{res:Lemma-C.2}, circuits of at most $g$ gates on at most $n^2$ wires number at most $2^{O(g\log_2(2+n))}$.
This cap includes every fixed linear-in-$n$ width cap for large $n$.
With unrestricted workspace the count is at most $2^{O(g\log_2(2+n+g))}$, since at most $2g$ ancillary wires can be touched.
For a sufficiently small constant $c>0$, take the respective gate cutoffs \[ \left\lfloor\frac{cS}{\log_2(2+n)}\right\rfloor,\qquad \left\lfloor\frac{cS}{\log_2(2+n+S)}\right\rfloor . \]
Each set of circuits covers at most $\sqrt P$ targets.
Their union misses a target for large $P$, proving the two lower bounds for one choice.

\smallskip\noindent\emph{Part (i).}
For the general layered construction, let $m\ge3$, $M=2^b\ge2$, $N=mM$, $n=\lceil\log_2 N\rceil$, and $H=mb$.
On $\mathbb Z_m\times\mathbb Z_M$, let $c(a,x)=(a,x+1)$ and $u_t(a,x)=(a+1,x+t_a)$ for $t\in\mathbb Z_M^m$.
Write $A_t=P_c+P_c^\dagger+P_{u_t}+P_{u_t}^\dagger$.
In supplied coordinates let $G_*(Q_{\rm cap})$ denote the worst-case gate cost over $t$ for either clean navigation or block encoding at the native normalization four.
At $Q_n=\lceil\kappa n\rceil$ with a fixed $\kappa$ large enough for the upper construction, and at unrestricted width, the rates are \begin{equation} \begin{aligned} G_*(Q_n)&=\Theta\!\left(n+H/\log_2(2+n)\right),\\ G_*(\infty)&=\Theta\!\left(n+H/\log_2(2+n+H)\right). \end{aligned}\label{eq:original-27} \end{equation}
The forward interface map reads $t_a$ and its inverse reads and subtracts $t_{a-1}$.
The table has length $H=mb$ and the modular arithmetic costs $O(n)$ gates and qubits.
Lemma~\ref{lem:grouped-lookup} gives the exact upper constructions in Eq.~\eqref{eq:original-27}.
Direct prefix lookup also gives the $(1,m)$ certificate.
There are $M^m$ tables.
If two differ at $a$, the column $(a,0)$ has different entries in the next block.
Since $m\ge3$, the forward and backward adjacent blocks are distinct.
The matrices are separated by at least one, and the two forward navigation outputs on this input are orthogonal.
The logarithm of either packing is $H$.
The within-block cycles and the interface links give connectivity.
Applying Lemma~\ref{res:Lemma-C.2} at each width proves the matching lower bounds.

Define $c'_0=0$, $c'_a=\sum_{j<a}t_j\pmod M$, $\tau=\sum_{j<m}t_j\pmod M$, and $\pi_t(a,x)=(a,x-c'_a)$.
Conjugation preserves $c$ and gives \[ \pi_tu_t\pi_t^{-1}(a,x)=\begin{cases}(a+1,x),&a<m-1,\\(0,x+\tau),&a=m-1.\end{cases} \]
This presentation uses one hardwired boundary offset and $O(n)$ gates and qubits.
Connectivity in every labeling supplies the bit-touch lower bound.
Hence for $Q\in\{Q_n,\infty\}$, \begin{equation} \sup_t\overline G_\epsilon^{\rm be}(A_t;4;Q)=\Theta(n). \label{eq:original-28} \end{equation}

Set $M=4$ and restrict to $\tau=0$.
Then the coordinate change above sends every $A_t$ to the aligned adjacency of $C_{N/4}\mathbin{\square}C_4$.
The first $m-1$ offsets are arbitrary and the last is fixed by their sum.
In supplied coordinates this gives $4^{m-1}$ matrices separated by at least one in operator norm.
The counting argument with $S=2(m-1)=\Theta(N)$ therefore gives one labeling meeting both lower bounds in part~\textup{(i)} at normalization eight.
The upper bounds follow from Eq.~\eqref{eq:original-27} for this labeling and from the two coordinate shifts and their inverses for the aligned labeling.
To pass from normalization four to eight, tensor each exact encoding with a Hadamard on each of two clean ancillas.
Their joint zero-to-zero amplitude is $1/2$.
The connected-support lower bound also applies directly at normalization eight.

If instead a relabeling and its inverse are charged, each with an exact clean implementation of at most $E_\pi$ gates, conjugating in either direction gives \[ \left|G_\epsilon^{\rm be}(P_\pi AP_\pi^\dagger;\alpha)-G_\epsilon^{\rm be}(A;\alpha)\right|\le2E_\pi. \]
The fixed-encoding implementation includes these conversion costs.

\smallskip\noindent\emph{Part (ii).}
For $N=2^n$, take a complete binary tree of height $h=n-1$, mark its root by attaching a leaf, and match its $m=2^h$ original leaves.
The marker is the unique degree-one vertex, the original leaves have degree two, and the internal vertices have degree three.
Edges between two degree-two vertices are precisely the matching.
Deleting them recovers the marked rooted tree, so every graph isomorphism induces a rooted tree automorphism.
There are $2^{m-1}$ such automorphisms and $(m-1)!!$ matchings.
The number $P_N$ of isomorphism classes therefore satisfies \[ \begin{gathered} \frac{m!}{2^{m/2}(m/2)!\,2^{m-1}} =\frac{(m-1)!!}{2^{m-1}}\le P_N\le(m-1)!!,\\ \log_2 P_N=\Theta(N\log_2 N). \end{gathered} \]
The graph is connected, and adding matching edges preserves the $2h$ upper bound on its diameter.

In any two labelings, adjacency matrices from distinct classes differ by one in some entry.
Their operator-norm distance is at least one, so at normalization eight and absolute error below $1/4$ a circuit can serve at most one class, even if its labeling is chosen freely.
Applying the joint count with $S=\log_2 P_N=\Theta(N\log_2 N)$ gives one graph with the claimed lower bounds in every labeling.

Use heap labels $1,\ldots,2m-1$, marker zero, and leaves $m,\ldots,2m-1$.
Left/right child maps, their inverses, the partial involution $0\leftrightarrow1$, and leaf matching are six partial injections summing to $A_{\mathcal M}$.
Padding to eight labels gives normalization eight.
All but matching have $O(\log_2 N)$ navigation cost.

For the unrestricted-width construction, write $\sigma$ for the partner permutation of the $m=2^h$ leaves.
A binary prefix decoder maps the $h$-bit leaf index to $m$ one-hot flags using $O(m)$ gates and work qubits.
Permute the flag wires according to $\sigma$ with at most $m-1$ SWAPs on arbitrary wire pairs.
To recover the binary index, recursively divide the flags into halves.
Each half returns a nonzero flag and a local index, set to zero for an empty half.
The right-half flag gives the high bit.
Bitwise OR of the two local indices gives the low bits since at most one half is occupied.
The gate count on $2^k$ flags satisfies $C(k)\le 2C(k-1)+O(k)$, so $C(h)=O(m)$.
Storing the intermediate values also takes $O(m)$ work qubits.

Copy the decoded index $\sigma(x)$ into a fresh register, then reverse the encoder, the wire permutation, and the prefix decoder.
Swap the two index registers and XOR $\sigma^{-1}(\sigma(x))$ into the old input by the same construction.
This clears the old index and implements $\sigma$ in place with $O(m)$ gates and $O(m)$ clean workspace.

Control this circuit on the leaf domain and the relation label.
A constant number of controls costs a constant factor per reversible gate.
The six-relation encoding therefore costs $O(N)$ gates and width.
At width $Q_n$, store the partner of every leaf as an $h$-bit word.
The same table evaluates the matching and its inverse.
Computing into a fresh register, swapping, and computing the inverse clears the old input.
Lemma~\ref{lem:grouped-lookup} and Lemma~\ref{res:Lemma-C.1} give an exact block encoding with $O(n+mh/\log_2(2+n))=O(N\log_2 N/\log_2\log_2 N)$ gates once the fixed $\kappa$ accommodates the address registers and lookup workspace.

Writing $A_{\mathcal M}$ for the adjacency associated with matching $\mathcal M$, the lower and upper bounds give \begin{align} \sup_{\mathcal M}\overline G_\epsilon^{\rm be}(A_{\mathcal M};8) &=\Theta(N),\label{eq:original-29}\\ \sup_{\mathcal M}\overline G_\epsilon^{\rm be}(A_{\mathcal M};8;Q_n) &=\Theta\!\left(\frac{N\log_2 N}{\log_2\log_2 N}\right). \label{eq:original-30} \end{align}
\end{proof}

\begin{appprop}[Independent boundary labels]\label{prop:face-mask-rates}
Fix the vertex coordinates of the dyadic grid in Appendix~\ref{app:geom-mask}, with $N=M^d$ sites and $n=\log_2 N$.
Assign independent Neumann or Dirichlet boundary conditions to $b$ cells along one face.
Use the normalization $2^{\lceil\log_2(4d+2)\rceil}$ of the guarded-identity construction and fix $0<\epsilon<1/4$.
At either width cap $q\in\{Q_n,\infty\}$,

\begin{equation} \begin{aligned} G_*(Q_{\rm cap})&=\Theta(n+r_{Q_{\rm cap}}(b)),\\ V_*^{\rm all}(Q_{\rm cap})&=\Theta(n\log_2(2+n)+r_{Q_{\rm cap}}(b)),\\ V_*^{\rm line}(Q_{\rm cap})&=\Theta(n^2+b). \end{aligned}\label{eq:geom-mask-costs} \end{equation}
All three uniform-grid orders persist together exactly when $b=O(n\log_2(2+n))$.
For the entire face $b=M^{d-1}=N^{1-1/d}$.

\end{appprop}
\begin{proof}
Every mask is a different $b$-bit table, and two different masks give matrices at distance two.
The grouped lookup and the arbitrary-pair schedule of Theorem~\ref{thm:connectivity-spacetime}(iii) yield the gate and arbitrary-pair spacetime upper bounds.
Packing and the binary-carry depth witness of Appendix~\ref{app:geom-grid} give their converses.
On a line the one-bit lookup in Appendix~\ref{app:geom-mask} uses $O(n)$ wires and $O(n+b/n)$ depth.

For the converse, $2^b$ separated matrices require $\Omega(b)$ local spacetime over a finite gate set.
The binary-carry pair of Appendix~\ref{app:geom-grid} also forces line depth $\Omega(n)$.
On the corresponding basis input, each of the two row addresses has probability at least $p_0=((1-\epsilon)/\alpha)^2>0$ at fixed normalization $\alpha$.
In depth $T$, choose differing output bits spaced more than $2T$ sites apart.
There are $\Omega(n/(1+T))$ of them, and their backward cones are disjoint.
Their outcomes on the product input are independent.
On $k$ such bits the product of the two opposite pattern probabilities is at most $4^{-k}$, but it is at least $p_0^2$.
Thus $k=O(1)$, $T=\Omega(n)$, and the $n$ system wires alone give $\Omega(n^2)$ spacetime.
Both lower bounds apply to any circuit encoding the full operator.

\end{proof}

Table~\ref{tab:geometric-information} compares the relabeling costs of Theorem~\ref{thm:graph-labeling} with the geometric constructions of Appendix~\ref{app:geom-cases}.

\begin{table*}[t]
\centering\small
\caption{Geometric connection information at fixed size and global parameters.
Gate counts are for the structural matrix at its stated normalization and width $Q_n$ unless specified otherwise.}
\label{tab:geometric-information}
\smallskip
\begin{tabularx}{\textwidth}{@{}>{\raggedright\arraybackslash}p{.25\linewidth}>{\raggedright\arraybackslash}p{.30\linewidth}>{\raggedright\arraybackslash}X@{}}
\toprule
Family and labeling & Connection information & Gate-count consequence \\
\midrule
Prescribed grid, circulant, or complete rooted tree & $S=0$ for fixed rules & $\Theta(n)$ at either width.
Coordinates or child digits supply each move. \\
\addlinespace[2pt]
Connected adaptive mesh with generated anchors & The selected level data and validity tests cost $O(n)$ gates.
& $\Theta(n)$ at either width.
Connectivity gives the lower bound. \\
\addlinespace[2pt]
General rectangular adaptive mesh, given coordinates & The level and anchor table uses $O(L_{\rm m}n_0)$ bits.
& $O(n+Ln_0/\log_2(2+n))$.
A family of distinguishable matrices is needed for information lower bounds. \\
\addlinespace[2pt]
Independent AMR anchors, fixed coordinates & $S=2(L_{\rm m}-1)\log_2(M/2-1)$ for layer side $M$.
& $\Theta(n+S/\log_2(2+n))$.
Moving a hole changes the valid-cell diagonal. \\
\addlinespace[2pt]
Offset interfaces & $S=mb$ in the supplied labels, $S\le b$ with free labels.
& $\Theta(n+mb/\log_2(2+n))$ in block coordinates and $\Theta(n)$ after relabeling. \\
\addlinespace[2pt]
Marked tree and leaf matching, free labels & $S=\Theta(N\log_2 N)$ & $\Theta(N\log_2 N/\log_2\log_2 N)$ at $Q_n$ and $\Theta(N)$ at unrestricted width. \\
\bottomrule
\end{tabularx}
\end{table*}

\phantomsection\label{app:tree-observable}
\paragraph{Radial and site-resolved measurements.}

For the marked tree used to prove Theorem~\ref{res:Theorem-4}, use the marker and the normalized uniform states on levels $0,\ldots,h$ as a basis.
The matching fixes the uniform vector on the original leaves.
Counting parent and child edges gives a common tridiagonal quotient with off-diagonal entries $1,\sqrt2,\ldots,\sqrt2$ and a single nonzero diagonal entry $1$ at the leaf level.
The dynamics on this $(h+2)$-dimensional space is therefore identical for every matching at all times.
This is an equitable-partition reduction~\cite{Bachman2012}.
In heap coordinates a level is a fixed leading bit with a uniform binary suffix.
The level basis and its inverse can be implemented reversibly with polynomially many gates in $h$ by computing the level from the address.
For efficiently supplied amplitudes, exponentiating the quotient and sampling a level, or a vertex uniform in that level, takes $\operatorname{poly}(\log_2 N,\log_2(2+|t|),\log_2(1/\eta))$ time at error $\eta$.
Converting a general external labeling to heap coordinates carries its own cost.

\emph{Level readout from an arbitrary vertex.}
Write $q_a^{\mathcal M}(t)$ for the vector of level probabilities with leaf matching $\mathcal M$, set $A=A_{\mathcal M}$, and let $P_j$ project onto level $j$.
Expanding $\bra a e^{itA}P_je^{-itA}\ket a$ gives
\[
\begin{aligned}
 q_a^{\mathcal M}(j;t)&=\sum_{d\ge0}c_{d,j}t^d,\\
 c_{d,j}&=\sum_{r+s=d}
 \frac{i^r(-i)^s}{r!\,s!}(A^rP_jA^s)_{aa}.
\end{aligned}
\]
All odd coefficients vanish because $A$ is real.
The matrix element counts closed walks of length $d$ from $a$ that visit level $j$ at step $r$.
The level of a vertex fixes its number of neighbors in each level, which determines the counts for $d=0,2$.

There are no simple four-cycles.
One matching edge would require a length-three tree path between leaves at the same depth, and two disjoint matching edges would require two tree paths of length at least two each.
Thus every four-step closed walk has the form
\[
 (a,x,a,y,a)\quad\text{or}\quad(a,x,z,x,a),\quad z\ne a.
\]
In the first case choose two neighbors of $a$ independently.
In the second choose a neighbor $x$ of $a$ and then a neighbor of $x$, excluding $a$ from the count at level $\ell(a)$.
These choices determine the counts at each marked step independently of $\mathcal M$.
Hence the polynomial $u=c_0+c_2t^2+c_4t^4$, with $c_d=(c_{d,j})_j$, depends only on the starting level.

Since $A$ is entrywise nonnegative and $\sum_jP_j=I$,
\[
 \|c_d\|_1\le\sum_{r+s=d}\frac{(A^d)_{aa}}{r!\,s!}
 =\frac{2^d}{d!}(A^d)_{aa}.
\]
Counting the two types of walks gives
\[
 (A^4)_{aa}=\deg(a)^2+\sum_{x\sim a}(\deg(x)-1)\le15.
\]
For even $d\ge6$, $\|A\|\le3$ implies
\[
 (A^d)_{aa}\le\|A\|^{d-4}\|A^2\ket a\|^2\le15\cdot3^{d-4}.
\]
Summing the even tail with $x=6|t|$ gives
\[
\begin{aligned}
 \|q_a^{\mathcal M}(t)-u\|_1&\le B_4(t),\\
 B_4(t)&=\frac{15}{81}\left(\cosh x-1-\frac{x^2}{2!}-\frac{x^4}{4!}\right).
\end{aligned}
\]
Let $\mathcal M_0$ pair each leaf with its sibling.
Applying the bound to both walks at $t=1/4$ gives
\[
 \max_a\tfrac12\|q_a^{\mathcal M}(t)-q_a^{\mathcal M_0}(t)\|_1
 \le B_4(1/4)<0.003051.
\]

For $\mathcal M_0$ the partner map flips the low bit on the leaf range.
The six partial injections in the proof of Theorem~\ref{res:Theorem-4} therefore give a controlled block encoding at scale eight with $O(n)$ gates and qubits.
At fixed time, a constant number of controlled calls and reflections suffices to simulate this reference walk to total-variation error $10^{-3}$, including rotation synthesis~\cite{lc_LowChuang2019}.
The reflections cost $O(n)$ gates each.
Compute the bit length of the final heap address into a binary register, with code zero for the marker and $j+1$ for level $j$.
A reversible priority encoder on $k$ bits computes the nonzero flags and leading-bit positions of the two halves and selects the higher occupied half.
Padding to a power of two gives $C(k)=2C(k/2)+O(\log k)$, hence $O(n)$ gates and qubits including uncomputation.
Measuring this register sums probabilities within each level.
The total error is at most $B_4(1/4)+10^{-3}<1/200$.
Thus all level laws are within $\eta$ of a common sampler in maximum row-wise total variation, giving $S_{\rm eff}=0$ in Table~\ref{tab:master-summary}.

Conversely, $\|(e^{-itA}-I)\ket a\|\le |t|\sqrt{\deg(a)}$, so the starting level has probability at least $1-3t^2=13/16$.
Even with the allowed error it has probability greater than $1/2$.
Inputs $0$ and $2^k$ must give different output laws for each $0\le k<n$.
Every input wire must therefore be touched by a gate or belong to the $\lceil\log_2(n+1)\rceil$-bit output register.
This requires $\Omega(n)$ gates.

\emph{The sixth order is attained.}
For $N=16$, start at leaf $8$ and compare $\mathcal M_0$ with the matching $\mathcal M_1$ consisting of $(8,10)$, $(9,12)$, $(11,13)$, and $(14,15)$.
The probability of reaching vertex $9$ differs by $t^2+O(t^4)$ because only $\mathcal M_0$ contains $(8,9)$.
For the leaf level, put $v_r=P_3 A_{\mathcal M}^r\ket8$.
Successive multiplication by $A_{\mathcal M}$ gives
\[
\begin{aligned}
 &\big(v_0^\top v_6,v_1^\top v_5,v_2^\top v_4,\|v_3\|^2\big)\\
 &\qquad=\begin{cases}
 (32,13,20,13)&\text{for }\mathcal M_0,\\
 (30,12,19,11)&\text{for }\mathcal M_1.
 \end{cases}
\end{aligned}
\]
The weights in $c_{6,3}$ are $(-1,6,-15,10)/360$, so
\[
 q_8^{\mathcal M_0}(3;t)-q_8^{\mathcal M_1}(3;t)
 =t^6/40+O(t^8).
\]

For a site-resolved sampler accepting any vertex, take $t=1/4$.
For distinct $a,b$ in any simple graph with maximum degree three, the second-order integral remainder gives \[ \left|\bra b e^{-itA}\ket a+it A_{ba}\right| \le \tfrac12t^2\|A\ket b\|\,\|A\ket a\|\le3/32. \]
Every edge has probability at least $(5/32)^2$ and every nonedge has probability at most $(3/32)^2$.
At row-wise total variation error $1/200$ these intervals remain disjoint.
Thus a compiled sampler determines the adjacency through its transition laws.
Its circuit description has to distinguish the $\exp(\Omega(N\log_2 N))$ isomorphism classes counted in the proof of Theorem~\ref{res:Theorem-4}, even when the labels are chosen separately for each specimen.
The finite-gate counting arguments there give $\Omega(N)$ gates at unrestricted width and $\Omega(N\log_2 N/\log_2\log_2 N)$ for sufficiently large logarithmic width.
At fixed time and accuracy simulation using the corresponding full encodings takes a constant number of controlled calls, so both orders are attained.
Instance-dependent runtime tables and measurement controls are included in this circuit model.

\subsection{Circuit complexity of unlabelled trees}
\label{app:additional-graph-results}

\begin{appprop}[Packing unlabelled tree shapes]\label{prop:unlabelled-tree-packing}
At sizes $N=5\cdot2^h-1$, the scaffold construction of Appendix~\ref{app:geom-labels} gives $2^{\Omega(N)}$ nonisomorphic trees of maximum degree three and height $O(\log_2 N)$.
At fixed $0<\epsilon<1/4$ and a common admissible normalization, some of their adjacency matrices require $\Omega(N/\log_2 N)$ finite-alphabet gates even with free labels and unrestricted width.
\end{appprop}
\begin{proof}

Start with a complete binary tree with $m=2^h$ leaves.
At each leaf identify that vertex with the root of one of three rooted four-vertex trees.
The choices are a chain rooted at an end, a root with one child and two grandchildren, or a root with two children of which one has a child.
Every resulting tree has $N=5m-1$ vertices, maximum degree three and height at most $h+3$.
A rooted isomorphism preserves the first $h$ levels.
The scaffold has $2^{m-1}$ rooted automorphisms and the three attachments are pairwise nonisomorphic as rooted trees, so there are at least $3^m/2^{m-1}$ rooted shapes.
Forgetting the root identifies at most $N$ such shapes per unrooted tree.
This gives $2^{\Omega(N)}$ unrooted shapes at these sizes.
Adjacency matrices of different shapes differ by at least one in some entry in every labeling, so Lemma~\ref{res:Lemma-C.2} gives the unrestricted-width lower bound $\Omega(N/\log_2 N)$.

\end{proof}
\section{Multi-Field Compilation, Spectral Assembly, and Independent Channels}\label{app:generative-proofs}

\subsection{Collision multiplicity and transport normalization}
\begin{appprop}[Transport norm and collision multiplicity]\label{prop:collisions}
For a nonempty finite map $g:D\to Y$, let $b_{\rm inj}(g)$ be the minimum number of injective restrictions partitioning $D$.
Then \[ \begin{gathered} b_{\rm inj}(g)=\max_y|g^{-1}(y)|=\mu(g),\\ \|T_g\|=\sqrt{\mu(g)},\qquad T_g=\sum_{x\in D}|g(x)\rangle\langle x|. \end{gathered} \]
Every block encoding of $T_g$ to absolute error $\epsilon$ requires $\alpha\ge\sqrt{b_{\rm inj}(g)}-\epsilon$.
With weights $c_x$ on the inputs, the norm is $\max_y(\sum_{x:g(x)=y}|c_x|^2)^{1/2}$.
\end{appprop}

For $g_r(u,v)=(0^r,v)$, $2^r$ injective branches give normalization $2^{r/2}$.
The proof below realizes it in constant depth on adjacent system-ancilla pairs using $O(r)$ ancillas.

\paragraph{Injective branches and weighted transport norms.}\label{app:collision-proof}
\begin{proof}[Proof of Proposition~\ref{prop:collisions}]
Each injective restriction contains at most one point of a fiber; coloring each fiber attains the minimum $\mu(g)$ restrictions.
Direct multiplication gives $T_gT_g^\dagger=\sum_y|g^{-1}(y)|\,|y\rangle\langle y|$.
With weights the fiber size is replaced by the squared-modulus sum.
The contraction bound gives the claimed necessary normalization.
For the depth example, $T_{g_r}/2^{r/2}=(\bigotimes_{j=1}^r|0\rangle\langle+|)\otimes I$.
A Hadamard and CNOT from each system bit to a zero ancilla give $|0\rangle\langle0|H$ on compression.
All pairs act in parallel.
\end{proof}

\subsection{Spectral and Frobenius norm bounds for block assembly}\label{app:assembly-proof}
\begin{proof}[Proof of Proposition~\ref{res:Proposition-5.2}]
Let $a_{\mu\nu}$ be the initialized ancilla count of each local encoding.
Labels are padded to powers of two, with invalid labels representing zero blocks.
The circuit uses $\max_{\mu,\nu}a_{\mu\nu}+O(\log_2(2q))$ initialized ancillas and $O(\log_2(2q))$ additional signal qubits.
Preparation weights are computed classically, and Eq.~\eqref{eq:synthesis-conversion} gives finite-gate costs at any additional error budget.
First construct two nonnegative amplitude arrays $r_{\mu\nu},s_{\mu\nu}$ with \begin{equation} \sum_\nu r_{\mu\nu}^2\le1,\qquad\sum_\mu s_{\mu\nu}^2\le1,\qquad r_{\mu\nu}s_{\mu\nu}=\frac{c_{\mu\nu}}\alpha.\label{eq:original-16} \end{equation}
Form the bipartite support graph of $\mathcal{C}$, with separate row and column vertices.
On each connected component containing an edge, the corresponding rectangular submatrix $\mathcal{C}_k$ has positive leading left and right singular vectors $u,v$, satisfying $\mathcal{C}_k v=\sigma_k u$ and $\mathcal{C}_k^{\mathsf T}u=\sigma_k v$, where $\sigma_k=\|\mathcal{C}_k\|_{\rm op}$.
This follows by applying Perron--Frobenius to the connected nonnegative symmetric matrix with off-diagonal blocks $\mathcal{C}_k,\mathcal{C}_k^{\mathsf T}$.
On that component set \begin{equation} r_{\mu\nu}=\sqrt{\frac{c_{\mu\nu}v_\nu}{\alpha u_\mu}},\qquad s_{\mu\nu}=\sqrt{\frac{c_{\mu\nu}u_\mu}{\alpha v_\nu}}.\label{eq:original-17} \end{equation}
For isolated rows and columns, all corresponding success amplitudes are zero.
Row and column permutations decompose $\mathcal{C}$ into these rectangular components, so $\alpha=\max_k\sigma_k$.
The squared row sum of $r$ and squared column sum of $s$ equal $\sigma_k/\alpha\le1$.
Their products give~\eqref{eq:original-16}.
This handles reducible matrices and zero rows without division by zero.

Pad local ancillas to a common size $a$.
Construct row and column isometries into a common label space whose success parts are \[ \begin{aligned} L|\mu\rangle|\psi\rangle&=\sum_\nu r_{\mu\nu}|\mu,\nu,0\rangle|0^a\rangle|\psi\rangle+|\mathrm{fail}_{L,\mu}(\psi)\rangle,\\ R|\nu\rangle|\psi\rangle&=\sum_\mu s_{\mu\nu}|\mu,\nu,0\rangle|0^a\rangle|\psi\rangle+|\mathrm{fail}_{R,\nu}(\psi)\rangle. \end{aligned} \]
Complete each vector to unit norm using a separate failure flag: flag one for $L$, flag two for $R$.
Preserve the input label in each failure component, ensuring orthogonality between distinct inputs.
Invalid padded labels have only failure components.
The failure subspaces are mutually orthogonal and orthogonal to flag zero.
Thus both maps are isometries and extend to unitaries.

Let $S$ apply $U_{\mu\nu}$ on flag zero, controlled by the pair $(\mu,\nu)$, and act as identity on the failure subspaces.
Write $\widetilde A_{\mu\nu}$ for the locally represented operator.
The retained $(\mu,\nu)$ block of $L^\dagger SR$ for $c_{\mu\nu}>0$ is $r_{\mu\nu}s_{\mu\nu}\widetilde A_{\mu\nu}/c_{\mu\nu} =\widetilde A_{\mu\nu}/\alpha$.
For $c_{\mu\nu}=0$ the success amplitudes vanish and the block is zero.
The two distinct failure flags prevent any spurious overlap.
This gives the claimed normalization.

For $z_\nu=\|v_\nu\|$, the $\mu$th error component is bounded by $(\mathcal{E}z)_\mu$, hence $\|(\widetilde A-A)v\|\le\|\mathcal{E}\|_{\rm op}\|v\|$.
Uniform block error $\delta$ gives $q\delta$.
Conditional row and column preparations and their binary controls use $O(q^2)$ gates and $O(\log_2(2q))$ extra label wires.
Each local circuit runs once with reusable work.
The exact instance $A=\mathcal{C}\otimes I$ attains $\|\mathcal{C}\|_{\rm op}$, forcing $\alpha\ge\|\mathcal{C}\|_{\rm op}-\epsilon$ at error $\epsilon$.

One rotation can pad to $\|\mathcal{C}\|_{\rm F}$.
Recursive Frobenius padding gives the sum of squared leaf normalizations and bounds squared error by the sum of squared leaf errors.
Nested spectral norms can differ from the flat envelope norm.
\end{proof}

\emph{Regularized preparations.}
For $\eta>0$, let $\mathcal C'=\mathcal C+(\eta/q)\mathbf1\mathbf1^{\mathsf T}$, $\alpha'=\|\mathcal C'\|_{\rm op}$, and $u,v$ be its positive unit leading singular vectors.
Then $\alpha'\le\alpha+\eta$ and
\[
 \alpha'u-\mathcal C v=(\eta/q)\|v\|_1\mathbf1
 \ge(\eta/q)\mathbf1 ,
\]
with the analogous inequality for $\alpha'v-\mathcal C^{\mathsf T}u$.
Hence $u_\mu,v_\nu\ge\eta/(q\alpha')$.
Perturbing each vector by at most $\eta/(4q\alpha')$ in Euclidean norm changes each residual component by at most $\eta/(2q)$.
Equation~\eqref{eq:original-17} with these perturbed vectors, scale $\alpha'$ and the original $c_{\mu\nu}$ therefore still satisfies Eq.~\eqref{eq:original-16} at that scale.
Rounding the scale upward preserves these inequalities. Bound preparation errors using Eq.~\eqref{eq:synthesis-conversion}.

\subsection{Compilation from reversible moves and analytic coefficients}\label{app:generative-compilation}\label{app:product-structure}
The coordinate hypothesis means $x_j(I)=z_j(I)/Q_j\pmod1$ with fixed denominators, $O(\log_2 N)$ total binary digits, and clean reversible evaluation in $O(\log_2 N)$ gates on every padded address.
Transport domains exclude invalid addresses.
A Boolean description of $O(C_g)$ operations can be reversibly evaluated with $w_g=O(C_g)$ workspace by storing and reversing the computation; a supplied circuit can use less.

\begin{proof}[Proof of Theorem~\ref{res:Theorem-5}]
Set $\delta=\epsilon/(qW)$, where $W=\sum_\lambda |w_\lambda|>0$.
For $(\mu,\nu)\in E_\lambda$, let $f$ be the coefficient law of $F_{\lambda\mu\nu}$.
The Fourier estimate in the proof of Lemma~\ref{lem:analytic-compilers}\textup{(i)} gives \[ \begin{aligned} |\widehat f_0|&\le (B_\lambda)_{\mu\nu},\\ \sum_{k\ne0}|\widehat f_k| &\le 2^D\bigl[\coth^D(\pi R/2)-1\bigr](B_\lambda)_{\mu\nu}. \end{aligned} \]
Thus Eq.~\eqref{eq:lc-lcu-alpha} gives an error-$\delta$ block encoding of $F_{\lambda\mu\nu}$ with scale at most $b_D(B_\lambda)_{\mu\nu}+\delta$.
Composing with the exact transport of Lemma~\ref{res:Lemma-C.1} gives the same scale and error bound.

Let $C_\lambda$ collect the local scales, with zeros on absent blocks, and let $J_q$ be the $q\times q$ all-ones matrix.
A present block whose Fourier approximant vanishes can use a flagged zero compression at scale $\delta$.
Entrywise, \[ 0\le C_\lambda\le b_D B_\lambda+\delta J_q . \]
The matrix of block errors is bounded entrywise by $\delta J_q$.
The operator norm is monotone under entrywise domination of nonnegative matrices, and $\|J_q\|_{\rm op}=q$.
Hence Proposition~\ref{res:Proposition-5.2} gives each relation absolute error $e_\lambda\le q\delta$ and scale \[ \alpha_\lambda=\|C_\lambda\|_{\rm op} \le b_D\|B_\lambda\|_{\rm op}+q\delta . \]
An exact zero relation can be omitted.
Taking adjoints preserves normalization, error, and cost.

If all weighted scales vanish, a flagged zero encoding at scale $\epsilon$ satisfies Eq.~\eqref{eq:original-7}.
Otherwise put $\alpha_A=\sum_\lambda |w_\lambda|\alpha_\lambda$.
Prepare relation amplitudes $\sqrt{|w_\lambda|\alpha_\lambda/\alpha_A}$, apply the coefficient phase and the controlled relation circuit, and unprepare.
The compression is $\sum_\lambda w_\lambda\widetilde{\mathcal A}_\lambda/\alpha_A$, where $\widetilde{\mathcal A}_\lambda$ denotes the compiled relation or its adjoint as specified in Eq.~\eqref{eq:original-5}.
Since $qW\delta=\epsilon$ and $\|B_\lambda\|_{\rm op}\le qB$, we obtain \[ \begin{aligned} e_A&\le\sum_\lambda |w_\lambda|q\delta=\epsilon,\\ \alpha_A&\le b_D\sum_\lambda |w_\lambda|\,\|B_\lambda\|_{\rm op} +\epsilon\\ &\le b_DqWB+\epsilon . \end{aligned} \]
This proves Eq.~\eqref{eq:original-7}.

Generic label preparation and a binary traversal of branch controls use one controlled call per relation, $O(\Lambda)$ additional gates, $O(\log_2(2\Lambda))$ signal qubits, and reusable local workspace.
Substitution of $\delta=\epsilon/(qW)$ into Lemma~\ref{lem:analytic-compilers}\textup{(i)} gives the cutoff scale $K_A=1+\bigl[\ln(2+qWB/\epsilon)+D\ln(1+R^{-1})\bigr]/R$.
An integer cutoff of order $K_A$ suffices.
Adding $O(C_g)$ gates per transport and summing at most $q^2\Lambda$ local modules gives \begin{equation} \begin{aligned} G_A,T_{\rm serial} &=O\!\left(q^2\Lambda[C_g+K_A^D+\log_2 N\log_2(2+K_A)]\right),\\ Q_A&=O(w_g+\log_2(Nq\Lambda)+D\log_2(2+K_A)). \end{aligned} \label{eq:generative-exact-resources} \end{equation}
The sufficient signal and initialized ancilla counts are \[ \begin{aligned} a_{\rm sig}&=O(D\log_2(2+K_A)+\log_2(2q\Lambda)),\\ a_A&=O(w_g+\log_2 N+D\log_2(2+K_A)+\log_2(2q\Lambda)). \end{aligned} \]
All field and relation labels are padded by zero blocks.
Adding the system registers preserves the stated total-width order.

Put $L=\ln(2+qWB/\epsilon)$.
Since $L\ge\ln 2$, $K_A\le C_D(1+L/R)[1+\ln(1+R^{-1})]$ and $\log_2(2+K_A)=\Theta(\log_2(2+L/R))$.
Together with $C_g\ge\log_2 N$, these estimates give Eqs.~\eqref{eq:original-8} and~\eqref{eq:original-9}.
At fixed field and relation counts, coefficient parameters, and accuracy, the cutoff is constant, so $G_A=O(q^2\Lambda C_g)$ and $Q_A=O(w_g+\log_2 N)$.

For a prescribed scale, compile at error $\epsilon/2$.
The generated scale $\alpha_{\rm gen}$ then satisfies \[ \alpha_{\rm gen}\le b_D\sum_\lambda |w_\lambda|\,\|B_\lambda\|_{\rm op}+\epsilon/2 . \]
For either target $\alpha_0$ in Eq.~\eqref{eq:original-7} at accuracy $\epsilon$, a rotation of success amplitude $\alpha_{\rm gen}/\alpha_0\le1$ pads the encoding to $\alpha_0$.
Reserve the remaining $\epsilon/2$ for synthesis.
To use unit external weights, absorb each weight into its coefficient law, conjugating the weight for an adjointed module, and take the resulting bound $B$.
Then $W=\Lambda$ and the uniform target is $\alpha_{\rm tr}$ in Eq.~\eqref{eq:fixed-normalization}.
\end{proof}

\paragraph{Normalization of matrix-valued coefficients.}
Let $F:\mathbb T^D\to\mathbb C^{q\times q}$ have entrywise analytic envelope $B=(B_{\mu\nu})\ge0$ at radius $R$.
For sampled coordinates as in Definition~\ref{res:Definition-5.1}, the multiplier $\mathcal F=\sum_I F(x(I))\otimes|I\rangle\langle I|$ has an error-$\epsilon$ block encoding with \begin{equation} \alpha_{\mathcal F}\le 2^D\coth^D(\pi R/2)\|B\|_{\rm op}+\epsilon. \label{eq:original-20} \end{equation}
This is the identity-transport case of Theorem~\ref{res:Theorem-5}, using the largest entry of $B$ as the scalar analytic bound.
The spectral envelope captures the normalization benefit of matrix structure.
Full gate and width bounds are derived immediately below.

\begin{appprop}[Cartesian and tensor products of graphs]\label{prop:regular-graph-products}

Let $G_j$, $1\le j\le d$, have $N_j\ge2$, $\Lambda_j\le N_j^{c_0}$ for fixed $c_0$, and $(p,\chi_j)$-regularity with uniform constants and a common fixed $p\ge1$.
Assume each valid-address predicate fits its regularity budget.
On the product address set, let $N=\prod_jN_j$.
The Cartesian and tensor adjacency matrices are $A_\square=\sum_{j=1}^d I\otimes A_{G_j}\otimes I$ and $A_\otimes=\bigotimes_{j=1}^d A_{G_j}$, respectively.
The identities act on valid factor spaces and both operators vanish on invalid addresses.
Both presentations admit \begin{equation} \begin{gathered} G_0^{\rm nav},G_0^{\rm be}=O\!\left(\sum_j\chi_j[\log_2(2N_j)]^p\right)\\ {}=O\!\left((\max_j\chi_j)[\log_2(2N)]^p\right), \end{gathered} \label{eq:original-46} \end{equation} with width bounded by the first expression.
Normalizations may be chosen as \[ \alpha_\square=2^{\lceil\log_2(\sum_j\Lambda_j)\rceil},\qquad \alpha_\otimes=\prod_j2^{\lceil\log_2\Lambda_j\rceil}. \]
If $p=1$, $\sup_j\chi_j=O(1)$, and all factor supports are connected, both families have matching gate complexity $\Theta(\log_2 N)$ and exact upper constructions of width $O(\log_2 N)$.

\end{appprop}

\begin{proof}
For the Cartesian product, assign consecutive intervals of lengths $\Lambda_j$ to the factors in one global relation register, with a final invalid interval up to the next power of two.
Each interval of length $a$ decomposes into $O(\log_2(2a))$ dyadic intervals.
The resulting complete binary prefix partition has $O(\sum_j\log_2(2\Lambda_j))$ nodes, including padding.
Compute prefix indicators and combine those belonging to each factor.
If factor $j$ starts at offset $o_j$, compute its local label from the low $\lceil\log_2\Lambda_j\rceil$ bits of the global label by subtracting $o_j$ at cost $O(\log_2(2\Lambda_j))$.
Run each factor circuit once under its factor indicator and the global valid-address predicate.
This charges selection and gives the first bound in~\eqref{eq:original-46}; Lemma~\ref{res:Lemma-C.1} and Lemma~\ref{res:Lemma-C.2} give $\alpha_\square$.

For tensor navigation, supply a tuple of relation labels and evaluate each tagged map with a copy of the original tag.
Each factor reports directional validity through its tag change.
AND these flags; if all are valid, use the computed coordinates and flip the global tag, otherwise keep the original tuple.
Compute and clear these data at the sum of factor budgets.
Tensoring encodings gives $\alpha_\otimes$ and the additive gate bound.

Since $N_j\ge2$, $\sum_j\log_2(2N_j)=O(\log_2(2N))$.
For $p\ge1$, the sum of $p$th powers is at most the $p$th power of the sum.
This proves the second bound.
Connected factors give connected Cartesian support.
Tensor support need not be connected, but each varying bit in each factor flips along a supported factor edge.
Choose that edge and any supported edge in each other factor; the product transition flips the chosen bit.
At least $\sum_j\lceil\log_2 N_j\rceil\ge\log_2 N$ bits must be touched, and Lemma~\ref{res:Lemma-C.1} and Lemma~\ref{res:Lemma-C.2} prove both lower bounds.
\end{proof}

For an operator in Theorem~\ref{res:Theorem-5} whose transports are these product moves, Eq.~\eqref{eq:original-46} supplies the gate budget $C_g$ for the forward and inverse moves and their validity tests.

\paragraph{Entrywise encoding of matrix-valued coefficients.}\label{app:matrix-coefficients}
\begin{proof}[Matrix-valued coefficient specialization]
Let $B_{\max}=\max_{\mu,\nu}B_{\mu\nu}>0$ and $K_F=1+[\ln(2+qB_{\max}/\epsilon)+D\ln(1+R^{-1})]/R$.
Compile each nonzero entry at $\delta=\epsilon/q$.
Entrywise domination gives $C\le C_D(R)B+\delta J_q$ and $E\le\delta J_q$.
For nonnegative matrices $0\le C\le D'$, $|Cx|\le D'|x|$, so Proposition~\ref{res:Proposition-5.2} gives Eq.~\eqref{eq:original-20} and error at most $\epsilon$.
Shared workspace gives \begin{equation} \begin{aligned} G,T_{\rm serial} &=O\!\left(q^2[K_F^D+\log_2 N\log_2(2+K_F)]\right),\\ Q&=O(\log_2 N+\log_2(2q)+D\log_2(2+K_F)). \end{aligned} \label{eq:original-21} \end{equation}
Use a flagged zero block for $B_{\max}=0$ and charge validity predicates on non-power-of-two active sets.
\end{proof}

\paragraph{Gate bounds from reversible navigation.}
A $(p,\chi)$-regular presentation of all relation and field controls in Definition~\ref{res:Definition-C.1} supplies $C_g,w_g=O(\chi(\theta)[\log_2(2Nq\Lambda)]^p)$ by Lemma~\ref{res:Lemma-C.1}.
Substituting these bounds into Eqs.~\eqref{eq:original-8}--\eqref{eq:original-9} gives the corresponding compiled cost.
A smaller certified workspace can be substituted separately.

\subsection{Spacetime bounds for fixed disjoint translations}
\label{app:fixed-connectivity-proof}
\begin{proof}[Proof of Theorem~\ref{thm:fixed-connectivity}]
Choose the grid with $M=2^{\lceil\log_2(4\ln(B/\epsilon)/R)\rceil}$ and $N=M^D$.
The channel-growth hypothesis is \begin{equation} \ln(2q\Lambda)\le c_0\ln(B/\epsilon). \label{eq:fixed-growth} \end{equation}
Choose any distinct $s_1,\ldots,s_\Lambda\in\mathbb Z_M^D$; the translations and their labels are fixed across the coefficient family.
Field labels are padded by zero blocks.
All relation weights are one, so $W=\Lambda$.

On the chosen grid, Lemma~\ref{lem:analytic-all-grids} supplies a real packing with separation $4\epsilon$ and $\log_2 P_{\rm an}\ge c_DR^{-D}L^D\log_2(B/\epsilon)$, $L=\ln(B/\epsilon)$.
Pick its members independently in all $q^2\Lambda$ channels.
If one channel differs at $j$, its destination isolates the matrix element \[ \langle\mu,j+s_\lambda| (A_{\boldsymbol f}-A_{\boldsymbol f'})|\nu,j\rangle =f_{\lambda\mu\nu}(j/M)-f'_{\lambda\mu\nu}(j/M) \]
The matrix distance is therefore at least $4\epsilon$.
Since $\|A_{\boldsymbol f}\|\le q\Lambda B$, the common normalization is admissible.
Applying Eq.~\eqref{eq:capacity-local} to $P_{\rm an}^{q^2\Lambda}$ targets proves the lower bound.

For the upper bound, fixed shifts and their inverses have clean modular-addition circuits of $O(\log_2 N)$ gates and workspace.
Apply Theorem~\ref{res:Theorem-5} at error $\epsilon/2$, with unit relation weights and $W=\Lambda$.
Its cutoff is \[ \begin{gathered} K_A=1+\frac{\ln(2+2q\Lambda B/\epsilon) +D\ln(1+R^{-1})}{R}\\ {}=O(R^{-1}\ln(B/\epsilon)), \end{gathered} \] using Eqs.~\eqref{eq:original-1} and~\eqref{eq:fixed-growth}.
Since $\log_2 N=O(\log_2(2+R^{-1}\ln(B/\epsilon)))$, the unsuppressed bound in Eq.~\eqref{eq:generative-exact-resources} gives \[ \begin{aligned} G&=O\!\left(q^2\Lambda[R^{-1}\ln(B/\epsilon)]^D\right),\\ Q&=O\!\left(1+\log_2(2q\Lambda)+ \log_2(2+R^{-1}\ln(B/\epsilon))\right). \end{aligned} \]
Here $\log_2 N\log_2(2+K_A)$ and the navigation cost are bounded by $O([R^{-1}\ln(B/\epsilon)]^D)$ for fixed $D\ge1$.
At compilation error $\epsilon/2$, Eq.~\eqref{eq:original-7} with $W=\Lambda$ gives the generated scale \[ \alpha_{\rm gen}\le b_Dq\Lambda B+\epsilon/2\le\alpha_{\rm tr}. \]
One additional compression rotation with success amplitude $\alpha_{\rm gen}/\alpha_{\rm tr}$ pads the encoding to $\alpha_{\rm tr}$.

For $0<R\le1$, $\alpha_{\rm tr}=O(q\Lambda BR^{-D})$.
With $\eta=\epsilon/2$, \[ \begin{gathered} \log_2(2+\alpha_{\rm tr}G/\eta)\\ {}=O\!\bigl(\log_2(B/\epsilon)+\log_2(2q\Lambda)\\ {}+D\log_2(2+\ln(B/\epsilon)/R)\bigr)\\ {}=O(\log_2(B/\epsilon)). \end{gathered} \]
Equation~\eqref{eq:synthesis-conversion} therefore yields \[ \begin{aligned} V&\le C Q^2G\log_2(2+\alpha_{\rm tr}G/\eta)\\ &\le C_{D,c_0}q^2\Lambda R^{-D}\ln^D(B/\epsilon)\log_2(B/\epsilon)\\ &\quad{}\times\bigl[1+\log_2(2q\Lambda)+\log_2(2+R^{-1}\ln(B/\epsilon))\bigr]^2 . \end{aligned} \]
The approximation and synthesis errors sum to at most $\epsilon$.
The construction applies to every member of the analytic class.
Thus the tilde in Eq.~\eqref{eq:fixed-joint-bounds} suppresses only the squared logarithmic bracket in the preceding upper bound.
For $q$ polynomially bounded in $R^{-1}\ln(B/\epsilon)$, this is $O(\ln^2(2+R^{-1}\ln(B/\epsilon)))$ since $\Lambda\le N$.
\end{proof}

\subsection{Lower bounds for independent fields and rank-one operators}
\begin{appprop}[Lower bounds for independent coefficient channels]
\label{prop:independent-field-data}
Fix $q,\Lambda\ge1$, $N=2^n\ge\max\{2,\Lambda\}$, $B,R>0$, and $0<\epsilon<B/4$.
With fixed labels, constant $(B,R)$-analytic coefficients, and unit weights, Definition~\ref{res:Definition-5.1} admits $2^{q^2\Lambda}$ operators at pairwise distance at least $2B$.
Each uses $E_\lambda=[q]^2$ and $C_g,w_g=O(\log_2 N)$.
At the common normalization $\alpha_0=q\Lambda B$, local finite-gate circuits require \[ V_*=\Omega\!\left(\max\{\log_2(Nq),q^2\Lambda\}\right). \]
For nonnegative weights totaling $W$, some instance has norm $qBW$ and requires $\alpha\ge qBW-\epsilon$.
Equal weights $W/\Lambda$ give separation $2BW/\Lambda$, so the packing applies for $\epsilon<BW/(4\Lambda)$.
\end{appprop}
The sign-matrix construction and the stronger arbitrary-connectivity and continuous-gate variants are proved below.

\begin{apprem}[Low rank does not imply efficient coherent access]\label{rem:rank-one}
Even rank-one, norm-one matrices can require worst-case local spacetime $QT=\Omega(N)$ at normalization one and fixed error $\epsilon<1/4$, on a fixed labeled bounded-degree architecture with a finite gate alphabet, zero-initialized ancillas, and no unpriced advice.
Thus a classical low-rank factorization is not, by itself, a quantum resource certificate: coherent preparation and access to the factors must also be supplied and charged.
The sign-vector packing is given at the end of this subsection.
\end{apprem}

\paragraph{Gate-model bounds for independent coefficient channels.}\label{app:field-data}
For the sign family in Proposition~\ref{prop:independent-field-data}, the same packing gives the following gate-model refinements.
Put $H=q^2\Lambda$ and $w=n+\lceil\log_2 q\rceil$.
At this common normalization the following worst-case lower bounds hold, with fixed address encoding and no unpriced advice:
\begin{enumerate}[label=(\roman*)]
\item On a fixed bounded-degree architecture with a finite gate alphabet, \begin{equation} V_*=\Omega\!\left(\max\{\log_2(Nq),H\}\right).\label{eq:original-31} \end{equation}
\item For a finite gate alphabet and arbitrary wire connectivity, even with unrestricted clean ancillary width, \begin{equation} \begin{gathered} G_*\log_2(2+w+G_*)=\Omega(H),\\ G_*=\Omega\!\left(\frac H{\log_2(2+w+H)}\right). \end{gathered} \label{eq:original-32} \end{equation}
If the total width is at most $Q_{\max}$, then $G_*\log_2(2Q_{\max})=\Omega(H)$.
\item For arbitrary continuous one- and two-qubit gates, \begin{equation} \begin{gathered} G_*\bigl[\log_2(2+w+G_*)\\ {}+\log_2\left(2+\frac{\alpha_0}{\epsilon}\max\{1,G_*\}\right)\bigr]=\Omega(H). \end{gathered} \label{eq:original-33} \end{equation}
\end{enumerate}
Moreover, the factor $qW$ in a normalization bound is necessary in the worst case: for prescribed nonnegative weights of total weight $W$, a constant-coefficient instance has norm $qBW$, and hence every $(\alpha,a,\epsilon)$ encoding of that instance obeys $\alpha\ge qBW-\epsilon$.

\begin{proof}[Proof of Proposition~\ref{prop:independent-field-data} and its refinements]
For $0\le\lambda<\Lambda$, let $P_\lambda|j\rangle=|j+\lambda\pmod N\rangle$.
Distinct such shifts have disjoint matrix supports, and each shift and inverse has an $O(n)$ reversible arithmetic circuit.
Choose independent matrices $S_\lambda\in\{-1,+1\}^{q\times q}$ and set \[ A_S=B\sum_{\lambda=0}^{\Lambda-1}S_\lambda\otimes P_\lambda. \]
These instances use constant coefficient laws $f_{\lambda\mu\nu}=B(S_\lambda)_{\mu\nu}$, which satisfy the analytic bounds for every $R>0$.
A change in any of the $q^2\Lambda$ signs changes a matrix entry by $2B$, without cancellation from another shift.
Thus the operator distance is at least $2B$ and the family has the claimed cardinality.
Since $\|S_\lambda\|\le q$, all targets have norm at most $q\Lambda B$.

Apply Lemma~\ref{res:Lemma-C.2} to this packing.
The local finite-alphabet capacity gives Eq.~\eqref{eq:original-31}; arbitrary-pair capacity, with or without a width cap, gives Eq.~\eqref{eq:original-32}.
For continuous gates use net accuracy $\epsilon/[2\alpha_0\max\{1,g\}]$ for a $g$-gate circuit.
The added represented error is at most $\epsilon/2$, while $2B>3\epsilon$ preserves separation.
The same capacity lemma then gives Eq.~\eqref{eq:original-33}.

Finally, take all $S_\lambda=J_q$, the all-one matrix.
Every $P_\lambda$ fixes the uniform site vector, and $J_q$ has eigenvalue $q$ on the uniform field vector.
For nonnegative weights, $\bigl\|BJ_q\otimes\sum_\lambda w_\lambda P_\lambda\bigr\|=qBW$, where the matching upper bound follows from the triangle inequality.
The normalization bound in Appendix~\ref{app:end-to-end} gives the normalization lower bound.
\end{proof}\paragraph{Weight dependence of the lower bound.}
The packing counts independent field--relation data at unit weights, $W=\Lambda$.
For weights $W/\Lambda$ at fixed total $W$, its entrywise separation is $2BW/\Lambda$, and the same proof applies at $\epsilon<BW/(4\Lambda)$.
Duplicate modules can be combined before applying the construction.

\paragraph{A rank-one family with a linear spacetime lower bound.}\label{app:rank-one}
\begin{proof}[Rank-one obstruction in Remark~\ref{rem:rank-one}]
Choose exponentially many sign strings $z\in\{-1,1\}^N$ with pairwise Hamming distance greater than $N/4$.
Greedy removal of Hamming balls gives at least $2^{(1-H_2(1/4))N}$ strings up to polynomial factors, since a radius-$N/4$ ball contains at most $2^{NH_2(1/4)}$ strings, where $H_2$ is binary entropy.
Let $A_z=N^{-1/2}|z\rangle\langle0|$, with $|z\rangle$ the unnormalized sign vector.
These matrices have rank and norm one and pairwise operator distance greater than one.
Finite local circuits of spacetime at most $V$ number at most $\exp O(V)$: each wire per layer has constantly many choices, and summing widths and depths adds only a polynomial factor.
One circuit cannot approximate two separated targets, proving the claim.
\end{proof}

\subsection{Inhomogeneous tight-binding Hamiltonians}\label{app:orbital-example}
\paragraph{Onsite and hopping bounds for multiple orbitals.}
Let an $N$-site, $q$-orbital Hamiltonian be \[ H=H_0+\sum_{\lambda=1}^{\Lambda_+}\left(w_\lambda J_\lambda+\overline{w_\lambda}J_\lambda^\dagger\right), \] with a Hermitian onsite matrix and forward hopping coefficients having entrywise analytic bounds $(B_H,R_H)$.
Suppose forward partial injections have cost $C_{\rm hop}$ and workspace $w_{\rm hop}$, and coordinates satisfy Definition~\ref{res:Definition-5.1}.
Suppose, more precisely, that the onsite coefficients have a symmetric nonnegative analytic envelope $B_0$ and the forward coefficients have envelopes $B_\lambda$, all at radius $R_H$ and bounded entrywise by $B_H$.
Then \begin{equation} \begin{split} \alpha_H\le{}&2^D\coth^D(\pi R_H/2)\biggl[\|B_0\|_{\rm op}\\ &\quad+2\sum_{\lambda=1}^{\Lambda_+}|w_\lambda|\|B_\lambda\|_{\rm op}\biggr]+\epsilon. \end{split}\label{eq:original-37} \end{equation}
Apply Theorem~\ref{res:Theorem-5} with $B=B_H$, $R=R_H$, transport resources $(C_{\rm hop},w_{\rm hop})$, $\Lambda=1+2\Lambda_+$ and $W=1+2\sum_\lambda|w_\lambda|$.
Pair each compiled forward hop with its adjoint and symmetrize the onsite block to preserve Hermiticity.
An adjoint transposes the coefficient envelope and preserves its norm.
Scalar error $\epsilon/(qW)$ gives Eq.~\eqref{eq:original-37}.

As a concrete two-orbital example, let $U_{\rm sh}$ be the cyclic shift on a one-dimensional chain of $N=2^n$ sites and set \[ \begin{gathered} V(x)=\begin{pmatrix}v_1(x)&u(x)\\\overline{u(x)}&v_2(x)\end{pmatrix},\qquad T(x)=\operatorname{diag}(t_1(x),t_2(x)),\\ H=F_V+(I_2\otimes U_{\rm sh})F_T+F_T^\dagger(I_2\otimes U_{\rm sh}^\dagger). \end{gathered} \]
Here $F_V$ and $F_T$ are the sampled matrix-valued multipliers of Section~\ref{subsec:assembly-tools}.
Take real $v_j$ with bound $B_v$, complex orbital mixing $u$ with bound $B_u$, and hopping amplitudes $t_j$ with bound $B_t$, all analytic at radius $R$.
The coefficient envelopes are \[ B_0=\begin{pmatrix}B_v&B_u\\B_u&B_v\end{pmatrix},\qquad B_1=B_tI_2, \] so their norms are $B_v+B_u$ and $B_t$.
Consequently \begin{equation} \alpha_H\le2\coth(\pi R/2)(B_v+B_u+2B_t)+\epsilon.\label{eq:original-38} \end{equation}
For $B_H=\max\{B_v,B_u,B_t\}>0$, define $K=1+\bigl[\ln(2+B_H/\epsilon)+\ln(1+R^{-1})\bigr]/R$.
The sufficient arbitrary-gate count and serial depth are $\widetilde O(K+\log_2 N)$, with total width $O(\log_2 N+\log_2(2+K))$.
Here the tilde suppresses the factor $\log_2(2+K)$ multiplying the address cost.
The constants absorb the fixed two orbitals and three directed/onsite modules.
At fixed coefficient bounds and radius, the normalization is independent of the number of sites.
For the diagonal hopping envelope, spectral assembly contributes $B_t$ per direction, compared with the Frobenius certificate $\sqrt2B_t$.
This example displays both the physical hopping scale and the effect of matrix structure on normalization.

\begin{appprop}[Diametric hopping in physical site order]
\label{prop:diametric-orbital-rank}
Let $N=2^n\ge8$, $m=N/4$, and label the single-particle states $\ket{\mu,j}$ by orbital $\mu\in\{A,B\}$ and site $j\in\mathbb Z_N$.
All site arithmetic is modulo $N$.
Define \[ H_N=\sum_{j\in\mathbb Z_N}\bigl( \ket{B,j+2m}\bra{A,j}+\ket{A,j}\bra{B,j+2m}\bigr). \]
Then $H_N$ has an exact $(1,0,0)$ block encoding with two single-qubit $X$ gates, depth one, and width $n+1$.
In the contiguous dyadic partition of the physical sites, take $C_0=\{0,\ldots,m-1\}$ and $C_2=C_0+2m$.
For every $\widetilde H$ with $\|H_N-\widetilde H\|_{\rm op}<1$, the submatrix of $\widetilde H$ with rows $(B,C_2)$ and columns $(A,C_0)$ has rank $m$.
If both orbitals are retained in each cluster, the corresponding submatrix has rank $2m$.
\end{appprop}

\begin{proof}
The translation by $2m=N/2$ is its own inverse.
Thus $H_N=X_{\rm orb}\otimes U_{\rm sh}^{2m}$ flips the orbital and highest site bits in one layer, with width $n+1$ and normalization one.
The two quarter clusters have diameter $m-1$ and ring separation $m+1$.
With $J_A\ket s=\ket{A,s}$ and $J_B\ket s=\ket{B,2m+s}$ for $0\le s<m$, their compression is $J_B^\dagger H_NJ_A=I_m$.
For $\widetilde K=J_B^\dagger\widetilde HJ_A$ of rank below $m$, choose a unit vector $v$ in its kernel.
Then \[ \|H_N-\widetilde H\|_{\rm op} \ge \|I_m-\widetilde K\|_{\rm op} \ge \|(I_m-\widetilde K)v\|_2=1. \]
The zero block attains error one.
Including both orbitals yields $X_{\rm orb}\otimes I_m$, so the analogous rank threshold is $2m$.
\end{proof}

\paragraph{Effect of relabeling.}
Shift only the $B$-orbital labels by $2m$.
For $P_\mu=\ket\mu\bra\mu$ and $W=P_A\otimes I_N+P_B\otimes U_{\rm sh}^{2m}$, $W^\dagger H_NW=X_{\rm orb}\otimes I_N$.
The original index rule already gives sparse access~\cite[Lemma~3.5]{lc_Nguyen2022}.
The rank witness thus concerns the specified spatial partition.

Adding $tI_2\otimes(U_{\rm sh}+U_{\rm sh}^\dagger)$ for $t>0$ connects the rings and preserves $J_B^\dagger H_N(t)J_A=I_m$ because the added shifts preserve orbital.
A three-unitary LCU gives normalization $1+2t$ and $O(\log_2 N)$ gates per call.
\subsection{Simulation and lower bounds for analytic hopping}
\label{app:analytic-hopping-simulation}\label{app:collective-bounds}
\begin{proof}[Proof of Corollary~\ref{cor:collective-couplings}]
For part (i), compile each coefficient law by the Fourier construction of Section~\ref{sec:analytic} at absolute error $\delta=\eta/(2qW)$.
The clean partial injections of Section~\ref{sec:encodings} implement the corresponding moves at scale one.
Within a relation $\lambda$, let $C_\lambda$ and $E_\lambda$ collect the resulting encoding scales and absolute errors over the orbital pairs.
The scalar bounds and entrywise domination give \[ \|C_\lambda\|_{\rm op}\le b_D\|B_\lambda\|_{\rm op}+q\delta, \qquad \|E_\lambda\|_{\rm op}\le q\delta . \]
Proposition~\ref{res:Proposition-5.2} gives these normalization and error bounds for the whole relation.
Taking an adjoint preserves both.
The weighted sum has error at most $qW\delta=\eta/2$ and scale at most $b_D\sum_\lambda|w_\lambda|\|B_\lambda\|_{\rm op}+\eta/2$.
Theorem~\ref{res:Theorem-5}, applied at this accuracy, gives the arbitrary-gate and width bounds in Eq.~\eqref{eq:hopping-call-resources}.
Classical coefficient preprocessing uses the input model of Section~\ref{sec:analytic}.

If $U$ represents $\widetilde H/\alpha$, the Hermitian unitary $\ket0\bra1\otimes U+\ket1\bra0\otimes U^\dagger$, compressed on the new flag in $\ket+$ and the original signal ancillas, represents $(\widetilde H+\widetilde H^\dagger)/(2\alpha)$.
Since $H$ is Hermitian, taking this Hermitian part preserves the matrix error bound.
It costs a constant number of controlled calls.
For finite-gate implementation, synthesize the controlled circuit and use its exact adjoint, reserving the remaining $\eta/2$ for synthesis as in Eq.~\eqref{eq:synthesis-conversion}.
Duhamel's bound gives evolution error at most $|t|\eta$.
For $\tau=\alpha|t|$, truncating the Jacobi--Anger series at degree $d$ has a tail bounded by $2\sum_{k>d}(\tau/2)^k/k!$.
Choosing $d=O(1+\tau+\ln(1/\xi))$ makes this bound at most $\xi/32$.
Dividing the truncated polynomial by one plus the tail bound gives a bounded GQSP signal with error at most $\xi/16$.
Budgeting a further $\xi/16$ for synthesis gives probability bias at most $3\xi/8$ with $2d$ controlled walks~\cite{lc_LowChuang2019,lc_MotlaghWiebe2024}.

For the shot count in part (i), Hoeffding's inequality gives sampling error at most $\xi/2$ with probability at least $1-\beta$.

For part (ii), the forward and reverse displacements are disjoint, so each forward transition selects one law, \begin{equation} \langle j+s_\lambda,\mu|H_{\boldsymbol f}|j,\nu\rangle = f_{\lambda\mu\nu}(j/M). \label{eq:hopping-unique-entry} \end{equation}
In fact, take any $M\ge2$, $0<\eta\le B/4$, and $R\ge R_{\min}(L;D)$ as in Eq.~\eqref{eq:analytic-radius-threshold}.
Put $r=[\min\{M,1+L/R\}]^D$.
Lemma~\ref{lem:analytic-all-grids} gives a scalar packing of size $P_{\rm an}$ with $\ln P_{\rm an}\ge c_D rL$ and separation greater than $2\eta$ in the sampled supremum norm.
Independent choices in the $q^2\Lambda$ channels give $P_{\rm an}^{q^2\Lambda}$ Hamiltonians.
For any distinct pair, Eq.~\eqref{eq:hopping-unique-entry} exhibits a matrix element of their difference of magnitude greater than $2\eta$.
The local circuit count in Eq.~\eqref{eq:capacity-local} and the system width therefore give, at every common admissible normalization $\alpha$, \begin{equation} V_*(\{H_{\boldsymbol f}\};\alpha,\eta) \ge c_D\max\{\log_2(Nq),\,q^2\Lambda rL\}. \label{eq:hopping-allgrid-lower} \end{equation}

On the grid in part (ii), $rL=\Theta_D(R^{-D}L^{D+1})$.
For the upper bound let $A_{\boldsymbol f}$ contain the unit-weight forward terms, so $H_{\boldsymbol f}=A_{\boldsymbol f}+A_{\boldsymbol f}^\dagger$.
Compile $A_{\boldsymbol f}$ at error $\eta/4$ as in the proof of Theorem~\ref{thm:fixed-connectivity} in Appendix~\ref{app:fixed-connectivity-proof}.
The fixed shifts and their inverses each cost $O(\log_2 N)$ gates.
Adding the compiled operator and its adjoint doubles its scale and gives matrix error at most $\eta/2$.
Pad the scale to $\alpha_H=2b_Dq\Lambda B+\eta$ and use the remaining error budget for synthesis.
Replacing $L$ in the compiler by $\ln(4B/\eta)$ changes the cutoff by at most a constant factor on this grid.
The upper bound in Eq.~\eqref{eq:hopping-joint-access} incurs at most a factor $O([1+\log_2(2q\Lambda)+\log_2(2+L/R)]^2)$ over the packing lower bound.
\end{proof}

\paragraph{Short-time propagators.}
In the regime of Corollary~\ref{cor:collective-couplings}(ii), the same spacetime lower bound holds for a full propagator with specified phase, at operator-norm error $|t|\eta$ and $0<2q\Lambda B|t|\le1/4$.
Indeed $h=2q\Lambda B$ bounds $\|H_{\boldsymbol f}\|_{\rm op}$ since each forward term has norm at most $qB$.
For any two members of the family, set $\Delta=H-H'$ and $U_H(t)=e^{-itH}$.
Subtracting $\Delta$ from the integrand in Duhamel's formula and using $\|e^{-iuH}-I\|\le |u|h$ gives \[ \|U_H(t)-U_{H'}(t)+it\Delta\|\le |t|^2 h\|\Delta\|. \]
The high-precision scalar packing has separation at least $4\eta$, so the corresponding propagators are separated by at least $|t|(1-|t|h)4\eta\ge3|t|\eta$.
Equation~\eqref{eq:capacity-local} then gives the lower bound for this full-operator task.

\paragraph{Two orbital sectors.}
For onsite, half-period, or opposite displacements, keep the forward and reverse terms in separate labeled sectors, \[ \mathcal H(A)=\begin{pmatrix}0&A^\dagger\\ A&0\end{pmatrix}. \]
Keeping the flag of the Hermitian unitary above and ordering its two sectors accordingly encodes $\mathcal H(A)$ at the scale and error of $A$.
Since $\|\mathcal H(A)-\mathcal H(A')\|=\|A-A'\|$, the joint bound of Theorem~\ref{thm:fixed-connectivity} transfers to this Hermitian family for any $1\le\Lambda\le N$ distinct forward shifts, at $\alpha_{\rm tr}$ in Eq.~\eqref{eq:fixed-normalization} with $\epsilon=\eta$.
The same identity transfers the scalar-kernel packing of Section~\ref{subsec:analytic-kernel-matrices} to a Hermitian coupling with a quadrature kernel as its off-diagonal block.

\paragraph{Conditional walk-count and normalization bounds.}
Let a degree-$d$ polynomial $p$, bounded by one on $[-1,1]$, represent the detected block of a walk algorithm.
Set $h_0=\|H\|+\delta_H$ for $\|\widetilde H-H\|\le\delta_H$.
When $\alpha\ge2h_0$, Bernstein's polynomial inequality gives $|p'(x)|\le 2d/\sqrt{3}$ on the spectrum of $\widetilde H/\alpha$.
For a complex polynomial one applies the real inequality to a phase-rotated real part.
For orthogonal input and output states, subtracting $p(0)I$ yields \[ \big|\langle o|p(\widetilde H/\alpha)|i\rangle\big| \le \frac{2d h_0}{\sqrt{3}\,\alpha}. \]
Thus a size-independent transition probability at fixed additive accuracy requires $d=\Omega(\alpha/g)$ if $h_0=O(g)$.
The upper bound at $\alpha=O(g)$ and $g|t|=\Theta(1)$ follows from Corollary~\ref{cor:collective-couplings}(i).

For a monomial unitary $U$, $|\langle v|U|j\rangle|\le\|v\|_\infty$.
Taking this matrix element of an LCU and charging its operator error gives the monomial lower bound in Sec.~\ref{subsec:general-ham-sim}.
For the direct outer-product construction, the sum of the absolute weights of unit-vector factors bounds the nuclear norm.
To see the stated degree dependence, select strong site pairs greedily across the two clusters, discarding pairs whose endpoints are joined to the selected endpoints.
At degree $d_{\max}$ each choice eliminates $O(d_{\max}^2)$ candidates.
Compress onto left and right singular directions of the surviving pairs.
The resulting diagonal submatrix has $\Omega(r/d_{\max}^2)$ singular values of order at least $g$.
At operator error smaller than a fixed fraction of this threshold, their sum gives the claimed normalization bound.

\section{Energy Readout and Circuit Resources for Analytic Oscillator Masses}\label{app:osc-analytic-mass}

\subsection{From Newton's equation to one measured probability}

Orient each intersite spring $e=(i,j)$ and give column $e$ of the weighted incidence matrix $C_{\rm inc}$ entries $+\sqrt{\kappa_e}$ and $-\sqrt{\kappa_e}$ at its endpoints.
A spring pinning site $i$ to a wall has the single entry $\sqrt{\kappa_i^{\rm pin}}$.
Thus $F=C_{\rm inc}C_{\rm inc}^{\mathsf T}$ is the stiffness matrix and $\mathcal{M}\ddot{u}=-Fu$, where $\mathcal{M}=\operatorname{diag}(m_j)$.
Write $p=\mathcal{M}^{1/2}\dot{u}$, $z=C_{\rm inc}^{\mathsf T}u$, and $E=(\norm{p}^2+\norm{z}^2)/2>0$.
Then \begin{equation} \begin{gathered} \ket{\psi(t)}=\frac{1}{\sqrt{2E}}\binom{p(t)}{-iz(t)},\qquad i\partial_t\ket{\psi(t)}=H\ket{\psi(t)},\\ H=\begin{pmatrix}0&B\\ B^{\mathsf T}&0\end{pmatrix},\qquad B=\mathcal{M}^{-1/2}C_{\rm inc}. \end{gathered} \label{eq:osc-app-generator} \end{equation}
Indeed, $\dot{p}=-Bz$ and $\dot{z}=B^{\mathsf T}p$.
Projecting onto mass label $v$ measures $p_v(t)^2/(2E)$, the fraction of total energy stored as kinetic energy in oscillator $v$.
In the BQP-complete launch family, $u(0)=0$ and $p(0)$ is supported on two known labels with equal opposite amplitudes, requiring $O(n)$ gates to prepare; the final readout checks one sector flag and an $n$-bit label.

\subsection{Mass and spring block encodings}

Let $d_{\max}$ bound the maximum number of springs incident to any site (including wall pinning) and let $\kappa_{\max}$ bound all spring constants.
Applying the incidence block-encoding construction with unit masses yields a controlled block for $C_{\rm inc}/\alpha_C$ at scale $\alpha_C=\sqrt{2d_{\max}\kappa_{\max}}$~\cite[Appendix~A, Lemmas~8--9]{osc_Babbush2023}.
For $m_j=m(j/N)\ge m_{\min}>0$, define \begin{equation} \begin{gathered} f_j=\sqrt{\frac{m_{\min}}{m_j}},\qquad D_f=\operatorname{diag}(f_j),\\ \frac{B}{\alpha_{\rm osc}}=D_f\frac{C_{\rm inc}}{\alpha_C},\\ \alpha_{\rm osc}=\frac{\alpha_C}{\sqrt{m_{\min}}}=\sqrt{\frac{2d_{\max}\kappa_{\max}}{m_{\min}}}. \end{gathered} \label{eq:osc-app-factor} \end{equation}
Using separate signal registers for the two factors, switching between the product circuit and its adjoint on the two sector branches, and flipping the sector flag yields the Hermitian generator $H$ in Eq.~\eqref{eq:osc-app-generator} at the same scale $\alpha_{\rm osc}$.
A general Fourier encoding of $D_f$ with scale $a_f$ multiplies $\alpha_{\rm osc}$ by $a_f$; any holomorphic mass law bounded away from zero on a fixed strip around the real axis gives an analytic certificate for the positive real branch of $m^{-1/2}$.
Both profiles below achieve $a_f=1$ exactly.

\paragraph{Sinusoidal mass.}
Take $m(x)=m_0[1-\rho\cos(2\pi x)]$, $0<\rho<1$, with $m_{\min}=m_0(1-\rho)$.
From the binomial series and $\binom{2s}{s}\le 4^s$, the degree-$r$ cosine polynomial \begin{equation} \begin{gathered} f_r(x)=\sqrt{1-\rho}\sum_{s=0}^{r}\frac{\binom{2s}{s}}{4^s}\rho^s\cos^s(2\pi x),\\ \norm{f-f_r}_\infty\le\frac{\rho^{r+1}}{\sqrt{1-\rho}} \end{gathered} \label{eq:osc-app-truncation} \end{equation} approximates $f$ uniformly.
Because every power of $\cos(2\pi x)$ has nonnegative Fourier coefficients, the absolute sum of the Fourier weights of $f_r$ equals $f_r(0)\le f(0)=1$.
Assigning the residual weight $1-f_r(0)$ to a branch that flips a clean flag (zero signal block) gives exact subnormalization $1$.
At $\rho=1/4$ and $r=10$, Eq.~\eqref{eq:osc-app-truncation} bounds the mass-factor error by $2.76\times 10^{-7}$ using at most $2r+1=21$ frequencies.
At fixed $\rho$, $r=O(\log_2(1/\delta))$ suffices for error $\delta$, and Lemma~\ref{lem:analytic-compilers}\textup{(i)} gives $O(r+n\log_2(2+r))$ arbitrary one- and two-qubit gates after computing the scalar coefficients once classically.

\paragraph{Exact three-mode profile.}
For $m(x)=m_{\min}[8/(7+\cos(2\pi x))]^2$, let $D_\pm\ket{j}=e^{\pm 2\pi i j/N}\ket{j}$.
The mass block is exact: \begin{equation} D_f=\frac{14}{16}I+\frac{1}{16}D_++\frac{1}{16}D_-. \label{eq:osc-app-three-mode} \end{equation}
Prepare four selector qubits with Hadamards, apply $D_+$ on selector value $14$, apply $D_-$ on selector value $15$, apply the identity on values $0,\ldots,13$, and invert the Hadamards.
Computing and uncomputing the two 4-bit selector predicates takes $O(1)$ gates.
Writing $j=\sum_{\ell=0}^{n-1} 2^\ell j_\ell$, each selected $D_\pm$ factors into single-qubit phase gates of angles $\pm 2\pi 2^{\ell-n}$ on address bits $j_\ell$.
The complete block uses at most $2n$ singly-controlled phase gates and $O(1)$ additional gates on $n+O(1)$ qubits, with external control folded directly into the selector predicates.
Since $f(0)=1$, this circuit attains the minimum possible subnormalization $1$.
At $N=2^{20}$ it requires at most $40$ controlled phases; synthesizing all rotations to total error $\delta$ costs $O(n\log_2(2+n/\delta))$ Clifford+$T$ gates, and sweeping the selector past the address register and back on a 1D qubit line adds $O(n)$ SWAPs.

\subsection{Evolution, precision, and comparison against entrywise and reversible-oracle loading}

For a mass-block scale $a_f$, let $\alpha_H=a_f\alpha_{\rm osc}$.
Allocate operator-norm error at most $\delta=\xi/[32(1+\alpha_H|t|)]$ to each normalized factor, including synthesis.
The two contractions then have product error at most $2\delta$.
The absolute Hamiltonian error satisfies $\epsilon_H\le 2\alpha_H\delta$ and hence $|t|\epsilon_H\le\xi/16$ as in Corollary~\ref{cor:collective-couplings}\textup{(i)}.
With $q_t=1+\alpha_H|t|+\ln(1/\xi)$, each shot uses $O(q_t)$ controlled walks.
Independent sampling at failure probability $\beta$ uses \begin{equation} \begin{gathered} N_{\rm shots}=\bigl\lceil 2\xi^{-2}\ln(2/\beta)\bigr\rceil,\\ G_{\rm total}=O\!\left(N_{\rm shots}\bigl[G_{\rm io}+q_t(G_{\rm spr}+G_f)\bigr]\right) \end{gathered} \label{eq:osc-app-total} \end{equation} arbitrary gates, where $G_f$ is the mass-block cost, $G_{\rm spr}$ covers reversible neighbor/spring access, the controlled incidence block and its inverse, and walk reflections, and $G_{\rm io}$ covers state preparation and readout.
With coherent preparation, its inverse, and a target reflection, amplitude estimation reduces the outer scaling to $O(\xi^{-1}\log_2(1/\beta))$ simulation calls.

\paragraph{Comparison against entrywise loading and reversible fixed-point evaluation.}
The four constructions in Table~\ref{tab:osc-comparison} share the spring circuit $G_{\rm spr}$.
The entrywise, reversible-arithmetic, and direct Fourier constructions attain $a_f=1$ for the three-mode profile in Eq.~\eqref{eq:osc-app-three-mode}.
\begin{enumerate}[label=\textup{(\roman*)}]
\item \emph{Entrywise diagonal rotation loading~\cite[Eq.~(34)]{osc_Luangsirapornchai2025}:} Applies one address-controlled rotation per site $j\in\{0,\ldots,N-1\}$, incurring $N=2^n$ multi-controlled rotations per call ($2^{20}$ at $N=2^{20}$), which grows exponentially in $n$ even for smooth analytic mass profiles.
\item \emph{Reversible fixed-point oracle evaluation (instantiating Ref.~\cite{osc_Babbush2023}):} Given an efficiently computable analytic rule $m(x_j)$, a general-purpose oracle evaluates $m(x_j)$ and $f(x_j)=\sqrt{m_{\min}/m(x_j)}$ to $b=\Theta(\log_2(1/\delta))$ fixed-point bits into a coherent work register (via piecewise polynomial or CORDIC evaluation of $\cos(2\pi x_j)$ followed by Newton--Raphson inverse-square-root iterations), encodes the amplitude via an inequality comparator or controlled rotation, and uncomputes all intermediate registers.
Even for the special three-mode law where $f(x)=(7+\cos(2\pi x))/8$ avoids the square root, coherently computing and uncomputing a $b$-bit fixed-point cosine allocates $\Omega(b)$ working ancilla qubits and $\Theta(b^2)$ Toffoli gates under schoolbook multiplication (or $\widetilde{O}(b)$ Toffolis with asymptotically fast arithmetic) on every call.
\item \emph{Direct Fourier LCU (Eq.~\eqref{eq:osc-app-three-mode}):} By exploiting the phase factorization $e^{\pm 2\pi i j/N}=\prod_{\ell=0}^{n-1}e^{\pm 2\pi i 2^{\ell-n}j_\ell}$, our circuit avoids coherent function-value registers altogether, using only $4+O(1)$ ancillas and at most $2n$ singly-controlled single-qubit phases ($O(n\log_2(2+n/\delta))$ Clifford+$T$ gates after synthesis).
On general simple-spring networks where $\mathcal{M}^{-1/2}F\mathcal{M}^{-1/2}$ does not cancel back to a constant-coefficient stencil, this eliminates coherent arithmetic overhead per call while retaining $\alpha_{\rm osc}$.
\item \emph{Dyadic GQSP.}
For a general positive analytic mass law in one dimension, the dyadic circuit of Lemma~\ref{lem:analytic-compilers}\textup{(ii)} uses one signal ancilla.
Rescaling the bounded approximation to $f$ as in Sec.~\ref{subsec:osc-analytic-mass} gives mass scale $a_f=1+\eta$ and Hamiltonian scale $(1+\eta)\alpha_{\rm osc}$.
\end{enumerate}

\subsection{An exact BQP-completeness certificate and collective spring ports}

Using the unit-mass BQP-complete construction of Babbush \emph{et al.}~\cite[Appendix~C.1, Eqs.~(C4)--(C6)]{osc_Babbush2023}, the stiffness matrix is $A_0=4I-W$, where $W$ is symmetric, entrywise nonnegative, and zero-diagonal.
Each row couples to at most two adjacent clock layers (row sum $1$ for encoded permutations, $\sqrt{2}$ for encoded Hadamards), giving $\sum_{j\ne i} W_{ij}\le 2\sqrt{2}$.
Unused binary labels are padded by isolated pinned oscillators.

Fix any positive analytic mass law with contrast $\chi=m_{\max}/m_{\min}<2$ ($\chi=5/3$ for the sinusoidal profile at $\rho=1/4$; $\chi=16/9$ for the three-mode profile).
On the same intersite edges set \begin{equation} \kappa_{ij}=W_{ij}\sqrt{m_i m_j}\quad(i\ne j),\qquad \kappa_i^{\rm pin}=4m_i-\sum_{j\ne i}\kappa_{ij}. \label{eq:osc-app-compensated} \end{equation}
All pinning springs are strictly physical because $\kappa_i^{\rm pin}/m_i\ge 4-2\sqrt{2\chi}>0$.
The resulting stiffness matrix has diagonal $4m_i$ and off-diagonal entries $-W_{ij}\sqrt{m_i m_j}$, giving \begin{equation} F=\mathcal{M}^{1/2}A_0\mathcal{M}^{1/2},\qquad y=\mathcal{M}^{1/2}u,\qquad \ddot{y}=-A_0 y. \label{eq:osc-app-equivalence} \end{equation}
Setting $u(0)=0$ and $\dot{u}_i(0)=p_i(0)/\sqrt{m_i}$ preserves $2E=\norm{\dot{y}}^2+y^{\mathsf T}A_0 y$ and $\dot{y}_v(t)^2/(2E)=P_v(t)$ identically.
The spring rules in Eq.~\eqref{eq:osc-app-compensated} require boundedly many neighbor queries and mass evaluations computable to $b$ bits in $\mathrm{poly}(n,b)$ time, while $d_{\max}$ and $\kappa_{\max}/m_{\min}$ remain bounded.
Hence the promise gap and BQP-completeness of Ref.~\cite{osc_Babbush2023} carry over directly to either analytic mass law: against \emph{all classical algorithms} (including those informed of Eq.~\eqref{eq:osc-app-equivalence}), simulating $\ddot{y}=-A_0 y$ remains BQP-complete.
As emphasized in Sec.~\ref{subsec:osc-analytic-mass}, a competing \emph{quantum} simulator supplied with Eq.~\eqref{eq:osc-app-compensated} can likewise exploit Eq.~\eqref{eq:osc-app-equivalence} directly; the quantum gate advantage of Eq.~\eqref{eq:osc-app-three-mode} applies to general networks whose springs do not algebraically cancel $\mathcal{M}^{-1/2}$.

\paragraph{Collective spring ports.}
To isolate microscopic subnormalization scaling on the same observable, replace each selected base site $i$ by $s_i=K$ synchronized replicas ($K$ a power of two; $s_i=1$ elsewhere, keeping launch and detector sites unsplit).
Assign each replica mass $m_i/s_i$, each replicated bond strength $\kappa_{ij}/(s_i s_j)$, and each local pin $\kappa_i^{\rm pin}/s_i$.
Synchronized replicas receive $1/s_i$ of the base force, follow the base trajectory, and preserve $P_v(t)$.
On the replicated Hilbert space, a collective base port maps endpoint $(i,a)$ to the normalized uniform superposition over the $s_j$ opposite replica labels with amplitude $\pm\sqrt{\kappa_{ij}/m_i}$.
Retaining the source index makes each fixed-port orientation an isometry on valid inputs, using $O(\log_2 K)$ extra gates and address bits and yielding a $K$-independent global subnormalization.

Conversely, across an order-one bond from an unsplit endpoint $i$ to a split endpoint $j$ ($h=\sqrt{\kappa_{ij}/m_i}$), any native-basis monomial unitary has overlap at most $1/\sqrt{K}$ with the uniform outgoing replica mode.
Writing a microscopic approximation $\widetilde{H}=\sum_\ell c_\ell U_\ell$ at operator error $\epsilon<h$ and taking the matrix element between $(i,\text{unsplit})$ and the uniform outgoing mode forces $\sum_\ell|c_\ell|\ge(h-\epsilon)\sqrt{K}$.
Likewise, the uniform sparse scale $s\max_{uv}|H_{uv}|$ is $\Theta(K)$ whenever both base endpoint amplitudes are order one, since the unsplit endpoint has at least $K$ neighbors while a replica at the opposite endpoint retains an order-one incidence entry.
This comparison assumes an efficiently computable replication rule and quantifies the penalty of basis-agnostic microscopic encodings; for synchronized initializations, explicit symmetry reduction back to the base network also achieves $K$-independent evolution cost.
\section{Coefficient bounds for finite-difference and finite-volume operators}
\label{app:applications}
\subsection{Jacobian coefficients and reversible moves}\label{app:pde-proof}
\begin{proof}[Proof of Corollary~\ref{cor:pde-interface}]
We give sufficient bounds on the coefficients of the Jacobian at $\bar u$.
Suppose the reference fields $\bar u_\nu$ and material fields $c_a$ are $(B_u,R_u)$-analytic and $(B_c,R_c)$-analytic, respectively.
On the periodic strip $|\operatorname{Im}z_j|<R<\min(R_u,R_c)$ their moduli are bounded by $U_R=B_u(1-R/R_u)^{-D}$ and $C_R=B_c(1-R/R_c)^{-D}$ (Lemma~\ref{lem:analytic-compilers}(i)).

\emph{Finite differences.}
Let the row residual $\mathcal P_\mu(x,Z,c)$ depend on differences $Z_{\nu,\beta}(x)=h^{-|\beta|}\sum_{\lambda\in I_\beta} w_{\beta,\lambda}\bar u_\nu(x+h\lambda)$.
Real shifts preserve the strip, so $|Z_{\nu,\beta}|\le h^{-|\beta|}U_R\sum_{\lambda\in I_\beta}|w_{\beta,\lambda}|$.
Assume $\mathcal P_\mu$ is periodic in $x$ and holomorphic on a neighborhood of the resulting arguments, with $|c_a|\le C_R$ and $|\partial\mathcal P_\mu/\partial Z_{\nu,\beta}|\le P^{\rm FD}_{\mu;\nu,\beta}$ throughout that domain.
Differentiating with respect to the field at offset $\lambda$ gives the row coefficient and a uniform bound on the strip, \[ \begin{aligned} b_{\lambda,\mu\nu}^{\rm FD}(x) &=\sum_{\beta:\lambda\in I_\beta}h^{-|\beta|}w_{\beta,\lambda} \frac{\partial\mathcal P_\mu}{\partial Z_{\nu,\beta}}(x,Z(x),c(x)),\\ B_{\lambda,\mu\nu}^{\rm FD} &=\sum_{\beta:\lambda\in I_\beta}h^{-|\beta|}|w_{\beta,\lambda}|\, P^{\rm FD}_{\mu;\nu,\beta}. \end{aligned} \]

\emph{Finite volumes.}
Write the row residual as $\sum_r\omega_r(h)\Phi_{\mu r,h}(x,V_r,c_r)$, where $V_r$ contains the neighboring cell values on stencil $I_r$ and $\Phi_{\mu r,h}$ includes reconstruction and flux evaluation.
The weights include face measures and inverse cell volumes.
For cell averages or quadratures formed from real shifts with total variation one, $|V_{\nu,\lambda}|\le U_R$ and $|c_{r,a}|\le C_R$ on the strip.
Assume the flux maps are periodic in $x$ and holomorphic on a neighborhood of these arguments, with $|\partial\Phi_{\mu r,h}/\partial V_{\nu,\lambda}| \le P^{\rm FV}_{\mu r;\nu,\lambda}$.
The corresponding coefficient and bound are \[ \begin{aligned} b_{\lambda,\mu\nu}^{\rm FV}(x) &=\sum_{r:\lambda\in I_r}\omega_r(h) \frac{\partial\Phi_{\mu r,h}}{\partial V_{\nu,\lambda}}(x,V_r(x),c_r(x)),\\ B_{\lambda,\mu\nu}^{\rm FV} &=\sum_{r:\lambda\in I_r}|\omega_r(h)|\,P^{\rm FV}_{\mu r;\nu,\lambda}. \end{aligned} \]
Spatially varying geometry factors can be included in $\Phi_{\mu r,h}$ when the resulting coefficient satisfies the same strip bound.

\emph{Compilation.}
For either discretization the coefficient multiplying $v_\nu(x+h\lambda)$ in row $(\mu,x)$ is holomorphic on the strip.
Cauchy's estimate gives $\|\partial^\beta b_{\lambda,\mu\nu}\|_\infty \le B_{\lambda,\mu\nu}R^{-|\beta|}\beta!$.
With input site $y=x+h\lambda$, the circuit evaluates $f_{\lambda\mu\nu}(y)=b_{\lambda,\mu\nu}(y-h\lambda)$ and moves $y$ to $y-h\lambda$.
On adaptive meshes use the supplied input-side coefficient laws and split coarse--fine contacts into injective subface moves with domain and image tests (Proposition~\ref{res:Proposition-C.3}).
Setting $R_h=R$, $B_\lambda=(B_{\lambda,\mu\nu})_{\mu,\nu}$ with zeros on absent entries, and $B_h=\max_{\lambda,\mu,\nu}B_{\lambda,\mu\nu}$ puts $J_h$ in the form of Definition~\ref{res:Definition-5.1}.
For $q$ fields and $\Lambda_h$ relations, Theorem~\ref{res:Theorem-5} then gives \begin{equation} \begin{gathered} \alpha_{J_h}\le 2^D\coth^D(\pi R_h/2) \sum_{\lambda=1}^{\Lambda_h}\|B_\lambda\|_{\rm op}+\epsilon,\\ \sum_{\lambda=1}^{\Lambda_h}\|B_\lambda\|_{\rm op}\le q\Lambda_h B_h . \end{gathered} \label{eq:pde-normalization} \end{equation}
For fixed $D,q,\Lambda_h$ and $R_h\ge R_0>0$, the Fourier cutoff in the theorem is $O(\log_2(2+B_h/\epsilon))$.
The gate and width bounds of the theorem, with Eq.~\eqref{eq:synthesis-conversion} for gate synthesis, give Eq.~\eqref{eq:pde-summary}.
Combining the identity and the controlled Jacobian encoding with weights $1$ and $-\Delta t$ gives the stated normalization and absolute error for the backward Euler matrix.
\end{proof}

\subsection{All-to-all diffusion circuits and spectral checks}
\label{app:cross-diffusion}

\paragraph{Constructing the two coefficient circuits.}
In the distinct-harmonic case assign, for $0\le a<b<q$, \begin{equation} \nu_{ab}=1+a+\binom b2 . \label{eq:dense-rank} \end{equation}
The labels for each $b$ are consecutive, so the pairs occupy precisely $1,\dots,M$.
In the control set every $\nu_{ab}=1$.
The uniform Perron vector in Proposition~\ref{res:Proposition-5.2} gives the same row and column preparations.
Conditional on field $a$, select $a$ with probability $\rho/(\rho+1)$ and each $b\ne a$ with probability $1/[(\rho+1)(q-1)]$.
The product of the row and column amplitudes is the corresponding entry of $\mathcal C_q/\|\mathcal C_q\|$.
Apply $I$ on equal labels.
On an unequal pair, sort its labels, compute $\nu_{ab}$, and select either sign of $e^{2\pi i\nu_{ab}j/N}$ with equal amplitude.
Compression supplies the cosine.
All temporary labels and arithmetic are uncomputed.

Write $k=\lceil\log_2 q\rceil$.
A uniform register on the $q-1$ other fields can be prepared using a uniform nonzero displacement modulo $q$.
A failure flag pads unused field labels with zero blocks.
To prepare a uniform state on any contiguous range, split the range by its successive binary prefixes.
At each level only one prefix has a partially filled subtree.
Conditional rotations on that prefix and Hadamards on the full subtrees use $O(k^2)$ arbitrary one- and two-qubit gates in total.
Sorting and computing Eq.~\eqref{eq:dense-rank} by reversible schoolbook arithmetic cost $O(k^2)$ gates.
The $O(k)$ bits of $\nu_{ab}$ and $n$ bits of $j$ control $O(nk)$ bit-pair phases.

For distinct-mode LCU, prepare a constant branch of weight $\rho s_q$ and a pair branch of total weight $Mc$.
A uniform first field and a uniform nonzero displacement sample each unordered pair twice, each orientation receiving half its pair weight.
On its pair, SELECT swaps the two fields and applies the cosine.
All other fields set a failure flag for this branch.
For the shared harmonic, the normalized complete-graph adjacency is the uniform sum of the $q-1$ nonidentity cyclic field shifts.
Thus both reported circuits, including the two spatial differences, use $O(k^2+nk+n)$ arbitrary gates and $O(n+k)$ qubits per call for the stated harmonic rules.
Equation~\eqref{eq:dense-rank} generates the labels from the pair indices without a table of $M$ frequencies.
For exact shifts, an absolute coefficient error $e_K$ contributes at most $4e_K/h^2$ to the generator error.
Equation~\eqref{eq:synthesis-conversion} gives finite-gate costs at matched absolute accuracy.

There is also a grouping that attains the envelope in the distinct-harmonic case.
For $s=1,\ldots,q-1$, let $b=a+s\bmod q$ and define a weighted cyclic shift on field and face registers by \begin{equation} V_s\ket{a,j}=\cos(2\pi\nu_{ab}j/N)\ket{b,j}, \label{eq:dense-offset} \end{equation} using $\nu_{ba}=\nu_{ab}$.
Each $V_s$ has norm one and a unit-scale encoding by a conditional cosine followed by a field shift.
Summing $\rho s_q I+c\sum_{s=1}^{q-1}V_s$ recovers $K_h/\kappa_0$ at scale $s_q(\rho+1)$.
Thus the linear gain compares the field envelope to LCU grouped by spatial Fourier mode.

\paragraph{Which coupling graphs attain the largest gain?}
Let $A$ be the adjacency matrix of any simple graph of $m>0$ equal-strength field pairs, $\lambda=\|A\|$, and assign a distinct harmonic to every edge.
Set the diagonal diffusivity to $\kappa_0\rho c\lambda$.
The cosine-weighted adjacency $B(x)$ obeys $|v^{\mathsf T}B(x)v|\le |v|^{\mathsf T}A|v|\le\lambda\|v\|^2$ for real $v$, so the same relative ellipticity bounds apply.
At face zero $B(0)=A$.
Field assembly therefore charges $\lambda$ for the off-diagonal part in units of $\kappa_0c$ and Fourier-mode LCU charges $m$.
Since the uniform field vector has Rayleigh quotient $2m/q$ for $A$, the gain satisfies \begin{equation} G(A)=\frac{\rho+m/\lambda}{\rho+1} \le \frac{\rho+q/2}{\rho+1} . \label{eq:dense-graph-bound} \end{equation}
Every regular graph with positive degree attains this bound, including the complete graph with $m=\binom q2$.
A star has $m=q-1$ and $\lambda=\sqrt{q-1}$, giving $G(A)=(\rho+\sqrt{q-1})/(\rho+1)$.

\paragraph{Numerical spectra.}
For Fig.~\ref{fig:qfield-scaling} we set $\rho=2$, $c=\kappa_0=1$ and sampled the face matrices $K_j=K(jh)$.
On the $N=4096$ grid we formed the envelope from the entrywise maxima in absolute value.
We also took the discrete Fourier transform of the sampled coefficients, using $1/N$ in the forward transform, and summed the spectral norms of its coefficient matrices.
For a real even cosine profile the positive-frequency terms below Nyquist enter twice.
Multiplying both results by four gives $h^2\alpha_{\rm env}$ and $h^2\alpha_{\rm F}$.

The full generator norm uses the conservative stencil with cell indices modulo $N$, \begin{equation} h^2(-J_hu)_j=K_j(u_j-u_{j-1})+K_{j+1}(u_j-u_{j+1}). \label{eq:cross-stencil} \end{equation}
For each grid and field count in panel (b) we computed the largest algebraic eigenvalue of $L=-h^2J_h$ by matrix-free Lanczos iteration.
All relative residuals $\|Lv-\lambda v\|_2/\lambda$ for normalized Ritz vectors were below $10^{-11}$.
An independent dense assembly adds $K_j$ to the two diagonal cell blocks $j-1,j$ and $-K_j$ to the two blocks joining them.
At $(q,N)=(2,8),(3,16),(4,16),(6,32)$, the largest eigenvalues from the two calculations agreed to relative error below $2\times10^{-12}$ for both harmonic assignments.
The dense spectra also contained the expected $q$ spatially constant null modes.

\begin{table}[!htbp]
\centering\small
\caption{Mesh refinement with $q=16$, $120$ distinct pair harmonics, $\rho=2$, and $c=1$.
In units of $\kappa_0/h^2$ the envelope scale is $180$ and the Fourier scale is $600$.}
\label{tab:cross-diffusion-norm}
\begin{tabular}{@{}rrrr@{}}
\toprule
$N$ & $h^2\|J_h\|/\kappa_0$ & $\alpha_{\rm env}/\|J_h\|$ & $\alpha_{\rm F}/\|J_h\|$\\
\midrule
256 & 145.19623 & 1.2397 & 4.1323\\
512 & 156.75234 & 1.1483 & 3.8277\\
1024 & 166.38980 & 1.0818 & 3.6060\\
2048 & 172.64995 & 1.0426 & 3.4752\\
4096 & 176.19508 & 1.0216 & 3.4053\\
8192 & 178.06618 & 1.0109 & 3.3695\\
\bottomrule
\end{tabular}
\end{table}

\paragraph{Sharpness under refinement.}
Take $v=\mathbf1/\sqrt q$.
Its face energy is $v^{\mathsf T}K_jv/(\kappa_0s_q)=\rho+\bar c_j$, where $\bar c_j$ is the mean of $\cos(2\pi\nu_{ab}j/N)$ over the $M$ unordered pairs.
On $0\le j<m<N$ choose the alternating test field $u_j=(-1)^j w_jv$ with $w_j=\sqrt{2/(m+1)}\sin[\pi(j+1)/(m+1)]$, and set $w_j=0$ elsewhere.
This unit vector contributes on faces $0\le j\le m$.
There $1-\bar c_j\le2\pi^2(\nu_{\max}m/N)^2$.
The sine profile satisfies $\sum_j(w_j+w_{j-1})^2=2+2\cos[\pi/(m+1)]$.
Its Rayleigh quotient in units of $\kappa_0s_q/h^2$ is therefore at least $4(\rho+1)-O_\rho(m^{-2}+(\nu_{\max}m/N)^2)$.
Taking $m\asymp\sqrt{N/\nu_{\max}}$ gives \begin{equation} 0\le 1-\frac{\|J_h\|}{\alpha_{\rm env}} \le O_\rho(\nu_{\max}/N) \label{eq:cross-sharp} \end{equation} as $\nu_{\max}/N\to0$, with constants independent of $q$.
For the distinct assignment this joint limit requires $N/M\to\infty$.

\section{Comparison with prior work}
\label{app:lc-comparison}

This appendix compares the input models and resource guarantees for analytic data, reversible connectivity, generative assembly, and physical operators.
The local GQSP bounds used for the comparison are derived in Appendix~\ref{app:diagonal-compilers}.

\subsection{Common assumptions for resource comparisons}
\label{app:lc-models}\label{app:lc-capacity}
We use the access models reviewed in Section~\ref{subsec:prior-block-encoding} and compare the same target, supplied representation, normalization, absolute matrix error, architecture, and resource metric.
Equation~\eqref{eq:block-encoding} converts normalized-block error $\eta$ to matrix error $\epsilon=\alpha\eta$.

Lemma~\ref{res:Lemma-C.2} gives the circuit-capacity bounds used below for fixed local spacetime, finite gates with arbitrary wire pairs, and continuous gates.
Gate and $T$-count estimates are converted to local spacetime only after width, synthesis, and routing are included.

\subsection{Metric entropy and circuit constructions for analytic operators}
\label{app:lc-entropy}
\label{app:lc-diagonals}

\paragraph{Metric entropy and finite-grid circuit lower bounds.}
Analytic classes in $d$ variables have characteristic precision exponent $d+1$ in metric entropy~\cite{lc_KT1959,lc_Tikhomirov1963,lc_Zakharyuta2011,lc_BandtlowNivoche2022}.
Here the packing is separated in operator norm on the sampled grid.
The matching Fourier-resolution construction charges coefficient preparation, addressing, synthesis and routing.
Remark~\ref{rem:joint-fourier-resolution} gives the oversampling range.

\paragraph{Fourier and polynomial encodings of diagonal operators.}
Walsh methods exploit structure in diagonal unitaries~\cite{lc_Welch2014}.
For sampled functions, Li, Ni, and Ying~\cite[Proposition~9]{lc_LiNiYing2023} give an $O(p\,\deg_g(\epsilon))$ arbitrary-gate construction under their parity and bounded-polynomial approximation assumptions.
Motlagh and Wiebe~\cite[Theorem~13]{lc_MotlaghWiebe2024} synthesize a diagonal polynomial of degree $d$ in the grid-phase unitary with $O(d\log_2 N)$ arbitrary gates when the polynomial is bounded on the unit circle.
Rosenkranz \emph{et al.}~\cite[Secs.~2.5 and~2.6]{lc_Rosenkranz2025} use Fourier LCU to block encode a multivariate diagonal before applying it to a uniform input state.
The normalization is the sum of the absolute retained coefficients.
Periodic-diagonal LCU circuits provide a further comparison~\cite{lc_Zecchi2026}.

Appendix~\ref{app:diagonal-compilers} gives the coordinate assumptions and normalizations for the direct Fourier and Chebyshev circuits.
Lemma~\ref{lem:analytic-compilers}(ii) there accounts for local routing and rotation synthesis in the one-dimensional GQSP comparison~\eqref{eq:lc-gqsp-match}.
Lemma~\ref{lem:analytic-all-grids} accounts for Fourier modes that coincide on the sampled grid.

\paragraph{Block encodings of dense analytic kernels.}
For $A_f=[f(x,y)/N]$, the identity $A_f=UCU^\dagger$ on resolved modes preserves separation of $r^2$ independent couplings.
Lemma~\ref{lem:kernel-all-grids}(i) charges the full circuit and gives $O(\log_2 N)$ arbitrary gates per Fourier call at fixed admissible $D,B,R,\epsilon$.
The lower bound is over the jointly analytic class.
By comparison, hierarchical power-law kernels admit norm-sensitive encodings with two kernel-oracle queries and polylogarithmic additional gates~\cite[Lemma~4.3]{lc_Nguyen2022}.
Displacement structure supplies another access model~\cite{lc_Wan2021}.
For the unweighted target $N A_f$, multiply normalization by $N$ and compile $A_f$ at error $\epsilon/N$ for final error $\epsilon$.

\subsection{Graph access and the choice of vertex labels}
\label{app:lc-graphs}\label{app:lc-structured}
Existing circuits exploit sparse arithmetic, repeated values and coherent permutations~\cite{lc_Camps2024,lc_Sunderhauf2024,lc_Setty2026}.
The layerwise coordinate change in the proof of Theorem~\ref{res:Theorem-3} leaves only the total boundary twist~\cite{lc_Gross1974}.
This twist vanishes for every labeling used in part~\textup{(i)}.
Conversion gates are charged when external labels are prescribed.
Classical enumeration already leaves $\exp[\Omega(N\log_2 N)]$ isomorphism classes of logarithmic-diameter cubic graphs after dividing by $N!$~\cite{lc_Bollobas1980,lc_BollobasVega1982}.
Theorem~\ref{res:Theorem-4} proves a lower bound in every vertex labeling by counting nonisomorphic marked trees with matched leaves.
Grouped lookup at logarithmic width and a linear-size circuit at unrestricted width attain the respective bounds for this family.

\subsection{Block normalization and state preparation}
\label{app:lc-envelope}\label{app:lc-state}
LCU composition and Gram constructions are established~\cite{lc_ZhangYuan2024,lc_Gilyen2019}, and scalar walks use eigenvector weights for norm-sensitive compression~\cite{lc_Childs2010}.
For heterogeneous operator blocks, Proposition~\ref{res:Proposition-5.2} gives normalization $\alpha=\|\mathcal{C}\|_{\rm op}$ and error $\|\Delta A\|_{\rm op}\le\|\mathcal{E}\|_{\rm op}$ at gate cost $G_{\rm arb}=O\bigl(\sum_{\mu,\nu}G_{\mu\nu}+q^2\bigr)$.
The instance $\mathcal{C}\otimes I$ saturates the guarantee from $\mathcal{C}$ alone.
Diagonal envelopes recover controlled direct sums~\cite{lc_Nguyen2022}.
Coherent evaluators and low-rank factor preparations incur their own execution costs~\cite[Lemma~3.4]{lc_Nguyen2022}.
Remark~\ref{rem:rank-one} and the sparse-state tradeoffs of Ref.~\cite{lc_LiLuo2025} quantify this dependence.

\paragraph{Normalization of the diametric hop.}
In the four-quarter partition of Proposition~\ref{prop:diametric-orbital-rank}, the nonzero block is $B=X_{\rm orb}\otimes I_m$, $m=N/4$.
Any unit-vector decomposition $\widetilde B=\sum_jc_ju_jv_j^\dagger$ at error $\eta<1$ has $2m$ singular values at least $1-\eta$.
Its factor normalization therefore satisfies $\beta\ge\sum_j|c_j|\ge\|\widetilde B\|_*\ge2m(1-\eta)$~\cite[Lemma~3.4]{lc_Nguyen2022}.
Block-sparse access to the same hop attains normalization one because each block row and column contains one orbital flip~\cite[Lemma~3.5]{lc_Nguyen2022}.

\subsection{Independent coefficient channels and defect locations}
\label{app:lc-joint}
With fixed disjoint translations, each of $q^2\Lambda$ independent coefficient laws contributes one scalar packing, giving Theorem~\ref{thm:fixed-connectivity}.
For the unit-weight ring in Proposition~\ref{prop:ring-nav-placements}, the independently chosen locations of $e$ diametric bonds instead contribute $\log_2\binom{N/2}{e}$ bits.
The former witness isolates a coefficient at a fixed matrix entry.
The latter isolates a bond present in one placement and absent in another.

\subsection{Evolution algorithms and quantum data loading}
\label{app:lc-applications}
\label{app:lc-tcount}
\label{app:lc-summary}

\paragraph{Coupled classical oscillators.}
For $N=2^n$ coupled harmonic oscillators, Babbush \emph{et al.}~\cite{osc_Babbush2023} establish BQP-completeness of kinetic-energy readout and attain optimal incidence subnormalization $\alpha_{\rm osc}=\sqrt{2d_{\max}\kappa_{\max}/m_{\min}}$ via coherent oracle access, while Luangsirapornchai \emph{et al.}~\cite{osc_Luangsirapornchai2025} construct explicit entrywise diagonal mass circuits using $N$ address-controlled rotations.
Section~\ref{subsec:osc-analytic-mass} and Appendix~\ref{app:osc-analytic-mass} certify that BQP-completeness persists for nonconstant analytic mass laws, replace both entrywise loading and coherent $b$-bit inverse-square-root arithmetic with an exact $2n$-phase unit-scale Fourier block on $O(1)$ ancillas, and quantify $O(1)$ versus $\Omega(\sqrt{K})$ and $\Theta(K)$ microscopic subnormalization separations under $K$-replica splitting.

\paragraph{Block encodings of discrete differential operators.}
Existing constructions cover variable coefficients, periodic diagonals, finite-difference stencils and unstructured meshes~\cite{lc_LiNiYing2023,lc_Zecchi2026,lc_SturmSchillo2025,lc_MahmudHerrman2026,lc_Lapworth2026}.
Corollary~\ref{cor:pde-interface} charges the reversible mesh navigation, validity tests and coefficient access of a local Jacobian at a supplied reference state.
Appendix~\ref{app:pde-proof} relates its normalization to the flux derivatives and mesh weights.
The coupled diffusion example compares two encodings of the same face coefficient at the same absolute generator accuracy.
The all-to-all field envelope has a constant row sum attained at one face.
Fourier LCU combines equal spatial harmonics before charging the norm of each field adjacency matrix.
Equation~\eqref{eq:dense-gain} gives the resulting gain for distinct and shared harmonics.

\paragraph{Time evolution with a compiled generator.}
For an invertible backward Euler step, a quantum linear-system solver resolves the smallest singular value of $I-\Delta tJ_h$ relative to its encoding normalization~\cite{Dalzell2024Shortcut}.
Forward evolution can use the Hermitian components of the generator in Schr\"odingerization~\cite{JinLiuYu2024,JinLiuMaPengYu2025} or in a linear combination of Hamiltonian simulations~\cite{AnLiuLin2023}.
Higher-order algorithms for linear differential equations have a different dependence on evolution accuracy~\cite{BerryChildsOstranderWang2017}.

\paragraph{Gate count, depth, and workspace in data loading.}
For input tables, FABLE, dense-data circuits, SelectSwap and sparse QROM give gate, $T$-depth or workspace tradeoffs in their respective models~\cite{lc_CampsVanBeeumen2022,lc_Clader2022,lc_LowKliuchnikovSchaeffer2024,lc_LiEtAl2026}.
The fluid-dynamics estimates of Ref.~\cite{lc_Kuklinski2025} concern finite instances.
Family-level local spacetime also charges width and circuit depth.

For an end-to-end comparison the input representation, initialization, observable and accuracy must be fixed.

\end{document}